%% file: paper_v15.tex
\documentclass[11pt]{article}
\usepackage[english]{babel}
\usepackage{dsfont}
\usepackage{graphicx}
\usepackage{amsmath}
\usepackage{amssymb}
\usepackage{amsthm}
\usepackage{natbib}
\usepackage{epstopdf}
\usepackage{geometry}
\usepackage{booktabs}
\usepackage{enumitem}

\allowdisplaybreaks[2]

\usepackage[dvipsnames]{xcolor}
\usepackage{hyperref}
\hypersetup{pdfauthor={Denis Chetverikov, Azeem Shaikh, and Daniel Wilhelm},colorlinks=true,citecolor=Blue,filecolor=Blue,linkcolor=Blue,urlcolor=Blue}

\usepackage[colorinlistoftodos,prependcaption,textsize=tiny]{todonotes}

\usepackage{rotating}
\usepackage[font=footnotesize,labelfont=bf]{caption}

\theoremstyle{plain}
\newtheorem{theorem}{Theorem}[section]
\newtheorem{lemma}{Lemma}[section]

\newtheorem{corollary}{Corollary}

\theoremstyle{definition}
\newtheorem{remark}{Remark}[section]

\newcommand*{\QEDA}{\hfill\ensuremath{\square}}

\newcommand{\Uniform}{{\text{Uniform}}}

\newcommand{\Var}{{\rm Var}}

\newcommand{\AIPWfigure}[1]{%
  \IfFileExists{#1.pdf}{%
    \includegraphics[width=0.8\textwidth]{#1.pdf}%
  }{%
    \fbox{\parbox[c][0.26\textheight][c]{0.75\textwidth}{%
      \centering\textbf{Figure awaiting the HPC run}\\[1ex]
      Data are generated from \eqref{eq: dml gaussian}.}}%
  }%
}

\renewcommand{\hat}{\widehat}
\renewcommand{\tilde}{\widetilde}

\begin{document}
\title{Inconsistency of Deep Random Forests}

\author{Denis Chetverikov\thanks{Department of Economics, University of California at Los Angeles, 315 Portola Plaza, Bunche Hall, Los Angeles, CA 90024, USA; E-Mail address: \href{mailto:chetverikov@econ.ucla.edu}{\texttt{chetverikov@econ.ucla.edu}}.} 
\and Azeem Shaikh\thanks{Kenneth C. Griffin Departments of Economics, University of Chicago, 1126 East 59th Street, Chicago, IL 60637; E-Mail address: \href{mailto:amshaikh@uchicago.edu}{\texttt{amshaikh@uchicago.edu}}.} 
\and Daniel Wilhelm\thanks{Departments of Statistics and Economics, Ludwig-Maximilians-Universität München, Akademiestr. 1, 80799 Munich, Germany; E-Mail address: \href{mailto:d.wilhelm@lmu.de}{\texttt{d.wilhelm@lmu.de}}. The author gratefully acknowledges financial support from the European Research Council (Consolidator Grant No. 101171720).}\vspace{1cm}}
\maketitle
\thispagestyle{empty}
\begin{abstract}
  We establish inconsistency of deep random forest estimators with fixed node-size parameters under mild conditions, regardless of how many trees are averaged. The variance of these estimators can be bounded away from zero uniformly over the sample size and the number of trees. We then show that double machine learning estimators, like the augmented inverse probability weighting estimator, using deep random forests may remain consistent when constructed carefully. However, standard confidence intervals may severely undercover because they ignore nonnegligible uncertainty from training the deep random forests.
\end{abstract}

\newpage

\section{Introduction}
Random forests, introduced by \citet{B01}, have become one of the most widely used machine learning methods for regression and classification (e.g., see \citet{HTF09} or \citet{SH26}), including in economics (e.g., see \citet{Athey:2019aa} and \citet{Mullainathan:2017uy}). They are also routinely employed as first-step estimators in double machine learning \citep{CCDDHNR18}. Their appeal stems from their ability to accommodate nonlinearities and complex interactions without requiring an explicit model specification and their relatively limited need for tuning.

The basic intuition behind random forests is that growing individual trees deeply keeps their bias low, while averaging many such trees reduces their otherwise high variance. This motivates the standard prescription, advocated in the original paper and subsequent textbooks, to grow deep trees and then average their predictions \citep{B01,HTF09,EH16}, resulting in what we refer to as deep random forests. In this paper, however, we show that such deep random forest estimators are generally inconsistent, even when arbitrarily many trees are averaged.

Although inconsistency of certain {\em nonadaptive} modifications of deep random forest estimators has long been recognized \citep{LJ06,TGL18}, we consider the standard ``textbook implementation'' of random forests \citep{EH16}, which has three main features. First, the underlying trees are grown on bootstrap samples of size $n$ drawn with replacement from the original $n$ observations and their predictions are averaged. Second, the trees are grown deeply using fixed node-size parameters that keep terminal nodes small. Third, the trees are {\em adaptive}: at each node, the Classification and Regression Trees (CART) splitting rule \citep{BFOS84} uses the outcomes to select an optimal split, possibly after randomly selecting a subset of covariates available for splitting. This implementation is frequently used in economics; e.g., see  \citet{Gathergood:2019uu}, \citet{Gelman:2023ii}, \citet{DeMiguel:2023io}, and \citet{Stevenson:2024re}. More broadly, it has been argued to yield excellent results; e.g., see \citet{BS16} and \citet{PWB19}. Moreover, it is the default implementation in the Python package \texttt{scikit-learn} and the R packages \texttt{randomForest} and \texttt{ranger}.

Focusing on the case with a single covariate, we first establish our inconsistency results for regression random forests grown under either of two commonly used rules: the parent-size rule, under which a node is eligible for splitting whenever it contains at least as many observations as the node-size parameter, and the child-size rule, which allows a split only if both resulting child nodes contain at least as many observations as the node-size parameter.

\begin{figure}[!t]
    \centering
    \includegraphics[width=0.8\textwidth]{{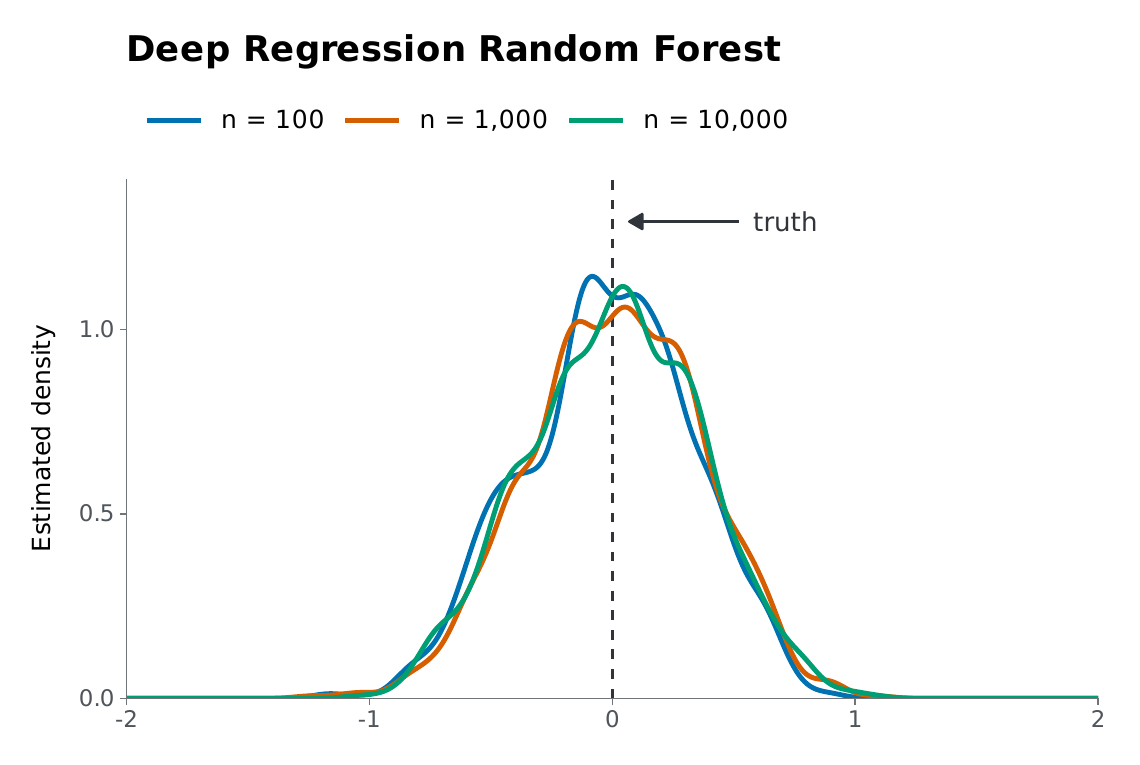}}
    \caption{Sampling distribution of the deep regression random forest estimator $\widehat f^{\mathrm{RF}}_{n,B}(x_0)$ at $x_0=0.5$, $B=1{,}000$, parent-size rule with $s=6$, and 1,000 Monte Carlo replications. Data are generated from $Y\sim N(0,0.6^2)$, $X\sim \Uniform[0,1]$ with $Y$ and $X$ independent.}
    \label{fig: regression RF}
  \end{figure}

Figure~\ref{fig: regression RF} shows the sampling distribution of the deep regression random forest estimator at a given point $x_0$ with a fixed node-size parameter $s$. As the sample size grows, the distribution of the estimator does not concentrate around the true value. The distribution is approximately centered at the truth, but the variance does not decrease with the sample size, thus leading to an inconsistent estimator.

The distinction between fully grown trees and trees with larger, but fixed, node-size parameters is central to our contribution. With a single covariate, a fully grown tree, obtained under the parent-size rule with $s=2$, predicts at $x_0$ the outcome of the observation in its bootstrap sample that is closest to $x_0$, regardless of where the splits are placed. A random forest based on such trees thus coincides with the bootstrap-aggregated (``bagged'') nearest-neighbor estimator, for which inconsistency is easy to establish. Indeed, the observation closest to $x_0$ appears in a bootstrap sample with probability approximately $1-1/e\approx 0.63$, so the estimator places a nonvanishing weight on a single outcome \citep{B96}. Since the weights of this estimator depend only on the covariates, the large weight on a single outcome translates directly into a variance that does not decrease with the sample size.

Deep random forests with $s>2$ differ in an essential way. Their trees are not fully grown, so a terminal node may contain several distinct covariate values. Which observations fall into the terminal node containing $x_0$ depends on the entire sequence of CART splits and hence on the outcomes of all observations. This is a form of adaptation that is not present when $s=2$. Existing arguments for inconsistency of nonadaptive bagged nearest-neighbor estimators do not extend to this case. Moreover, once the weights depend on the outcomes, the estimator is no longer linear in the outcomes, the noise contributions of different observations may be correlated, and a large weight on a single observation no longer rules out that its contribution is offset by those of other observations. Our main result shows that such adaptive deep random forests are nevertheless inconsistent: for any fixed node-size parameter, adaptation does not restore consistency. 

We then establish analogous results for deep classification random forests used to estimate conditional class probabilities and deep causal forests used to estimate conditional average treatment effects. Despite the differences in the splitting criteria and the construction of tree predictions across these estimators, the underlying mechanism leading to inconsistency is similar. These results are particularly relevant in economics, where classification random forests can be used to estimate propensity scores and causal forests can be used to explore treatment effect heterogeneity.

In addition, we explore the implications of our inconsistency results for double machine learning. Focusing on the case with one covariate, we show that estimating an average treatment effect by augmented inverse probability weighting (AIPW) with deep random forests in the first step need not inherit their inconsistency. When the first step functions are estimated on a separate (``training'') sample and the propensity score estimator is trimmed away from zero and one, the resulting AIPW estimator, computed on an ``evaluation'' sample, is consistent whenever the training and evaluation samples both grow. Interestingly, this result allows all nuisance functions, i.e., the outcome regression in the treatment and control groups and the propensity score, to be inconsistently estimated. This mechanism is distinct from double robustness, which requires either the outcome regression estimator or the propensity score estimator to be consistent. We show that trimming is essential for the result: without it, the estimator can diverge in probability. However, consistency of the point estimator does not guarantee validity of inference based on the usual asymptotic variance formula. Confidence intervals based on the usual asymptotic variance undercover when the two samples are of comparable size, and their coverage tends to zero when the evaluation sample is large relative to the training sample. To restore valid inference based on the standard asymptotic theory, the size of the evaluation sample needs to be negligible relative to that of the training sample.

\paragraph{Related literature.} Several papers have previously established inconsistency of certain random forest estimators that differ substantially from those studied in this paper. \citet{LJ06} show that, with a single covariate and bounded terminal node sizes, the pointwise mean squared error of a random forest aggregating nonadaptive trees grown on the original sample is bounded away from zero. \citet{TGL18} obtain related inconsistency results, allowing for more general, but still nonadaptive, tree constructions. \citet{ABS23} show that sufficiently deep
nonadaptive centered random forests are inconsistent because a test point can fall in an empty leaf with nonvanishing probability. Moving beyond nonadaptive trees, \citet{BDL08} recognize inconsistency of random forest classifiers based on majority voting over adaptive but fully grown trees. The main contribution of our paper, however, is to establish inconsistency for adaptive deep random forest estimators with arbitrary fixed node-size parameters, without requiring the underlying trees to be fully grown and thus allowing the forest weights to depend on the outcomes in a complicated way.

Other limitations of adaptive trees and random forests have also been documented in the literature. \citet{CKT22} show that individual adaptive regression trees can fail to achieve polynomial rates of convergence in the uniform norm, even with pruning, and that honest regression trees can be inconsistent. Related lower bounds concern honest trees for additive regression \citep{TAY22} and adaptive causal trees \citep{CKY25}. For random forests, \citet{TKB25} show that greedy splitting can fail to detect interaction signals in high dimensions.

In addition to negative results, there are a variety of positive results for random forests and related estimators that deviate from the textbook implementation described above. These estimators modify the resampling scheme or tree construction. For example, \citet{BCG10} establish consistency and derive rates of convergence for bagged nearest-neighbor estimators based on resamples whose size grows more slowly than the original sample size. \citet{WA18} show that honest forests with bounded terminal node sizes, combined with subsampling, can be consistent and asymptotically normal. \citet{EM22} establish consistency for conditional distribution forests using standard bootstrap samples under conditions that include growing terminal node sizes. For additive regression models, \cite{SBV15} establish
consistency for forests of fully grown CART trees under subsampling and an additional condition on the dependence between
the regression errors and the tree partitions. Other positive results rely on subsampling or honesty \citep{S16,ATW19}, control tree complexity \citep{CVFL22,KT24}, or use randomized partitions \citep{MGS20}.

Our double machine learning results are related to the literature on matching estimators. 
\citet{AI06} establish consistency of nearest-neighbor matching estimators of average treatment effects with a fixed number of matches. \citet{LDH23} express bias-corrected matching as an AIPW-type estimator and explain how it can remain consistent as matching discrepancies vanish, even with an inconsistent density-ratio estimator and misspecified outcome models.
Related results concern bias correction \citep{AI11} and regression-adjusted imputation using honest forests \citep{LH25}. We establish a similar result for AIPW with deep random forests in the first step.

More broadly, our double machine learning results are also related to the literature on inference for two-step estimators. First-step uncertainty can affect inference even when a two-step estimator is consistent.
Standard cross-fitting theory gives conditions under which nuisance estimation has a negligible effect on inference for the target parameter \citep{CCDDHNR18,NR18}.
\citet{MT85} show how first-step uncertainty enters the variance of a two-step estimator, and related variance effects arise under small-bandwidth and many-regressor asymptotics \citep{CCJ14,CJN18}.
We show how the relative sizes of the training and evaluation samples govern the effect of first-step uncertainty from deep random forests on AIPW inference.

\section{Inconsistency of Deep Random Forests}
\label{sec: inconsistency}

In this section, we establish our main result, inconsistency of deep regression random forests, and then show analogous results for classification random forests and causal forests.

\subsection{Deep Regression Random Forest}\label{sec: regression forests}

Consider the mean regression model
$$
Y=f(X)+\varepsilon,\quad E[\varepsilon\mid X]=0,
$$
where $Y\in\mathbb R$ is an outcome and $X\in\mathcal X\subset \mathbb R$ is a covariate. Let $\{(X_i,Y_i)\}_{i=1}^n$ be a random sample from the distribution of the pair $(X,Y)$. In this section, we study the regression random forest estimator of $f(x_0)$ for a fixed point $x_0$ in the support $\mathcal X$ of $X$.

Since $X$ is a scalar random variable, the regression random forest estimator coincides with the bagging estimator, which aggregates regression tree estimators over bootstrap samples:
\begin{equation}\label{eq: random forest estimator}
\widehat f^{\mathrm{RF}}_{n,B}(x_0) := \frac{1}{B}\sum_{b=1}^B \widehat f^{\mathrm{RT}}(x_0; \{(X_i^{*b},Y_i^{*b})\}_{i=1}^n),
\end{equation}
where $B$ is the number of bootstrap samples, $\{(X_i^{*b},Y_i^{*b})\}_{i=1}^n$ for $b=1,\dots,B$ are independent (conditional on the data) bootstrap samples obtained by sampling $n$ observations with replacement from the original sample $\{(X_i,Y_i)\}_{i=1}^n$, and $\widehat f^{\mathrm{RT}}(\cdot;\{(X_i^{*b},Y_i^{*b})\}_{i=1}^n)$ is the regression tree estimator constructed from the bootstrap sample $\{(X_i^{*b},Y_i^{*b})\}_{i=1}^n$.

To define the regression random forest estimator formally, it therefore suffices to define the regression tree estimator. We consider regression trees whose candidate split points are determined by a parent-size rule\footnote{Appendix~\ref{sec: appendix child-size} shows that all results in Section~\ref{sec: inconsistency} also hold under a child-size rule.}, which depends on a positive integer node-size tuning parameter $s\geq 2$. To simplify notation, we define $\widehat f^{\mathrm{RT}}(x_0; \{(X_i,Y_i)\}_{i=1}^n)$ and note that $\widehat f^{\mathrm{RT}}(x_0; \{(X_i^{*b},Y_i^{*b})\}_{i=1}^n)$ is defined analogously. 

For any $I\subset\{1,\dots,n\}$, we refer to $\{(X_i,Y_i)\}_{i\in I}$ as a {\em node}. We identify a node with its index set $I$, so that when the tree is constructed from a bootstrap sample, repeated copies of the same original observation carry different indices and are counted separately; in particular, $|I|$ counts bootstrap multiplicities. For any node $\{(X_i,Y_i)\}_{i\in I}$, let $J$ be the number of distinct values of $\{X_i\}_{i\in I}$ and let $X^{(1)}<\dots<X^{(J)}$ be these distinct values arranged in increasing order. The set of candidate split points for the regression tree based on the {\em parent-size rule} (PSR) is
\begin{equation}\label{eq: PSR candidate split points}
\mathcal S_{\mathrm{PSR}} :=
\begin{cases}
\Big\{(X^{(j)} + X^{(j+1)})/2\colon j=1,\dots,J-1\Big\},&\text{ if }|I| \geq s,\\
\emptyset,&\text{ if }|I| < s.
\end{cases}
\end{equation}
If $\mathcal S_{\mathrm{PSR}}$ is empty, the node is called {\em terminal}. Otherwise, for all $t\in\mathcal S_{\mathrm{PSR}}$, denote
$$
\bar Y^l(t) := \frac{\sum_{i\in I}Y_i\mathbf 1\{X_i < t\}}{\sum_{i\in I}\mathbf 1\{X_i < t\}}
\quad\text{and}\quad
\bar Y^r(t) := \frac{\sum_{i\in I}Y_i\mathbf 1\{X_i > t\}}{\sum_{i\in I}\mathbf 1\{X_i > t\}}
$$
and let
\begin{equation}\label{eq: def of splitting point}
  \widehat t \in \arg\min_{t\in\mathcal S_{\mathrm{PSR}}}\sum_{i\in I}\Big( (Y_i - \bar Y^l(t))^2 \mathbf 1\{X_i < t\} + (Y_i - \bar Y^r(t))^2 \mathbf 1\{X_i > t\} \Big).\footnote{If the optimization problem has multiple solutions, choose $\widehat t$ among them according to some tie-breaking rule, which may be randomized; see Remark~\ref{rem: tie-breaking}.}
\end{equation}
The {\em splitting rule} of the regression tree is to split any nonterminal node $\{(X_i,Y_i)\}_{i\in I}$ into two nodes $\{(X_i,Y_i)\}_{i\in I^l}$ and $\{(X_i,Y_i)\}_{i\in I^r}$, where $I^l := \{i\in I\colon X_i < \widehat t\}$ and $I^r := \{i\in I\colon X_i > \widehat t\}$. Here, $\{(X_i,Y_i)\}_{i\in I}$ is often referred to as the {\em parent node}, while $\{(X_i,Y_i)\}_{i\in I^l}$ and $\{(X_i,Y_i)\}_{i\in I^r}$ are referred to as the {\em child nodes}.

Starting from the full sample as the initial node, we construct the regression tree by recursively applying the splitting rule until all resulting nodes are terminal. More precisely, the algorithm can be described as follows. At step $j=0$, we define the initial node $\mathcal I_{0,1} := \{(X_i,Y_i)\}_{i=1}^n$. Then, at each step $j\geq 1$, we apply the splitting rule to all the nodes $\mathcal I_{j-1,1},\dots,\mathcal I_{j-1,M_{j-1}}$ obtained at the previous step to produce new nodes $\mathcal I_{j,1},\dots,\mathcal I_{j, M_j}$, where $M_{j-1}\leq M_j\leq 2M_{j-1}$ since terminal nodes are carried over and nonterminal nodes are split. We stop after the first step $j$ for which all nodes $\mathcal I_{j,1},\dots,\mathcal I_{j, M_j}$ are terminal.

Finally, for any node $\{(X_i,Y_i)\}_{i\in I}$, define the distance between $\{X_i\}_{i\in I}$ and $x_0$ as
$$
d(\{X_i\}_{i\in I},x_0) := \min_{i\in I}|X_i - x_0|,
$$
and let $\{(X_i,Y_i)\}_{i\in I(x_0)}$ be the terminal node such that $\{X_i\}_{i\in I(x_0)}$ is closest to $x_0$.\footnote{If there are two terminal nodes $\{(X_i,Y_i)\}_{i\in I'}$ and $\{(X_i,Y_i)\}_{i\in I''}$ such that $\{X_i\}_{i\in I'}$ and $\{X_i\}_{i\in I''}$ are both closest to $x_0$, choose one according to some prespecified rule.}  We say that the terminal node $\{(X_i,Y_i)\}_{i\in I(x_0)}$ is {\em associated} with $x_0$. The regression tree estimator of $f(x_0)$ is then the average value over the $Y_i$ with $i\in I(x_0)$:
$$
\widehat f^{\mathrm{RT}}(x_0;\{(X_i,Y_i)\}_{i=1}^n) := \frac{1}{|I(x_0)|}\sum_{i\in I(x_0)}Y_i.
$$
We call a tree \emph{fully grown} if each of its terminal nodes contains a single distinct covariate value, possibly with several bootstrap copies of the same observation. By \eqref{eq: PSR candidate split points}, the
parent-size rule guarantees this property when $s=2$.

To state our main results for deep regression random forests, define $m\colon\mathcal X\to\mathbb R$ by $m(x) := E[|\varepsilon|\mid X=x]$, $x\in\mathcal X$, and let $\widehat f^{\mathrm{RF}}_{n,B}(x_0)$ be the regression random forest estimator of $f(x_0)$, as defined in \eqref{eq: random forest estimator}, using regression tree estimators with the node-size parameter $s$.

\begin{theorem}[Inconsistency of Deep Regression Random Forest]\label{thm: main 2}
Suppose that 
\begin{enumerate}[label=(A\arabic*), leftmargin=4em]
\item $X$ admits a probability density function that is bounded away from zero in a neighborhood of $x_0$;\label{as: continuity 2}
\item the function $m$ is bounded away from zero in a neighborhood of $x_0$;\label{as: nontrivial variance 2}
\item the function $f$ is continuous at $x_0$;\label{as: regression continuity 2}
\item $\sup_{x\in\mathcal X}E[Y^2\mid X=x] \leq C_Y^2$ for some constant $C_Y>0$.\label{as: moment bound 2}
\end{enumerate}
Then there exist constants $n_0\geq 1$ and $c_1,c_2>0$, independent of $n$ and $B$, such that
$$
P\Big(|\widehat f^{\mathrm{RF}}_{n,B}(x_0) - f(x_0)| \geq c_1\Big) \geq c_2
$$
for all $n\geq n_0$ and all $B\geq 1$.
\end{theorem}

The theorem shows that, for large enough sample sizes, the probability of the estimator being further away from the truth than some strictly positive constant $c_1$ is bounded away from zero by another strictly positive constant $c_2$. Importantly, these constants are independent of the sample size $n$ and the number of trees $B$, so neither a larger sample size nor a larger number of trees can reduce this probability below $c_2$. Therefore, the estimator is inconsistent. An immediate consequence is that the estimator is also inconsistent in the sup-norm (over evaluation points $x_0$) and in the $L^2$-norm; see Corollary~\ref{cor: regression forest L2}.

The conclusion of this theorem is different from a conventional minimax lower bound, which shows that, for every estimator, there exists at least one data-generating process for which it performs poorly. In contrast, Theorem~\ref{thm: main 2} shows that the regression random forest estimator with a fixed node-size parameter performs poorly (i.e., is inconsistent) for {\em every} data-generating process satisfying the assumptions of the theorem. 

The assumptions of the theorem are rather weak and describe settings in which one would ordinarily expect a reasonable nonparametric estimator to be consistent. Indeed, Assumption \ref{as: continuity 2} here guarantees that the design places a nonnegligible amount of probability mass in a neighborhood of $x_0$, while Assumption \ref{as: regression continuity 2} imposes the usual local smoothness requirement on the regression function. Assumption \ref{as: moment bound 2} is a standard moment condition. Finally, Assumption \ref{as: nontrivial variance 2} requires the regression model to contain a nontrivial amount of noise in a neighborhood of $x_0$. In particular, it rules out the degenerate case in which the outcome is essentially deterministic conditional on $X$ near $x_0$.
  
The theorem suggests that, to restore consistency, one should consider modifications of the estimator. Possible approaches include using a different resampling scheme, such as subsampling, or choosing the tree-growing tuning parameters so that the amount of smoothing increases with the sample size. In the notation of this paper, the latter approach requires the node-size parameter $s$ to increase with $n$.

\paragraph{Intuition.} To explain the intuition behind Theorem \ref{thm: main 2}, we first consider the special (and simple) case of fully grown trees ($s=2$) and assume that $\varepsilon$ is independent of $X$. With a single covariate, the parent-size rule in this case grows each tree until every terminal node contains a single distinct covariate value. The tree estimator is therefore equal to the outcome of the observation in its bootstrap sample closest to $x_0$, regardless of the order in which the splits are chosen. Thus, the forest estimator can be computed directly by finding that observation in each bootstrap sample and averaging its outcome across samples. This gives the bagged nearest-neighbor estimator, whose weights depend only on the covariates (see, e.g., \citealp{BD10,BCG10}). The conditional mean of this estimator can be written as
\begin{equation}\label{eq: conditional mean formula}
E\left[\left.\widehat f^{\mathrm{RF}}_{n,B}(x_0)\;\right\vert\; \{(X_i,Y_i)\}_{i=1}^n\right] = \sum_{i=1}^n w_i Y_i, 
\end{equation}
where each weight $w_i$ is equal to the probability that observation $i$ appears in the bootstrap sample and is closest to $x_0$ in that sample.

The key to the argument now is that the observation in the original sample closest to $x_0$ receives a weight that is bounded away from zero. Indeed, letting $i^*$ index that observation, we have
\begin{equation}\label{eq: nearest-weight}
w_{i^*}=1-\left(1-\frac{1}{n}\right)^n
\geq 1-\frac{1}{e}\approx 0.63.
\end{equation}
To see the implication of this fact, write
\begin{equation}\label{eq: error-decomposition}
\begin{aligned}
\widehat f^{\mathrm{RF}}_{n,B}(x_0)-f(x_0)&=w_{i^*}\varepsilon_{i^*}+\sum_{i\ne i^*}w_i\varepsilon_i+\sum_{i=1}^n w_i\bigl(f(X_i)-f(x_0)\bigr)+\Delta_{n,B},
\end{aligned}
\end{equation}
where
$\Delta_{n,B}=\widehat f^{\mathrm{RF}}_{n,B}(x_0)-\sum_{i=1}^n w_iY_i$
has conditional mean zero given the data. Here, conditional on $\{X_i\}_{i=1}^n$, the first two terms  on the right-hand side are independent and the third is nonrandom.
The fourth term is uncorrelated with the first two.
Therefore,
\begin{equation}\label{eq: conditional-variance}
\Var\left(\widehat f^{\mathrm{RF}}_{n,B}(x_0)
\,\middle|\,\{X_i\}_{i=1}^n\right)=\sigma_\varepsilon^2 w_{i^*}^2+\sigma_\varepsilon^2\sum_{i\ne i^*}w_i^2+\Var\left(\Delta_{n,B}\,\middle|\,\{X_i\}_{i=1}^n\right),
\end{equation}
where $\sigma_\varepsilon^2 := \Var(\varepsilon)$.
The first term in this expression is the variance contribution of the observation closest to $x_0$. This term is bounded from below because the weight $w_{i^*}$ is bounded away from zero. Since the other two terms are nonnegative, they cannot cancel the first term. This leads to inconsistency of the random forest estimator.

Next, the argument presented above is simple but it does not work in the general case of Theorem~\ref{thm: main 2}, i.e., without independence of $X$ and $\varepsilon$ and, more importantly, with a larger node-size parameter ($s>2$). In this case, the formula \eqref{eq: conditional mean formula} still holds but the weights $w_i$ are now much more complicated. Indeed, a terminal node can contain several distinct covariate values, and changing the outcome of any observation, including those far away from $x_0$, can change the identities of the observations that are averaged to obtain the tree estimator at $x_0$. This is a consequence of optimal outcome-dependent splitting in the adaptive deep regression forest. As a result, each weight $w_i$ now depends on all outcomes $\{Y_j\}_{j=1}^n$, and the terms $w_{i^*}\varepsilon_{i^*}$ and $\sum_{i\neq i^*}w_i\varepsilon_i$ can be dependent even conditional on the covariates. Thus, even if the closest observation receives a nonvanishing weight $w_{i^*}$, other observations may offset its contribution.

The intuition for why the estimator is nevertheless inconsistent is as follows. First, let $N_i$ denote the number of times observation $i$ appears in a bootstrap sample and $D_i$ an indicator variable of whether observation $i$ is in the terminal node associated with $x_0$ ($D_i=1$) or not ($D_i=0$). The weights in the conditional mean formula \eqref{eq: conditional mean formula} then take the following form:
\begin{equation}\label{eq: weight}
  w_i := E\left[\left.\frac{N_iD_i}{\sum_{j=1}^n N_jD_j}\;\right\vert\; \{(X_j,Y_j)\}_{j=1}^n\right].
\end{equation}
Thus, $w_{i^*}$ is still bounded away from zero. Indeed, whenever observation $i^*$ appears in the bootstrap sample, it belongs to the terminal node associated with $x_0$. Moreover, this node either contains only copies of observation $i^*$ or contains fewer than $s$ observations, counting bootstrap multiplicities. Observation $i^*$ therefore receives at least $1/s$ of the weight in that tree, and so $w_{i^*}\geq (1-1/e)/s$.

Second, the weights assigned to observations farther away from $x_0$ decay sufficiently fast with their rank distance from $x_0$. Indeed, for observation $i$ to belong to the terminal node associated with $x_0$, the bootstrap sample must contain fewer than $s$ observations with covariate values between $x_0$ and $X_i$, counting multiplicities. Hence, if there are $r$ such observations in the original sample, we can show that $w_i\leq C_s/(1+r)^2$, where $C_s$ depends only on $s$.

Third, consider the $K$ observations closest to $x_0$ on each side of $x_0$, for a fixed $K$ to be chosen later. For large $n$, there is a probability bounded away from zero that the outcomes of all these observations exceed $f(x_0)$ by a fixed positive amount. In turn, on this event, these nearby observations agree with the closest one in the sense that all their contributions to $\sum_i w_i(Y_i-f(x_0))$ have the same sign, and $w_{i^*}(Y_{i^*} - f(x_0))$ is bounded below from zero. In addition, by the weight decay, the expected absolute contribution of the remaining observations is decreasing with $K$. Thus, by choosing $K$ sufficiently large (but independent of $n$), we obtain an event of probability bounded away from zero on which the observations farther away cannot offset even half the contribution of the nearby observations, leading to the inconsistency of the random forest estimator.

In the Appendix, we first prove a version of the result under independence of $\varepsilon$ and $X$ and unbounded $\varepsilon$, which simplifies the proof (Theorem~\ref{thm: main}). We then extend the arguments to prove the general version of Theorem~\ref{thm: main 2}.

\paragraph{Bias and Variance.} Although Theorem \ref{thm: main 2} directly establishes a probability bound for the inconsistency result, the arguments in the proof can also be used to show that the variance of the random forest estimator is bounded away from zero. We summarize this result in the following lemma.

\begin{lemma}\label{lemma: variance bound}
  Under the assumptions of Theorem \ref{thm: main 2},
  \begin{equation*}
    \Var\left(\widehat f^{\mathrm{RF}}_{n, B}(x_0)\right) \geq c_v
  \end{equation*}
  for all $n\geq n_0$ and some constants $c_v>0$ and $n_0$ that are independent of $n$ and $B$.
\end{lemma}

Unlike the variance, the bias of the estimator may or may not tend to zero as the sample size grows. To see this, suppose that the assumptions of Theorem \ref{thm: main 2} hold. Then, from \eqref{eq: error-decomposition}, we obtain the following decomposition of the bias:
\begin{equation*}
  E\left[\widehat f^{\mathrm{RF}}_{n, B}(x_0)\right]- f(x_0) = E\left[\sum_{i=1}^n w_i\bigl(f(X_i)-f(x_0)\bigr)\right] + E\left[\sum_{i=1}^n w_i\varepsilon_i\right].
\end{equation*}
The first term is a smoothing bias that, for any fixed node size, tends to zero as the sample size grows. The second term is equal to zero when the weights $w_i$ do not depend on the outcomes. This is the case for fully grown trees ($s=2$). Therefore, in these cases, the deep random forest estimator is asymptotically unbiased. For larger values of $s$, terminal nodes may contain observations with several distinct covariate values. The weights $w_i$ then depend on the outcomes through the location of the splits, and the second term may be nonzero. For instance, Lemma~\ref{lem:bias} in the Appendix provides a data-generating process for which the estimator based on $s=3$ and ties broken by choosing the smallest minimizer is asymptotically biased. On the other hand, if $f(x)$ is constant and the distribution of $\varepsilon | X=x$ is symmetric about $0$ for all $x\in\mathcal X$, then the deep random forest estimator is unbiased for any value of $s$, provided that ties in \eqref{eq: def of splitting point} are broken by a reflection-invariant rule, such as choosing the smallest minimizer; see Lemma~\ref{lem: unbiasedness} in the Appendix.

Figure~\ref{fig: regression RF} shows the sampling distribution of the deep regression random forest estimator $\widehat f^{\mathrm{RF}}_{n,B}(x_0)$ in a simulation experiment. The data are generated such that the regression function is flat and the regression errors are symmetric, so that the estimator is unbiased. This can be seen in the sampling distribution: for all sample sizes, it is approximately centered at the true value. On the other hand, the variance of the estimator is approximately the same for all sample sizes, it does not decrease with sample size and the estimator's distribution does not concentrate around the true value as the sample size grows.

\begin{remark}
Textbook treatments of random forests often present an argument about how averaging many trees reduces variance, but also that there is a variance floor in the sense that averaging many trees cannot reduce the variance below a certain level (e.g., p. 588 in \cite{HTF09}). This argument does not establish inconsistency of the random forest estimator because that argument is made for a fixed sample size. Lemma~\ref{lemma: variance bound} shows that the variance of the estimator does not tend to zero even if we average arbitrarily many trees and the sample size grows.\QEDA
\end{remark}

\begin{remark}%
\label{rem: practical modification}
  In practice, a node $\{(X_i,Y_i)\}_{i\in I}$ is sometimes declared terminal, and is not split further, if the split does not improve the value of the criterion function:
  $$
  \sum_{i\in I}\Big( (Y_i - \bar Y^l(t))^2 \mathbf 1\{X_i < t\} + (Y_i - \bar Y^r(t))^2 \mathbf 1\{X_i > t\} \Big) = \sum_{i\in I} \left( Y_i - \frac{1}{|I|}\sum_{j\in I}Y_j \right)^2,\ \text{for all }t\in\mathcal S_{\mathrm{PSR}}.
  $$
  However, such a modification does not change the final estimator $\widehat f^{\mathrm{RT}}(x_0;\{(X_i,Y_i)\}_{i=1}^n)$ since the equality above implies that
  $$
  \frac{\sum_{j\in I}Y_j\mathbf 1\{X_j = X_i\}}{\sum_{j\in I}\mathbf 1\{X_j = X_i\}} = \frac{1}{|I|}\sum_{j\in I}Y_j,\quad\text{for all }i\in I.
  $$
  Therefore, our inconsistency result also applies to an estimator employing this modified splitting rule.
  \QEDA
\end{remark}

\begin{remark}[Tie-Breaking]\label{rem: tie-breaking}
The minimization problem in \eqref{eq: def of splitting point} may have multiple solutions. For example, if all outcomes in a node are equal, then all candidate split points attain the same value of the criterion. More generally, ties occur with positive probability whenever the outcome is discrete. Natural tie-breaking rules choose the smallest minimizer, the largest minimizer, or a minimizer drawn at random. Theorem~\ref{thm: main 2}, as well as its analogues for classification random forests and causal forests in Theorems~\ref{thm: classification random forest} and~\ref{thm: causal forest} below, holds for any tie-breaking rule, deterministic or randomized. For a randomized rule, we require the randomization to be independent of the data and across trees, and probabilities and expectations are then also taken with respect to this randomization. The reason is that our proofs never use which candidate split point is selected at a nonterminal node. They only use the fact that a terminal node contains no candidate split point. This fact alone restricts which observations can belong to the terminal node associated with $x_0$, no matter how the splits leading to this node were chosen. For the same reason, our inconsistency results do not depend on the particular splitting criterion either; see also Remark~\ref{rem: similarity}. By contrast, our results on the bias of the estimator are stated for specific tie-breaking rules: Lemma~\ref{lem: unbiasedness} requires a reflection-invariant rule, and the example in Lemma~\ref{lem:bias} uses the rule that chooses the smallest minimizer. Finally, the rule for choosing among several terminal nodes closest to $x_0$ in the definition of $I(x_0)$ is irrelevant for our results because, under \ref{as: continuity 2}, such ties occur with probability zero.
\QEDA
\end{remark}

\begin{remark}\label{rem: software}
  The definition of the deep regression random forest estimator in this section coincides with popular software implementations. For instance, our estimator with node-size parameter $s$ coincides with \texttt{randomForest()} in the R package \texttt{randomForest} (version 4.7-1.2) with \texttt{nodesize} set equal to $s-1$, whose default value is \texttt{nodesize}=5,\footnote{More precisely, the two estimators coincide whenever $n\geq s$. If $n<s$, our root node is terminal, whereas \texttt{randomForest()} always attempts to split the root node. This difference is irrelevant for our asymptotic results.} and with \texttt{ranger()} in the R package \texttt{ranger} (version 0.18.0) with \texttt{min.node.size} set equal to $s-1$.\footnote{\texttt{randomForest} breaks ties in \eqref{eq: def of splitting point} randomly while \texttt{ranger} chooses the smallest minimizer.} Our estimator with $s=2$ also coincides with \texttt{RandomForestRegressor} in the Python package \texttt{scikit-learn} (version 1.9.1) with its default node-size parameters (\texttt{min\_samples\_split=2} and \texttt{min\_samples\_leaf=1}). For other values of these parameters, \texttt{scikit-learn} differs slightly from our definition: its node-size restrictions count each observation in a node only once, regardless of its bootstrap multiplicity. The simulations in Appendix~\ref{sec: appendix implementations} confirm that the different R implementations are identical (up to minor differences because each implementation draws its own bootstrap samples or because they employ different tie-breaking rules). \QEDA
\end{remark}

\begin{remark}[Child-Size Rule]\label{rem: child-size rule}
An alternative to the parent-size rule is the child-size rule, which allows a split only if both resulting child nodes contain at least $s$ observations. It corresponds to setting \texttt{min.bucket} in \texttt{ranger} and, up to how bootstrap copies of an observation are counted, to setting \texttt{min\_samples\_leaf} in \texttt{scikit-learn}. With $s=1$, it coincides with the parent-size rule with $s=2$. Theorems~\ref{thm: main 2}, \ref{thm: classification random forest}, and \ref{thm: causal forest} continue to hold under the child-size rule; see Appendix~\ref{sec: appendix child-size}.
\QEDA
\end{remark}

\subsection{Deep Classification Random Forest}\label{sec: classification forests}

Suppose that $Y \in \{1,\dots,K\}$ is a discrete outcome and $X \in \mathcal X \subset \mathbb R$ is a covariate. For $k=1,\dots,K$, let
$$
f_k(x) := P(Y=k \mid X=x),\quad x\in\mathcal X,
$$
denote the conditional class probability functions and let $\{(X_i,Y_i)\}_{i=1}^n$ be a random sample from the distribution of the pair $(X,Y)$. In this section, we study classification random forest estimators of $f_k(x_0)$, $k=1,\dots,K$, for a fixed point $x_0$ in the support of $X$.

As in the regression setting in the previous subsection, since $X$ is a scalar random variable, the classification random forest estimator aggregates classification tree estimators over bootstrap samples:
\begin{equation}\label{eq: classification random forest}
\widehat f^{\mathrm{CRF}}_{k,n,B}(x_0):=\frac{1}{B}\sum_{b=1}^B\widehat f^{\mathrm{CRT}}_k
(x_0;\{(X_i^{*b},Y_i^{*b})\}_{i=1}^n), \qquad k=1,\dots,K,
\end{equation}
where the notation for the bootstrap samples is the same as in the previous subsection. In turn, to describe classification tree estimators $\widehat f^{\mathrm{CRT}}_k$, we first note that they are in many ways similar to regression tree estimators, and so we make our discussion brief, emphasizing only the differences between regression and classification tree estimators. Also, to simplify notation, we define $\widehat f^{\mathrm{CRT}}_k(x_0; \{(X_i,Y_i)\}_{i=1}^n)$ and note that $\widehat f^{\mathrm{CRT}}_k(x_0; \{(X_i^{*b},Y_i^{*b})\}_{i=1}^n)$ is defined analogously. As in the regression setting, we consider classification trees based on the parent-size rule. 

For a node $\{(X_i,Y_i)\}_{i\in I}$, the set of candidate split points $\mathcal S_{\mathrm{PSR}}$ is the same as that defined for regression trees in the previous subsection. If $\mathcal S_{\mathrm{PSR}}$ is empty, the node is called terminal. Otherwise, for all $t\in\mathcal S_{\mathrm{PSR}}$, define the empirical class proportions in the left and right child nodes by
$$
\widehat p_k^l(t):=\frac{\sum_{i\in I}\mathbf 1\{Y_i=k\}\mathbf 1\{X_i<t\}}{\sum_{i\in I}\mathbf 1\{X_i<t\}}\quad\text{and}\quad
\widehat p_k^r(t):=\frac{\sum_{i\in I}\mathbf 1\{Y_i=k\}\mathbf 1\{X_i>t\}}{\sum_{i\in I}\mathbf 1\{X_i>t\}},\ k=1,\dots,K,
$$
and the corresponding Gini impurities as
$$
G^l(t):=1-\sum_{k=1}^K(\widehat p_k^l(t))^2
\quad\text{and}\quad
G^r(t):=1-\sum_{k=1}^K
(\widehat p_k^r(t))^2.
$$
The splitting rule of the classification tree is to split any nonterminal (parent) node $\{(X_i,Y_i)\}_{i\in I}$ into two (child) nodes $\{(X_i,Y_i)\}_{i\in I^l}$ and $\{(X_i,Y_i)\}_{i\in I^r}$, where $I^l := \{i\in I\colon X_i < \widehat t\}$ and $I^r := \{i\in I\colon X_i > \widehat t\}$, for
$$
\widehat t \in \arg\min_{t\in\mathcal S_{\mathrm{PSR}}}\sum_{i\in I} \left(G^l(t)\mathbf 1\{X_i<t\}+G^r(t)\mathbf 1\{X_i>t\}\right).
$$
Because the outcome is discrete, the Gini impurities take only finitely many values, and the minimizer $\widehat t$ is frequently not unique. For example, in any node in which all observations belong to the same class, every candidate split point yields $G^l(t)=G^r(t)=0$, so that all candidate split points minimize the criterion. In such a node, the choice of $\widehat t$ does not affect the estimator defined below, since all nodes obtained by splitting it contain observations from a single class only. However, ties also occur with positive probability in nodes containing observations from several classes, and different tie-breaking rules, such as choosing the smallest minimizer or a minimizer drawn at random, can then lead to different trees. As in the regression setting, we allow $\widehat t$ to be chosen among the minimizers by any tie-breaking rule, deterministic or randomized; see Remark~\ref{rem: tie-breaking}. Theorem~\ref{thm: classification random forest} below holds for any such rule because its proof does not depend on which candidate split point is selected. Starting from the full sample as the initial node, the classification tree recursively applies the splitting rule until all resulting nodes are terminal, exactly as the regression tree does.

Next, let $\{(X_i,Y_i)\}_{i\in I(x_0)}$ denote the terminal node associated with $x_0$, defined in the same way as in the previous subsection. The classification tree estimator of $f_k(x_0)$ is the fraction of observations belonging to class $k$ in this terminal node:
\[
\widehat f^{\mathrm{CRT}}_k
\left(
x_0;
\{(X_i,Y_i)\}_{i=1}^n
\right)
:=
\frac{1}{|I(x_0)|}
\sum_{i\in I(x_0)}
\mathbf 1\{Y_i=k\},
\qquad
k=1,\ldots,K.
\]
Thus, a classification tree produces estimated class probabilities, and the classification random forest averages these probabilities across trees obtained from bootstrap samples. If needed, a class prediction can subsequently be obtained by selecting the class $k$ with the largest estimated probability.

To state the main result of this section, let $\widehat f^{\mathrm{CRF}}_{k,n,B}(x_0)$ be the classification random forest estimator of $f_k(x_0)$, as defined in \eqref{eq: classification random forest}, using classification tree estimators with the node-size parameter $s$.

\begin{theorem}[Inconsistency of Deep Classification Random Forest]\label{thm: classification random forest}
Suppose that
\begin{enumerate}[label=(B\arabic*), leftmargin=4em]
\item $X$ is continuously distributed;\label{eq: classification continuity}
\item $c_f\leq f_k(x)\leq 1-c_f$ for all $(x,k)\in\mathcal X\times\{1,\dots,K\}$ and some constant $c_f\in(0,1/2)$.\label{eq: classification mean bound}
\end{enumerate}
Then there exist constants $c_1,c_2>0$ independent of $n$ and $B$ such that
$$
P\Big(|\widehat f^{\mathrm{CRF}}_{k, n, B}(x_0)-f_k(x_0)|\geq c_1\Big)\geq c_2
$$
for all $k=1,\dots,K$, for all $n\geq 1$, and for all $B\geq 1$.
\end{theorem}

\begin{figure}[!t]
    \centering
    \includegraphics[width=0.8\textwidth]{{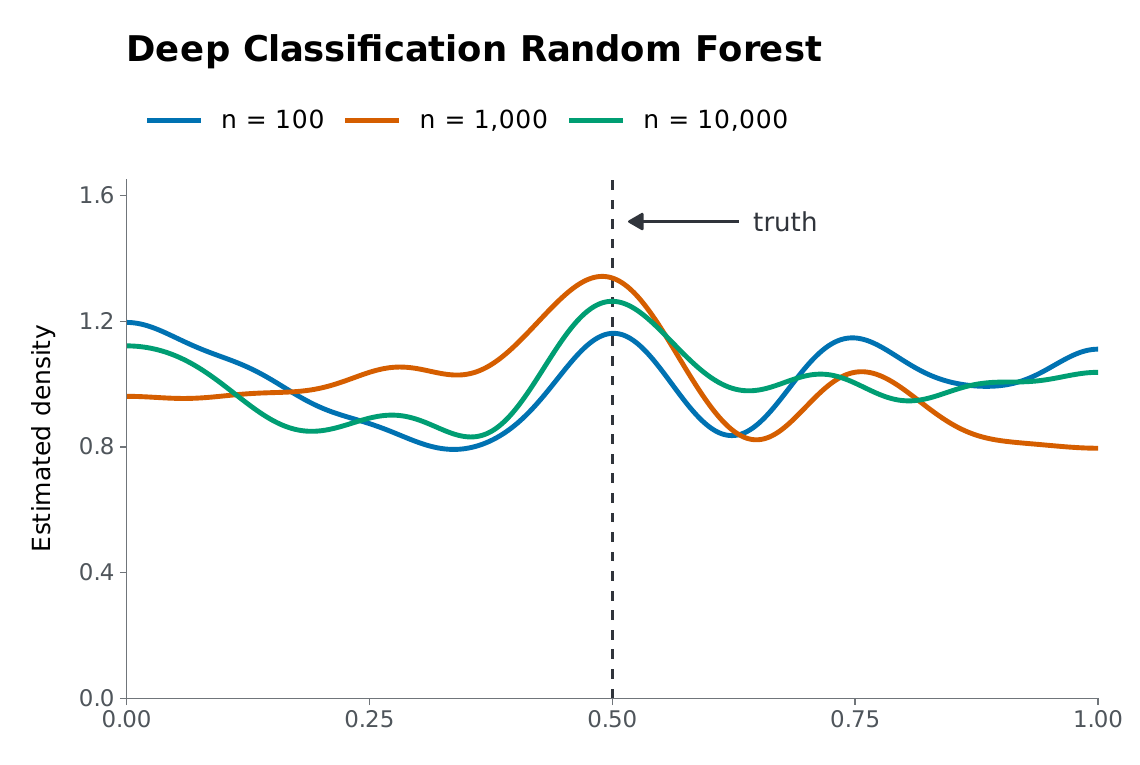}}
    \caption{Sampling distribution of the deep classification random forest estimator $\widehat f^{\mathrm{CRF}}_{k,n,B}(x_0)$ at $x_0=0.5$, $B=1{,}000$, $k=1$, parent-size rule with $s=6$, and 1,000 Monte Carlo replications. Data are generated from $Y\sim 1+\operatorname{Bernoulli}(0.5)$, $X\sim \Uniform[0,1]$ with $Y$ and $X$ independent.}
    \label{fig: classification RF}
  \end{figure}

\begin{remark}%
\label{rem: similarity}
Although classification trees use a splitting rule that is different from that of regression trees, the proof of Theorem \ref{thm: classification random forest} is quite similar to that of Theorem~\ref{thm: main 2}. In particular, the key bounds on the random forest weights are unchanged: the observation whose covariate value is closest to $x_0$ receives a weight bounded away from zero, while the weights assigned to observations farther away decay sufficiently fast with their rank distance from $x_0$. The difference enters only in the final lower-bound argument, which exploits the nondegeneracy of the conditional class probabilities rather than variation in a regression error and continuity of the conditional mean function. This shows that the inconsistency mechanism is driven primarily by the geometry of deeply grown trees and bootstrap aggregation, rather than by the particular splitting criterion used to construct the trees.
\QEDA
\end{remark}

\begin{remark}\label{rem: software classification}
  The definition of the deep classification random forest estimator in this section also coincides with popular software implementations. For instance, our estimator with $s=2$ coincides with \texttt{RandomForestClassifier} in the Python package \texttt{scikit-learn} (version 1.9.1), with \texttt{randomForest()} in the R package \texttt{randomForest} (version 4.7-1.2) and with \texttt{ranger()} in the R package \texttt{ranger} (version 0.18.0), each with its default node-size parameters. For other values of these parameters, the implementations differ slightly from our definition, for instance in how their node-size restrictions count bootstrap copies of an observation, in how they break ties in the splitting criterion, or, in \texttt{randomForest} and the default mode of \texttt{ranger}, in estimating class probabilities by the fraction of trees voting for a class. Appendix~\ref{sec: appendix implementations} shows in simulations that these are inconsequential modifications of the estimator: all implementations use node-size parameters that do not depend on the sample size and behave like our estimator as the sample size grows; in particular, their variance does not decrease.
  \QEDA
\end{remark}

\subsection{Deep Causal Forest}\label{sec: causal forests}
Consider a potential outcome framework in which $Y(1)\in\mathbb R$ and $Y(0)\in\mathbb R$ denote the potential outcomes with and without treatment, $T\in\{0,1\}$ is the treatment indicator, $Y:=TY(1)+(1-T)Y(0)$ is the realized outcome, and $X\in\mathcal X\subset\mathbb R$ is a covariate. In this framework, the Conditional Average Treatment Effect (CATE) is defined as
$$
E[Y(1)-Y(0)\mid X=x],\qquad x\in\mathcal X.
$$
Although the CATE is defined via potential outcomes, it can be identified from the observed data under two conditions: the Conditional Independence Assumption (CIA), which requires the potential outcomes $Y(0)$ and $Y(1)$ to be independent of the treatment indicator $T$ conditional on $X$, and the overlap condition, which requires $0<P(T=1\mid X=x)<1$ for all $x\in\mathcal X$. In particular, under CIA and overlap, the CATE can be rewritten as 
\begin{equation}\label{eq: cate}
\tau(x) := E[Y\mid T=1,X=x] - E[Y\mid T=0,X=x], \qquad x\in\mathcal X.
\end{equation}
In turn, the causal forest is an adaptation of the regression random forest designed to estimate the function $\tau$ in \eqref{eq: cate}. In this section, we study the causal forest estimator of $\tau(x_0)$ for a fixed point $x_0$ in the support of $X$, based on a random sample $\{(X_i,T_i,Y_i)\}_{i=1}^n$ from the distribution of $(X,T,Y)$.

As in the regression and classification settings in the previous subsections, since $X$ is a scalar random variable, the causal forest estimator aggregates causal tree estimators over bootstrap samples:
\begin{equation}\label{eq: causal forest}
\widehat\tau^{\mathrm{CaF}}_{n, B}(x_0) := \frac{1}{B}\sum_{b=1}^B\widehat\tau^{\mathrm{CaT}}(x_0;\{ (X_i^{*b},T_i^{*b},Y_i^{*b}) \}_{i=1}^n),
\end{equation}
where each causal tree estimator $\widehat\tau^{\mathrm{CaT}}(x_0;\{ (X_i^{*b},T_i^{*b},Y_i^{*b}) \}_{i=1}^n)$ recursively partitions the full bootstrap sample into terminal nodes using the parent-size rule. In turn, there are three main differences between causal trees and regression/classification trees: (i) the set of candidate split points, (ii) the criterion used to select the split point at each nonterminal node and (iii) the estimator constructed from the terminal node associated with $x_0$. Below, we describe these differences in detail. As in the previous subsections, to simplify notation, we focus on the causal tree $\widehat\tau^{\mathrm{CaT}}(x_0; \{(X_i,T_i,Y_i)\}_{i=1}^n)$ based on the original sample instead of the ones based on the bootstrap samples.

For a node $\{(X_i,T_i,Y_i)\}_{i\in I}$, let $\mathcal S_{\mathrm{PSR}}$ be defined as in \eqref{eq: PSR candidate split points}, where we ignore the $T_i$ component, and set
\begin{align*}
&\mathcal S_{\mathrm{PSR}}^{\mathrm{CaT}} := \bigg\{t\in\mathcal S_{\mathrm{PSR}}\colon \sum_{i\in I}T_i\mathbf 1\{X_i < t\}\geq 1, \ \sum_{i\in I}(1-T_i)\mathbf 1\{X_i < t\} \geq 1, \\
&\qquad\qquad\qquad\qquad\qquad\qquad \sum_{i\in I}T_i\mathbf 1\{X_i > t\} \geq 1, \sum_{i\in I}(1-T_i)\mathbf 1\{X_i > t\}\geq 1\bigg\}.
\end{align*}
The set of candidate split points of the causal tree is $\mathcal S_{\mathrm{PSR}}^{\mathrm{CaT}}$. In words, this means that the causal tree restricts the set of candidate split points used by regression and classification trees by requiring that both left and right child nodes contain at least one treated unit and at least one untreated unit.

If $\mathcal S_{\mathrm{PSR}}^{\mathrm{CaT}}$ is empty, the node is called terminal. Otherwise, for all $t\in\mathcal S_{\mathrm{PSR}}^{\mathrm{CaT}}$, let
$\widehat\tau^l(t)$ and $\widehat\tau^r(t)$ denote the estimated average treatment effects in the
corresponding left and right child nodes:
$$
\widehat\tau^l(t) := \frac{\sum_{i\in I}T_iY_i\mathbf 1\{X_i < t\}}{\sum_{i\in I}T_i\mathbf 1\{X_i < t\}} -  \frac{\sum_{i\in I}(1-T_i)Y_i\mathbf 1\{X_i < t\}}{\sum_{i\in I}(1-T_i)\mathbf 1\{X_i < t\}}
$$
and
$$
\widehat\tau^r(t) := \frac{\sum_{i\in I}T_iY_i\mathbf 1\{X_i > t\}}{\sum_{i\in I}T_i\mathbf 1\{X_i > t\}} -  \frac{\sum_{i\in I}(1-T_i)Y_i\mathbf 1\{X_i > t\}}{\sum_{i\in I}(1-T_i)\mathbf 1\{X_i > t\}}.
$$
The splitting rule of the causal tree is to split any nonterminal (parent) node $\{(X_i,T_i,Y_i)\}_{i\in I}$ into two (child) nodes $\{(X_i,T_i,Y_i)\}_{i\in I^l}$ and $\{(X_i,T_i,Y_i)\}_{i\in I^r}$, where $I^l := \{i\in I\colon X_i < \widehat t\}$ and $I^r := \{i\in I\colon X_i > \widehat t\}$, for
$$
\widehat t \in \arg\max_{t\in\mathcal S_{\mathrm{PSR}}^{\mathrm{CaT}}} \left(\sum_{i\in I}\mathbf 1\{X_i<t\}\right)\left(\sum_{i\in I}\mathbf 1\{X_i>t\}\right)(\widehat\tau^l(t)-\widehat\tau^r(t))^2.
$$
The maximizer $\widehat t$ need not be unique. For example, if all treated units in a node have the same outcome and all untreated units in the node have the same outcome, then $\widehat\tau^l(t)=\widehat\tau^r(t)$ for all $t\in\mathcal S_{\mathrm{PSR}}^{\mathrm{CaT}}$, so that every candidate split point maximizes the criterion. When the outcome is discrete, such ties occur with positive probability. As in the regression and classification settings, we allow $\widehat t$ to be chosen among the maximizers by any tie-breaking rule, deterministic or randomized; see Remark~\ref{rem: tie-breaking}. Theorem~\ref{thm: causal forest} below holds for any such rule. Starting from the full sample as the initial node, the causal tree recursively applies this splitting rule until all resulting nodes are terminal.

Further, let $\{(X_i,T_i,Y_i)\}_{i\in I(x_0)}$ denote the terminal node associated with $x_0$, defined
as in the previous subsections, where we again ignore the $T_i$ component. The causal tree estimator of $\tau(x_0)$ is then constructed from
the treated and untreated observations belonging to this terminal node:
\begin{equation}\label{eq: causal tree formula}
\widehat\tau^{\mathrm{CaT}}\left(x_0;\{(X_i,T_i,Y_i)\}_{i=1}^n\right):=\frac{\sum_{i\in I(x_0)}T_iY_i}
{\sum_{i\in I(x_0)}T_i}-\frac{\sum_{i\in I(x_0)}(1-T_i)Y_i} {\sum_{i\in I(x_0)}(1-T_i)},
\end{equation}
unless all treatment indicators $T_i$ in the sample $\{(X_i,T_i,Y_i)\}_{i=1}^n$ are identical. In that case, the expression in \eqref{eq: causal tree formula} is undefined, and we simply set
$\widehat\tau^{\mathrm{CaT}}\left(x_0;\{(X_i,T_i,Y_i)\}_{i=1}^n\right):=0$. The causal forest averages these treatment effect estimates across trees obtained from bootstrap samples.

To state the main result of this section, let $\widehat \tau^{\mathrm{CaF}}_{n,B}(x_0)$ be the causal forest estimator of $\tau(x_0)$, as defined in \eqref{eq: causal forest}, using causal tree estimators with the node-size parameter $s$. In addition, introduce the conditional mean functions
$$
f_j(x) := E[Y\mid T=j,X=x],\quad x\in\mathcal X,
$$
for $j\in\{0,1\}$.
\begin{theorem}[Inconsistency of Deep Causal Forest]\label{thm: causal forest}
Suppose that
\begin{enumerate}[label=(C\arabic*), leftmargin=4em]
\item $X$ is continuously distributed;\label{as: continuity causal}
\item $c_p \leq P(T=1\mid X=x) \leq 1-c_p$ for all $x\in\mathcal X$ and some constant $c_p>0$;\label{as: overlap condition causal}
\item $\sup_{x\in\mathcal X}E[Y^2\mid T=j,X=x]\leq C_Y^2$ for all $j\in\{0,1\}$ and some constant $C_Y>0$;\label{as: expectation squared upper bound causal}
\item $\inf_{x\in\mathcal X}P(Y\geq C_{Y}+c_{m,1}\mid T=1,X=x)\geq c_{m,1}$ for some constant $c_{m,1}>0$;\label{as: probability upper bound causal}
\item $\inf_{x\in\mathcal X}P(Y\leq -C_{Y}\mid T=0,X=x)\geq c_{m,0}$ for some constant $c_{m,0}>0$.\label{as: probability lower bound causal}
\end{enumerate}
Then there exist constants $n_0\geq 1$ and $c_1,c_2>0$ independent of $n$ and $B$ such that
$$
P\Big(|\widehat \tau^{\mathrm{CaF}}_{n, B}(x_0)-\tau(x_0)|\geq c_1\Big)\geq c_2
$$
for all $n\geq n_0$ and for all $B\geq 1$.
\end{theorem}

\begin{figure}[!t]
    \centering
    \includegraphics[width=0.8\textwidth]{{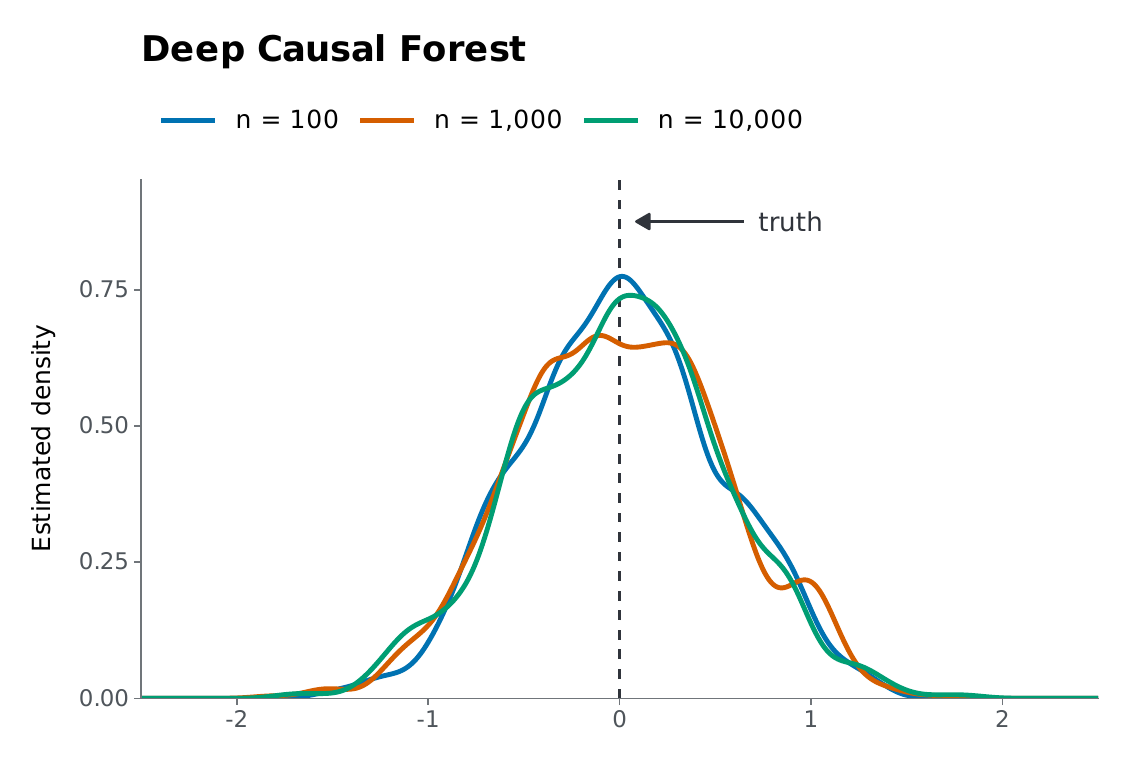}}
    \caption{Sampling distribution of the deep causal forest estimator $\widehat \tau^{\mathrm{CaF}}_{n,B}(x_0)$ at $x_0=0.5$, $B=1{,}000$, parent-size rule with $s=6$, and 1,000 Monte Carlo replications. Data are generated from $Y\sim N(0,0.6^2)$, $T\sim \operatorname{Bernoulli}(0.5)$, $X\sim \Uniform[0,1]$ with $Y$, $T$, and $X$ mutually independent.}
    \label{fig: causal forest}
\end{figure}

This theorem shows that the inconsistency phenomenon extends beyond standard regression and classification random forests. Causal trees differ in several important respects: the set of candidate split points depends on the treatment assignments, the splitting rule is designed to detect treatment-effect heterogeneity, and the causal tree estimator is constructed as a difference between treated and untreated sample averages. Nevertheless, these additional features do not eliminate the underlying problem. With a fixed node-size parameter and full-sample bootstrap aggregation, a small number of observations can continue to receive nonnegligible influence, preventing the causal forest estimator from being consistent.

\begin{remark}[Spurious Treatment Effect Heterogeneity]
  The CATE is often estimated to explore treatment effect heterogeneity by examining how $\tau(x)$ varies with $x$. Since the inconsistency of the deep causal forest estimator is accompanied by the estimator's variance not declining with the sample size, in practice one needs to be careful when interpreting the estimates. Variation in the estimator across different covariate values may reflect statistical uncertainty in the estimator rather than variation in the CATE. In this sense, treatment effect heterogeneity implied by the deep causal forest estimator may be spurious.\QEDA
\end{remark}

\section{Implications for Double Machine Learning}\label{sec: dml}
In this section, we discuss implications of our inconsistency results for Double Machine Learning (DML), which is a leading approach to causal estimation and inference in high-dimensional models \citep{CCDDHNR18}. 

In the previous section, we showed that deep random forest estimators are inconsistent. Therefore, it is natural to expect that two-step estimation procedures that use deep random forests in the first step should also be inconsistent. In this section, we first show that this need not be the case, but obtaining consistency requires a careful construction of the second step. Second, even if the two-step procedure is consistent, we then show that inference based on the usual asymptotic limiting theory for DML may be invalid.

We show these results in the concrete setting of estimating the Average Treatment Effect (ATE) under unconfoundedness, using the Augmented Inverse Probability Weighting (AIPW) estimator. We view this as a canonical example of the DML approach and expect our results to generalize. 

Consider the potential outcome framework of Section~\ref{sec: causal forests} and assume CIA and overlap hold. The parameter of interest is the ATE:
\[
\theta_0:=E[Y(1)-Y(0)]=E[\tau(X)]=E[f_1(X)-f_0(X)],
\]
where $f_t(x):=E[Y|T=t,X=x]$ for $t\in\{0,1\}$. Let
$p(x):=P(T=1|X=x)$ denote the propensity score. For functions $g_0$, $g_1$,
and $q$ with $0<q(x)<1$, define the doubly robust score
\begin{equation}\label{eq: dml score}
\psi(Z;g_0,g_1,q)
:=g_1(X)-g_0(X)
+\frac{T\{Y-g_1(X)\}}{q(X)}
-\frac{(1-T)\{Y-g_0(X)\}}{1-q(X)},
\end{equation}
where $Z:=(X,T,Y)$, so that
$E[\psi(Z;f_0,f_1,p)]=\theta_0$.

Let $\{Z_i\}_{i=1}^n$ and $\{Z_i^e\}_{i=1}^m$ be independent random
samples from the distribution of $Z$. We use the first sample (the ``training'' sample) to estimate
the nuisance functions and the second sample (the ``evaluation'' sample) to average the estimated
score. In particular, for each $t\in\{0,1\}$, let $\widehat f_t$ be the deep
regression random forest estimator of Section~\ref{sec: regression forests} obtained on the $N_t=\sum_{i=1}^n\mathbf 1\{T_i=t\}$ observations from $\{(X_i,Y_i)\}_{i=1}^n$ that satisfy $T_i=t$, using $B_t$ bootstrap samples and fixed node-size parameter $s_t$. Let $\widetilde p_n$ be
the deep classification random forest estimator of Section~\ref{sec: classification forests}
obtained on $\{(X_i,T_i)\}_{i=1}^n$, where $T_i$ plays the role of the outcome, using $B_p$ bootstrap samples and fixed node-size parameter $s_p$.

For a fixed parameter $\delta\in[0,1/2)$, we define the trimmed propensity score estimator
\[
\widehat p_{n,\delta}(x):
=\min\{1-\delta,\max\{\delta,\widetilde p_n(x)\}\},
\qquad x\in\mathcal X,
\]
which replaces estimated propensities outside of $[\delta,1-\delta]$ by $\delta$ or $1-\delta$, respectively. Then, let the AIPW estimator be
\begin{equation}\label{eq: dml estimator}
\widehat\theta_{n,m}^{\delta}
:=\frac1m\sum_{i=1}^m\widehat\psi_i^\delta,\qquad \text{with }\qquad\widehat\psi_i^\delta
:=\begin{cases}
\psi(Z_i^e;\widehat f_0,\widehat f_1,\widehat p_{n,\delta}) & \text{if } \widehat p_{n,\delta}(X_i^e)\notin\{0,1\}\\
0 & \text{otherwise} 
\end{cases}
\end{equation}
If one of the two training treatment arms is empty, i.e. $N_0=0$ or $N_1=0$, then set $\widehat f_0(x)=\widehat f_1(x)=0$ for every $x\in\mathcal X$, $\widehat\psi_i^\delta=0$ for every $i=1,\ldots,m$, and $\widehat\theta_{n,m}^\delta=0$. Under
overlap, this event has probability decreasing exponentially in $n$.

Throughout the asymptotic results below, both $n$ and $m$ tend to infinity. The first result considers deep regression random forests with $s_0=s_1=2$, but the (fixed) node-size parameter $s_p$ of the deep classification random forest is unrestricted.

\begin{figure}[!t]
  \centering
  \AIPWfigure{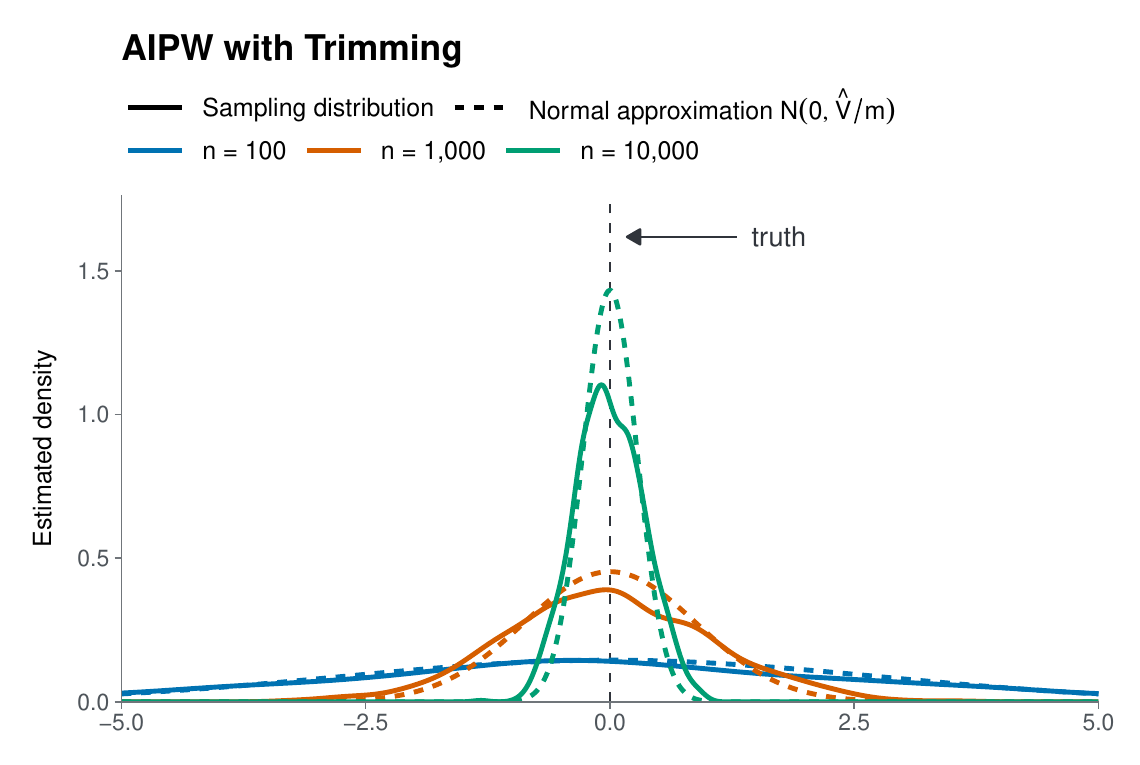}
  \caption{Sampling distribution of the AIPW estimator $\widehat\theta_{n,m}^{\delta}$ with trimming parameter $\delta=0.01$, evaluation sample size equal to the training sample size ($m=n$), and 1,000 Monte Carlo replications. The nuisance functions are estimated by deep random forests with fully grown trees ($s_0=s_1=s_p=2$) and $B_0=B_1=B_p=1{,}000$ bootstrap samples. Dashed lines show the normal approximation $N(0,\widehat V_{n,m}^{\delta}/m)$, with $\widehat V_{n,m}^{\delta}$ from \eqref{eq: dml variance} averaged over the replications. Data are generated from \eqref{eq: dml gaussian}.}
  \label{fig: AIPW trim rho 1}
\end{figure}

\begin{theorem}[Consistency of DML with Trimming]\label{thm: dml consistency}
  Suppose that $\hat{f}_0$ and $\hat{f}_1$ are implemented with $s_0=s_1=2$ and that the following conditions hold:
\begin{enumerate}[label=(E\arabic*),leftmargin=4em]
  \item $X$ has support $[0,1]$ and a density bounded below by a constant
  $c_X>0$;\label{as: dml density}
  \item $c_p\le p(x)\le1-c_p$ for all $x\in[0,1]$ and some constant
  $c_p>0$;\label{as: dml overlap}
  \item $|f_t(x)-f_t(x')|\le L_f|x-x'|$ for all $x,x'\in[0,1]$,
  $t\in\{0,1\}$, and some constant $L_f>0$;\label{as: dml smoothness}
  \item $\sup_{x\in[0,1],\,t\in\{0,1\}}E[Y^2|T=t,X=x]\le C_Y^2$
  for some constant $C_Y>0$.\label{as: dml moments}
  \end{enumerate}
  Then, for $\delta\in(0,1/2)$,
\begin{equation}\label{eq: dml mse}
E\left[\left(\widehat\theta_{n,m}^{\delta}-\theta_0\right)^2\right]
\le C\left(\frac1n+\frac1m\right),
\end{equation}
where $C>0$ is some constant independent of $n$, $m$, $B_0$, $B_1$, and $B_p$.
\end{theorem}

Theorem~\ref{thm: dml consistency} implies consistency of the AIPW estimator with trimming (i.e., $\delta>0$) whenever both sample sizes diverge, without restricting their relative growth. Notably, the result is established under conditions under which all three first-step estimators may be inconsistent. This result differs from the well-known double-robustness property of the AIPW estimator, which requires that at least one of $(\hat{f}_0,\hat{f}_1)$ or $\widetilde{p}_n$ is consistent. Figure~\ref{fig: AIPW trim rho 1} illustrates the consistency result by showing that the estimator's sampling distribution concentrates around the true value of the ATE as the sample size grows.

The reason for the consistency of the AIPW estimator with trimming, even when the deep random forest estimators in the first step are inconsistent, is that the ATE involves averaging over the covariate
distribution. Informally, let $\mathcal A_n$ contain all randomness in the AIPW estimator apart from the evaluation sample $\{Z_i^e\}_{i=1}^m$, so that $E[\widehat\theta_{n,m}^{\delta}|\mathcal A_n]$ is an expectation only over $\{Z_i^e\}_{i=1}^m$. On the event that $N_0N_1>0$, a direct calculation gives
\begin{equation}\label{eq: dml bias}
E\left[\left.\widehat\theta_{n,m}^{\delta}\right\vert\mathcal A_n\right]-\theta_0
=\int(\widehat p_{n,\delta}(x)-p(x))
\left\{
\frac{\widehat f_1(x)-f_1(x)}{\widehat p_{n,\delta}(x)}
+\frac{\widehat f_0(x)-f_0(x)}{1-\widehat p_{n,\delta}(x)}
\right\}\,dF_X(x),
\end{equation}
where $F_X$ denotes the distribution of $X$. To understand why the right-hand side of \eqref{eq: dml bias} is small even when all three first-step estimators are inconsistent, recall that the inconsistency of deep regression random forests stems from their nonvanishing variance rather than from their bias. For a given evaluation point $x$, a deep regression random forest assigns nonnegligible weights to a few training observations close to $x$. As $x$ varies over the covariate space, however, different training observations receive large weights. Thus, although the weight assigned to an individual observation may be large at a given evaluation point, it is small after integration over the covariate distribution. In effect, integration over $x$ averages out the noise in the outcomes of the training observations that the deep random forest fails to average out at any given $x$.

Importantly, this averaging mechanism continues to operate when the outcome regression errors are multiplied by the functions of the estimated propensity score appearing in \eqref{eq: dml bias}. Indeed, for fully grown outcome regression trees, the forest weights, like the propensity score estimator, depend on the covariates and treatment indicators in the training sample but not on the outcomes. Consequently, conditional on the training covariates, treatment indicators, and bootstrap draws, the right-hand side of \eqref{eq: dml bias} can be decomposed into a small smoothing bias and a weighted sum of independent mean-zero outcome disturbances. Trimming ensures that the propensity-dependent multipliers are bounded, so that the weights in this sum remain small after integration over $x$. The proof establishes that the resulting conditional bias has a mean square of order $1/n$, while averaging over the independent evaluation sample contributes order $1/m$ to the mean squared error of the AIPW estimator.

Next, the heuristic discussion above already suggests that trimming may play an important role. Assuming that the overlap condition holds, if the propensity score estimator were uniformly consistent, trimming would not be necessary for consistency of the AIPW estimator. However, when it is inconsistent like the deep random forest, then it may take values in neighborhoods of $0$ and $1$ with nonnegligible probability, which in turn may lead to inconsistency of the AIPW estimator. We now formalize this point. 

Consider the data-generating process
\begin{equation}\label{eq: dml gaussian}
\begin{gathered}
X\sim\Uniform[0,1],\qquad T\sim\operatorname{Bernoulli}(1/2),\qquad
\varepsilon\sim N(0,1),\\
X,\ T,\ \varepsilon\text{ are mutually independent},\qquad
Y(0)=Y(1)=\varepsilon.
\end{gathered}
\end{equation}
Here CIA holds, $\theta_0=0$, $p(x)=1/2$, and $f_0(x)=f_1(x)=0$ for all $x\in\mathcal X$. In particular, conditions \ref{as: dml density}--\ref{as: dml moments} hold.

In this particular data-generating process, we can show that $\widehat\theta_{n,m}^{0}$, the estimator in
\eqref{eq: dml estimator} without trimming ($\delta=0$), is inconsistent for any fixed node-size parameters $s_0$, $s_1$, and $s_p$.

\begin{theorem}[Inconsistency of DML without Trimming]\label{thm: dml no trimming}
Suppose that \eqref{eq: dml gaussian} holds and that
$m=O(n)$. Suppose also that the estimator $\tilde{p}_n(x)$ uses infinitely many bootstrap samples, $B_p=\infty$. Then
\[
P\left(|\widehat\theta_{n,m}^{0}|>M\right)\to 1
\]
for every constant $M>0$.
\end{theorem}

\begin{figure}[!t]
  \centering
  \AIPWfigure{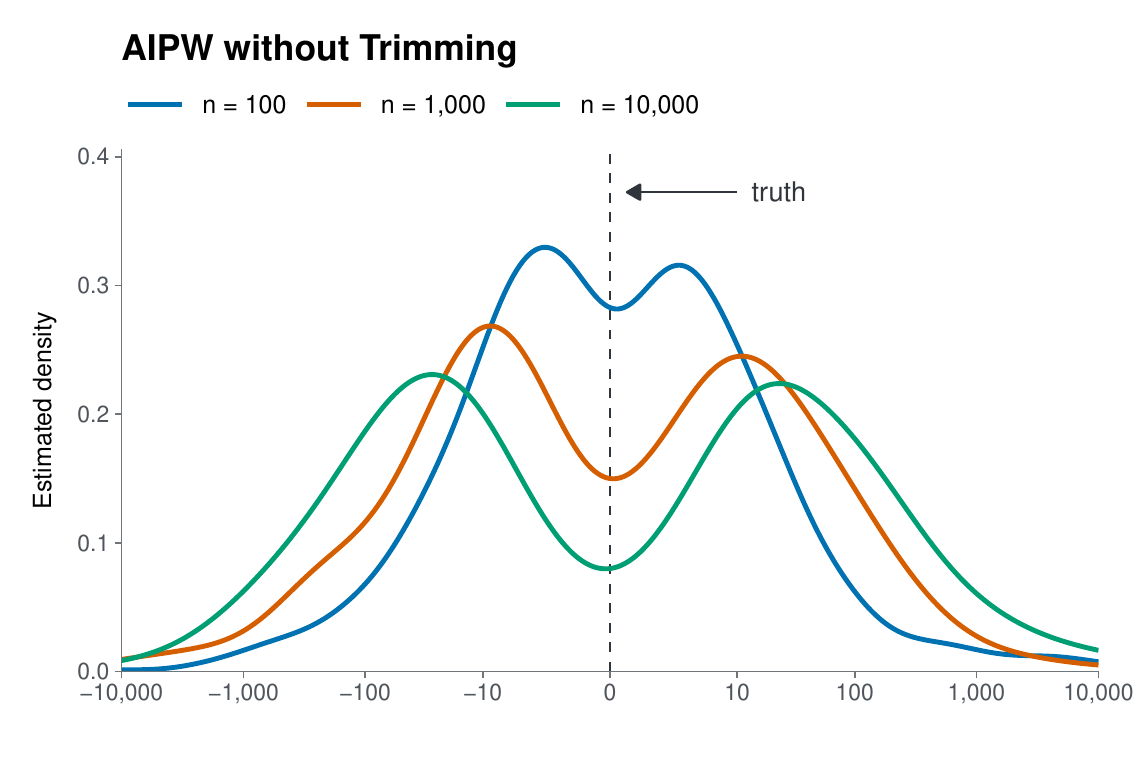}
  \caption{Sampling distribution of the AIPW estimator $\widehat\theta_{n,m}^{0}$ without trimming ($\delta=0$), evaluation sample size equal to the training sample size ($m=n$), and 1,000 Monte Carlo replications. The nuisance functions are estimated by deep random forests with fully grown trees ($s_0=s_1=s_p=2$) and infinitely many bootstrap samples, $B_0=B_1=B_p=\infty$. The horizontal axis uses the signed logarithmic scale $\operatorname{sign}(\theta)\log_{10}(1+|\theta|)$. Data are generated from \eqref{eq: dml gaussian}.}
  \label{fig: AIPW without trimming}
\end{figure}

Theorem~\ref{thm: dml no trimming} gives a counterexample in which the
absolute value of the AIPW estimator without trimming diverges in probability.
This occurs despite the conditional mean functions $f_1$, $f_0$ being constant, a constant true
propensity score bounded away from zero and one, and the propensity score estimator employing infinitely many bootstrap samples\footnote{The result is based on infinitely many bootstrap samples to ensure that the propensity score estimator lies strictly between $0$ and $1$ in large enough samples.}. Figure~\ref{fig: AIPW without trimming} shows the estimator's sampling distribution in this case. As the sample size increases, the distribution can be seen to spread out more and to assign less probability mass to bounded intervals around zero.

We now return to the AIPW estimator with trimming, which is consistent under the conditions of Theorem~\ref{thm: dml consistency}, and consider inference. Define the
empirical score variance
\begin{equation}\label{eq: dml variance}
\widehat V_{n,m}^{\delta}
=\frac1m\sum_{i=1}^m
\left(\widehat\psi_i^\delta-\widehat\theta_{n,m}^{\delta}\right)^2
\end{equation}
and
\begin{equation}\label{eq: dml interval}
C_{n,m}^{\delta}(1-\alpha)
=\left[
\widehat\theta_{n,m}^{\delta}
-z_{1-\alpha/2}\sqrt{\widehat V_{n,m}^{\delta}/m},\quad
\widehat\theta_{n,m}^{\delta}
+z_{1-\alpha/2}\sqrt{\widehat V_{n,m}^{\delta}/m}
\right],
\end{equation}
where $\alpha\in(0,1)$ and $z_u$ is the $u$th quantile of the standard
normal distribution. Here, $C_{n,m}^{\delta}(1-\alpha)$ is the standard confidence interval for the ATE, based on the asymptotic distribution of the AIPW estimator when the nuisance parameters $f_0$, $f_1$, and $p$ are consistently estimated and standard regularity conditions hold.

For the next two results, all three forests use fully grown trees, i.e., $s_0=s_1=s_p=2$. Their numbers of trees, $B_0$, $B_1$, $B_p$ may be any deterministic positive integers,
possibly depending on $n$, or infinity.

\begin{theorem}[Invalid DML Inference with Trimming]\label{thm: dml inference}
Suppose that $\hat{f}_0$, $\hat{f}_1$, $\hat{p}_{n,\delta}$ are implemented with $s_0=s_1=s_p=2$. Assume that \eqref{eq: dml gaussian} holds, and fix $\delta\in(0,1/2)$ and $\alpha\in(0,1)$. If 
$m/n\to\rho\in(0,\infty)$, then
\begin{equation}\label{eq: dml coverage}
\limsup_{n\to\infty}
P\left\{\theta_0\in C_{n,m}^{\delta}(1-\alpha)\right\}
\leq 1-\alpha-c,
\end{equation}
where $c>0$ is some constant independent of $n$, $m$, $B_0$, $B_1$, and $B_p$.
\end{theorem}

\begin{figure}[!t]
  \centering
  \AIPWfigure{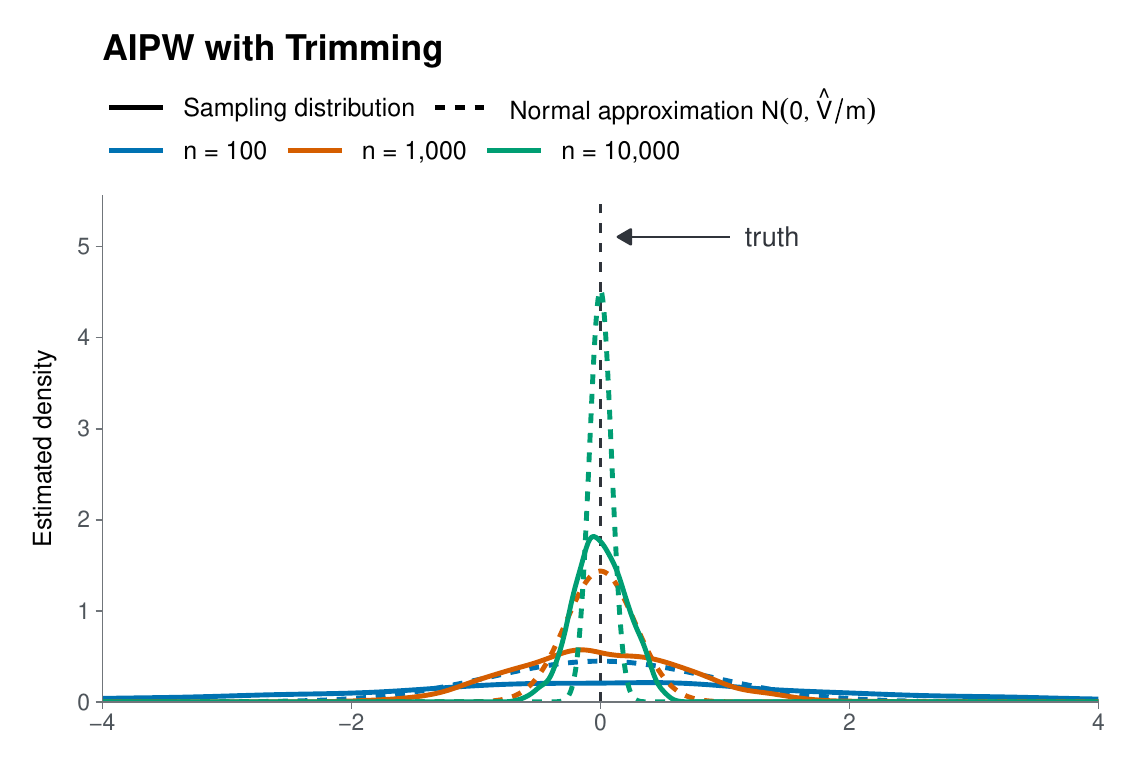}
  \caption{Sampling distribution of the AIPW estimator $\widehat\theta_{n,m}^{\delta}$ with trimming parameter $\delta=0.01$, evaluation sample size much larger than the training sample size ($m=10n$), and 1,000 Monte Carlo replications. The nuisance functions are estimated by deep random forests with fully grown trees ($s_0=s_1=s_p=2$) and $B_0=B_1=B_p=1{,}000$ bootstrap samples. Dashed lines show the normal approximation $N(0,\widehat V_{n,m}^{\delta}/m)$, with $\widehat V_{n,m}^{\delta}$ from \eqref{eq: dml variance} averaged over the replications. Data are generated from \eqref{eq: dml gaussian}.}
  \label{fig: AIPW trim rho 10}
\end{figure}

This theorem establishes asymptotic undercoverage of the DML procedure based on inconsistent deep random forests for a particularly simple data-generating process in \eqref{eq: dml gaussian} when training and evaluation sample sizes are of the same order. The undercoverage happens even though Theorem~\ref{thm: dml consistency} implies that the point estimator $\widehat\theta_{n,m}^{\delta}$ is root-$n$ consistent in this example.

To understand the source of the undercoverage, let
$\mu_n:=E[\widehat\theta_{n,m}^{\delta}|\mathcal A_n]$. Then
\begin{equation}\label{eq: dml two sources}
\widehat\theta_{n,m}^{\delta}-\theta_0
=\big(\widehat\theta_{n,m}^{\delta}-\mu_n\big)
+\big(\mu_n-\theta_0\big).
\end{equation}
The two terms represent evaluation-sample variation and training-sample
variation, respectively. The usual standard error estimates the first
contribution. In the data-generating process \eqref{eq: dml gaussian}, however, the second contribution remains nonnegligible at the root-$n$ scale. In particular, separating each
treatment arm's sample mean from its centered outcomes reveals an
independent Gaussian component in $\mu_n$ whose variance is of order
$1/n$. Propensity fluctuations prevent this component from cancelling.

Besides the sampling distribution of the AIPW estimator, Figure~\ref{fig: AIPW trim rho 1} also shows the normal distribution with variance $\widehat V_{n,m}^{\delta}/m$ centered at the true value of the ATE. This asymptotic distribution is implicitly used in the construction of the confidence interval \eqref{eq: dml interval}. The figure shows that the variance of the asymptotic approximation is too small and the interval therefore does not have nominal coverage. 

In the next result, we show that this discrepancy becomes more severe when the evaluation sample is large  relative to the training sample.

\begin{theorem}[Vanishing Coverage with a Large Evaluation Sample]
\label{thm: dml evaluation large}
Suppose that $\hat{f}_0$, $\hat{f}_1$, $\hat{p}_{n,\delta}$ are implemented with $s_0=s_1=s_p=2$. Assume that \eqref{eq: dml gaussian} holds, and fix $\delta\in(0,1/2)$. If $m/n\to\infty$, then
\[
\widehat\theta_{n,m}^{\delta}-\theta_0=O_P(n^{-1/2})
\qquad\text{and}\qquad
\left|\frac{\sqrt m(\widehat\theta_{n,m}^{\delta}-\theta_0)}
{\sqrt{\widehat V_{n,m}^{\delta}}}\right|\to_P\infty.
\]
Consequently, $P\{\theta_0\in C_{n,m}^{\delta}(1-\alpha)\}\to0$
for every fixed $\alpha\in(0,1)$.
\end{theorem}

Under the conditions of the theorem, the point estimator remains consistent, but the variance estimator $\widehat V_{n,m}^{\delta}/m$ is too small: $\widehat V_{n,m}^{\delta}=O_P(1)$ and is bounded away
from zero in probability, so the width of the interval $C_{n,m}^{\delta}(1-\alpha)$ is of order $m^{-1/2}$,
whereas training-sample variation remains of the larger order $n^{-1/2}$. Figure~\ref{fig: AIPW trim rho 10} illustrates the point that coverage of the interval $C_{n,m}^{\delta}(1-\alpha)$ deteriorates as $m/n$ increases: while Figure~\ref{fig: AIPW trim rho 1} shows sampling distributions with equal training and evaluation sample sizes ($m=n$), Figure~\ref{fig: AIPW trim rho 10} shows sampling distributions when the evaluation sample is much larger than the training sample ($m=10n$). The discrepancy between the variance in the sampling distribution and the variance from the normal approximation is substantially larger in the latter figure.

Finally, when $m/n\to0$, i.e., the evaluation sample is much smaller than the training sample, the training-sample contribution in \eqref{eq: dml two sources} becomes negligible and inference based on the standard asymptotic approximation becomes valid. We state the resulting positive inference under fairly general conditions, well beyond the data-generating process in \eqref{eq: dml gaussian}, but we return to the setting of Theorem~\ref{thm: dml consistency} in which $\hat{f}_0$ and $\hat{f}_1$ implement fully grown trees, i.e., $s_0=s_1=2$, and the (fixed) node-size parameter $s_p$ for the deep classification random forest is unrestricted.

\begin{theorem}[Valid DML Inference with a Small Evaluation Sample]
\label{thm: dml small evaluation sample}
Suppose that $\hat{f}_0$ and $\hat{f}_1$ are implemented with $s_0=s_1=2$ and fix $\delta\in(0,1/2)$. Further, suppose that \ref{as: dml density}--\ref{as: dml moments} and the following conditions hold:
\begin{enumerate}[label=(E\arabic*),leftmargin=4em,start=5]
  \item \label{as: dml higher moments}for some constants $\eta>0$ and $C_{2+\eta}<\infty$,
  $$\sup_{x\in[0,1],\,t\in\{0,1\}}E[|Y|^{2+\eta}|T=t,X=x]
  \le C_{2+\eta};$$
  \item $E[\Var(Y|X,T)]>0$.\label{as: dml positive variance}
\end{enumerate}
If $m/n\to0$, then
\[
\frac{\sqrt m(\widehat\theta_{n,m}^{\delta}-\theta_0)}
{\sqrt{\widehat V_{n,m}^{\delta}}}
\ \Longrightarrow\ N(0,1).
\]
Consequently, $P\{\theta_0\in C_{n,m}^{\delta}(1-\alpha)\}\to1-\alpha$
for every fixed $\alpha\in(0,1)$.
\end{theorem}
This theorem shows that the standard asymptotic normality result for the AIPW estimator may be recovered when the size of the evaluation sample becomes negligible relative to that of the training sample. In this theorem, Assumption~\ref{as: dml higher moments} is a standard moment condition, while Assumption~\ref{as: dml positive variance} ensures that the evaluation score has nonzero conditional variance. Both assumptions hold in the data-generating process \eqref{eq: dml gaussian}. Notably, the theorem permits all three deep random forests to be inconsistent.

\begin{figure}[!t]
  \centering
  \AIPWfigure{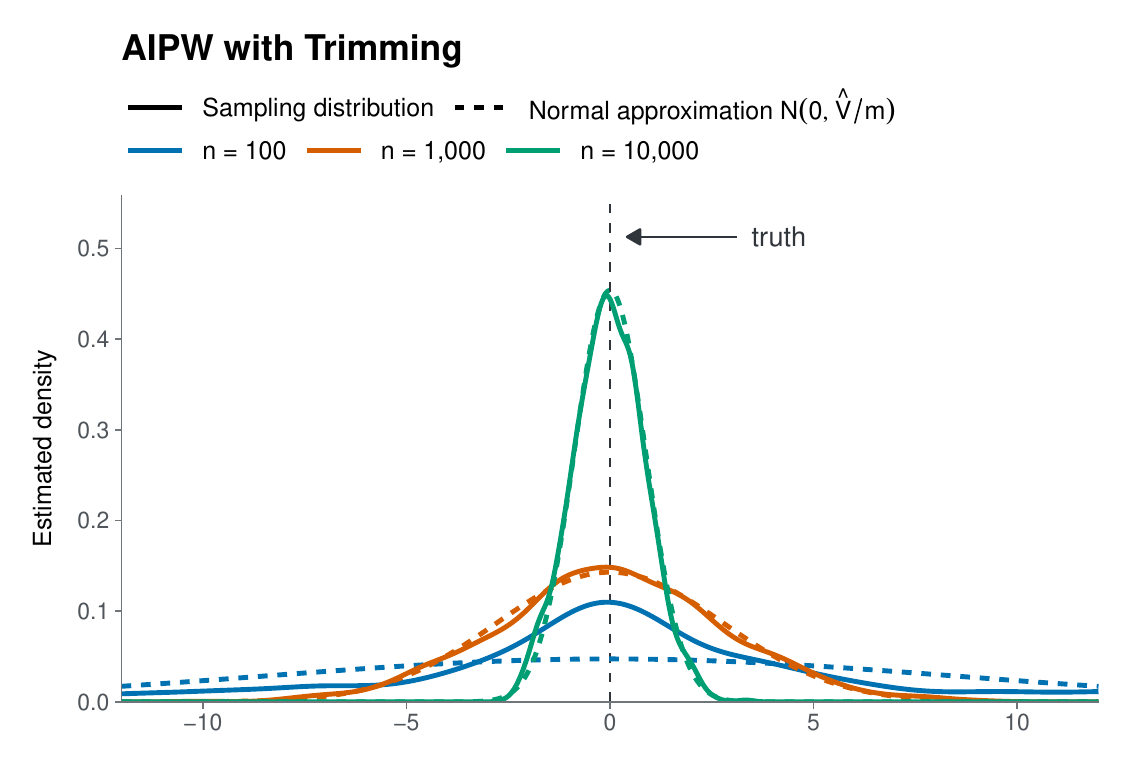}
  \caption{Sampling distribution of the AIPW estimator $\widehat\theta_{n,m}^{\delta}$ with trimming parameter $\delta=0.01$, evaluation sample size much smaller than the training sample size ($m=n/10$), and 1,000 Monte Carlo replications. The nuisance functions are estimated by deep random forests with fully grown trees ($s_0=s_1=s_p=2$) and $B_0=B_1=B_p=1{,}000$ bootstrap samples. Dashed lines show the normal approximation $N(0,\widehat V_{n,m}^{\delta}/m)$, with $\widehat V_{n,m}^{\delta}$ from \eqref{eq: dml variance} averaged over the replications. Data are generated from \eqref{eq: dml gaussian}.}
  \label{fig: AIPW trim rho 0.1}
\end{figure}

Figure~\ref{fig: AIPW trim rho 0.1} illustrates the point that coverage of the interval $C_{n,m}^{\delta}(1-\alpha)$ improves as $m/n$ decreases: while Figure~\ref{fig: AIPW trim rho 1} shows sampling distributions with equal training and evaluation sample sizes ($m=n$), Figure~\ref{fig: AIPW trim rho 0.1} shows sampling distributions when the size of the evaluation sample is much smaller than the training sample ($m=n/10$). The discrepancy between the variance in the sampling distribution and the variance from the normal approximation is substantially smaller in the latter figure.

To sum up, in this section, we have shown that the AIPW estimator with trimming may be consistent even when the first-step nuisance function estimators are not. The inconsistency of the deep random forest estimators is accompanied by their variance not vanishing as the sample size increases. This additional, nonnegligible noise is not captured by the standard asymptotic theory for the AIPW estimator. Therefore, unless the size of the evaluation sample becomes negligible relative to that of the training sample, the asymptotic theory for the AIPW estimator may lead to invalid inference.

\newpage
\appendix
\centerline{{\Large{\bf Appendix}}}
\medskip
\medskip

\section{Child-Size Rule}\label{sec: appendix child-size}

In the main text, all trees are grown under the parent-size rule. In this section, we introduce the alternative child-size rule and extend the inconsistency results of Section~\ref{sec: inconsistency} to this rule.

For a node $\{(X_i,Y_i)\}_{i\in I}$, let $J$ and $X^{(1)}<\dots<X^{(J)}$ be as in Section~\ref{sec: regression forests}. The set of candidate split points based on the {\em child-size rule} (CSR) is
\begin{equation}\label{eq: CSR candidate split points}
\begin{aligned}
\mathcal S_{\mathrm{CSR}} 
& := \bigg\{(X^{(j)} + X^{(j+1)})/2\colon j=1,\dots,J-1, \\
& \qquad\qquad\qquad\sum_{i\in I}\mathbf 1\{X_i \leq X^{(j)}\}\geq s, \ \sum_{i\in I}\mathbf 1\{X_i \geq X^{(j+1)}\}\geq s\bigg\}.
\end{aligned}
\end{equation}
Thus, a split is admissible only if both resulting child nodes contain at least $s$ observations, where, as in the main text, bootstrap copies of an observation are counted separately. The regression and classification tree estimators based on the child-size rule are defined as in Sections~\ref{sec: regression forests} and~\ref{sec: classification forests}, with $\mathcal S_{\mathrm{CSR}}$ in place of $\mathcal S_{\mathrm{PSR}}$ throughout. The causal tree estimator based on the child-size rule is defined as in Section~\ref{sec: causal forests}, with $\mathcal S_{\mathrm{CSR}}^{\mathrm{CaT}}$ in place of $\mathcal S_{\mathrm{PSR}}^{\mathrm{CaT}}$ throughout, where $\mathcal S_{\mathrm{CSR}}^{\mathrm{CaT}}$ is defined as $\mathcal S_{\mathrm{PSR}}^{\mathrm{CaT}}$ with $\mathcal S_{\mathrm{CSR}}$ in place of $\mathcal S_{\mathrm{PSR}}$.

Since every midpoint between two consecutive distinct covariate values leaves at least one observation on each side, $\mathcal S_{\mathrm{CSR}}$ with $s=1$ is empty if and only if $J=1$. Hence, the child-size rule with $s=1$ yields fully grown trees and coincides with the parent-size rule with $s=2$. In every result involving fully grown forests, including those in Section~\ref{sec: dml}, those forests can therefore equivalently be constructed under the child-size rule with $s=1$. The child-size extensions to larger node-size parameters established here concern only the inconsistency results of Section~\ref{sec: inconsistency}; we do not develop such extensions for Section~\ref{sec: dml}.

For larger values of $s$, the two rules differ. Nevertheless, Theorems~\ref{thm: main 2}, \ref{thm: classification random forest}, and \ref{thm: causal forest}, as well as Theorem~\ref{thm: main} in Appendix~\ref{sec: proofs}, hold verbatim for random forests based on the child-size rule. Their proofs, given in Appendix~\ref{sec: proofs} for each rule separately, differ only in the bounds on the forest weights; see the proofs for the child-size rule there.

The child-size rule also corresponds to popular software implementations. Our regression random forest estimator based on the child-size rule with node-size parameter $s$ coincides with \texttt{ranger()} in the R package \texttt{ranger} (version 0.18.0) with \texttt{min.bucket} set equal to $s$ and \texttt{min.node.size=1}. It is also closely related to \texttt{RandomForestRegressor} in the Python package \texttt{scikit-learn} (version 1.9.1) with \texttt{min\_samples\_leaf} set equal to $s$, whose node-size restriction, however, counts each observation in a node only once, regardless of its bootstrap multiplicity. Appendix~\ref{sec: appendix implementations} compares these implementations in simulations.

\section{Proofs}\label{sec: proofs}

\subsection{Proofs for Section~\ref{sec: regression forests}}

Before proving Theorem~\ref{thm: main 2}, we first state and prove a similar result that is easier to prove, but imposes independence of $\varepsilon$ and $X$ and that $\varepsilon$ has unbounded support. The proof of Theorem~\ref{thm: main 2} then extends the argument without those two conditions.

\begin{theorem}\label{thm: main}
  Suppose that 
  \begin{enumerate}[label=(D\arabic*), leftmargin=4em]
  \item $X$ is continuously distributed;\label{as: continuity}
  \item the support of $\varepsilon$ is unbounded;\label{as: unboundedness}
  \item $X$ and $\varepsilon$ are independent;\label{as: independence}
  \item $\sup_{x\in\mathcal X}E[Y^2\mid X = x]\leq C_Y^2$ for some constant $C_Y > 0$.\label{as: finite moment}
  \end{enumerate}
  Then
  $$
  P\Big(|\widehat f^{\mathrm{RF}}_{n,B}(x_0) - f(x_0)| \geq c_1\Big) \geq c_2
  $$
  for all $n\geq 1$ and all $B\geq 1$, where $c_1,c_2>0$ are constants that depend only on $s$, $C_Y$, and the distribution of $\varepsilon$.
\end{theorem}

\begin{proof}[Proof of Theorem \ref{thm: main} for Parent-Size Rule]
We first introduce some notation. Let $\mathcal M := \{i\in\{1,\dots, n\}\colon |X_i - x_0| \leq |X_j-x_0|\text{ for all }j=1,\dots,n\}$ be the set of minimizers of the function $i\mapsto |X_i - x_0|$ and let $i^*$ be the smallest element of $\mathcal M$. Since the event that $\mathcal M$ is not a singleton has probability zero by \ref{as: continuity}, and zero-probability events do not matter for expectation and probability calculations, we restrict attention throughout the proof to the event that $\mathcal M$ is a singleton. Similarly, since the event that some of the $X_i$ coincide has probability zero, again by \ref{as: continuity}, we also restrict attention to the event that the $X_i$ are all different. 

In addition, for all $i=1,\dots,n$, let
$$
I_i :=
\begin{cases}
\{j\in\{1,\dots, n\}\colon x_0 \leq X_j < X_i\}, \quad\text{if }X_i \geq x_0,\\
\{j\in\{1,\dots, n\}\colon X_i < X_j \leq x_0\}, \quad\text{if }X_i < x_0.
\end{cases}
$$
Observe that
\begin{equation}\label{eq: sum bound}
\sum_{i=1}^n \frac{1}{(1+|I_i|)^2} \leq \sum_{l=0}^\infty \frac{2}{(1+l)^2} < \infty
\end{equation}
since the $X_i$ are all different.

Moreover, let $\{(X_i^*,Y_i^*)\}_{i=1}^n$ be a bootstrap sample and for all $i=1,\dots, n$, let $N_i$ be the number of times observation $(X_i,Y_i)$ appears in this bootstrap sample. Also, let $\mathcal I^*(x_0)$ be the terminal node associated with $x_0$ in the regression tree underlying the estimator $\widehat f^{\mathrm{RT}}(x_0; \{(X_i^*,Y_i^*)\}_{i=1}^n)$. Finally, for all $i=1,\dots, n$, let $D_i\in\{0,1\}$ indicate whether observation $(X_i,Y_i)$ is included in $\mathcal I^*(x_0)$. (A necessary but not sufficient condition for $D_i = 1$ is that $N_i \geq 1$.) Using this notation, we have
\begin{equation}\label{eq: rf via weights}
E[\widehat f^{\mathrm{RF}}_{n,B}(x_0)\mid \{(X_i,Y_i)\}_{i=1}^n] = E[\widehat f^{\mathrm{RT}}(x_0; \{(X_i^*,Y_i^*)\}_{i=1}^n)\mid \{(X_i,Y_i)\}_{i=1}^n] = \sum_{i=1}^n w_i Y_i,
\end{equation}
where the weights $w_i$ are defined as
\begin{equation}\label{eq: weights}
w_i := E\left[\frac{N_iD_i}{\sum_{j=1}^n N_jD_j}\mid \{(X_j,Y_j)\}_{j=1}^n\right],\quad i=1,\dots, n
\end{equation}
so that $w_i\geq 0$ for all $i=1,\dots, n$ and $\sum_{i=1}^n w_i = 1$. If $\widehat t$ is selected by a randomized tie-breaking rule (see Remark~\ref{rem: tie-breaking}), the conditional expectation in \eqref{eq: weights} is also taken with respect to this randomization. None of the arguments below depend on which candidate split point is selected at a nonterminal node, so that the proof applies to any tie-breaking rule.

We now proceed in four steps. In the first step, we derive a lower bound on $w_{i^*}$. In the second step, we derive an upper bound on $w_i$ for all $i=1,\dots, n$. In the third step, we derive the lower bound on $E[|\widehat f^{\mathrm{RF}}_{n,B}(x_0) - f(x_0)|]$. In the fourth step, we complete the proof.

{\bf Step 1.} Here, we show that $w_{i^*} \geq (1/s)(1-1/e)$. To do so, assume that $N_{i^*}\geq 1$. Then $D_{i^*}=1$ by construction of the terminal node $\mathcal I^*(x_0)$ since $|X_{i^*} - x_0| < |X_j - x_0|$ for all $j=1,\dots, n$, $j\neq i^*$, whenever $\mathcal M$ is a singleton, which is assumed. Also, if $\sum_{j=1}^nN_jD_j \geq s$, then $D_j=1$ only for $j=i^*$ since otherwise the terminal node $\mathcal I^*(x_0)$ contains at least one candidate split point and thus can not be terminal. Hence, in this case, $N_{i^*}D_{i^*}/\sum_{j=1}^n N_j D_j = 1$. On the other hand, if $\sum_{j=1}^n N_jD_j < s$, then $N_{i^*}D_{i^*}/\sum_{j=1}^n N_j D_j > 1/s$. Hence, by \eqref{eq: weights},
\begin{align*}
w_{i^*} & \geq 1\cdot P\left(N_{i^*}\geq 1, \sum_{j=1}^n N_jD_j \geq s\mid \{(X_i,Y_i)\}_{i=1}^n\right) \\
&\quad + (1/s)\cdot P\left(N_{i^*}\geq 1, \sum_{j=1}^n N_jD_j <s\mid \{(X_i,Y_i)\}_{i=1}^n\right) \\
&\geq (1/s)\cdot P\left(N_{i^*}\geq 1 \mid \{(X_i,Y_i)\}_{i=1}^n\right) = (1/s)(1-(1-1/n)^n) \geq (1/s)(1-1/e),
\end{align*}
which completes Step 1.

{\bf Step 2.} Here, we show that $w_i\leq C_s/(1+|I_i|)^2$ for all $i=1,\dots,n$ and some constant $C_s>0$ depending only on $s$. To do so, observe that $w_i\leq 1$ and $|I_i|\leq n-1$, so that the inequality is trivial with any $C_s\geq 16s^2$ if $n\leq 4s$. We thus assume throughout this step that $n\geq 4s+1$. Now, fix $i=1,\dots, n$. If $|I_i|=0$, the inequality is again trivial since $C_s\geq 1$, so we also assume that $|I_i|\geq 1$. We claim that a necessary condition for $D_i=1$ is that $\sum_{j\in I_i}N_j < s$. Indeed, if $D_i=1$, then $D_j = 1$ for all $j\in I_i$ with $N_j \geq 1$. Thus, if $D_i=1$ and $\sum_{j\in I_i}N_j\geq s$, then the terminal node $\mathcal I^*(x_0)$ has at least one candidate split point and hence can not be terminal, yielding a contradiction and leading to the claim. Putting it the other way around, $\sum_{j\in I_i} N_j \geq s$ implies $D_i = 0$. Therefore, by \eqref{eq: weights},
$$
w_i \leq 1\cdot P\left( \sum_{j\in I_i}N_j < s \mid\{(X_j,Y_j)\}_{j=1}^n\right) + 0\cdot P\left( \sum_{j\in I_i}N_j \geq s \mid\{(X_j,Y_j)\}_{j=1}^n\right) = P(Z < s),
$$
where $Z$ is a binomial random variable based on $n$ Bernoulli trials and success probability $|I_i|/n$. In turn,
\begin{align*}
P(Z<s)
& = \sum_{j=0}^{s-1}P(Z=j) = \sum_{j=0}^{s-1} \binom{n}{j}\left(\frac{|I_i|}{n}\right)^j\left(1-\frac{|I_i|}{n}\right)^{n-j} \\
& \leq \sum_{j=0}^{s-1}\frac{|I_i|^j}{j!}\left(1-\frac{|I_i|}{n}\right)^{n-j}
= \sum_{j=0}^{s-1}\frac{|I_i|^j}{j!}e^{(n-j)\log(1-|I_i|/n)}\\
& \overset{(i)}{\leq} \sum_{j=0}^{s-1}\frac{|I_i|^j}{j!}e^{-(n-j)|I_i|/n} 
\overset{(ii)}{\leq} s|I_i|^se^{-(1-s/n)|I_i|} 
\overset{(iii)}{\leq} s|I_i|^s e^{-3|I_i|/4} \\
&\overset{(iv)}{\leq} \frac{s|I_i|^s}{2^{|I_i|}}\leq \frac{C_s}{(1+|I_i|)^2}
\end{align*}
for some constant $C_s\geq 16s^2$ depending only on $s$, where (i) follows from the inequality $\log(1+x)\leq x$ for all $x>-1$ and $|I_i|\leq n-1$, (ii) from $|I_i|\geq 1$ and $n-j\geq n-s$ for all $j\leq s-1$, (iii) from $n>4s$, and (iv) from $e^{3/4} > 2$. This completes Step 2.

{\bf Step 3.} Here, we show that $E[|\widehat f^{\mathrm{RF}}_{n,B}(x_0) - f(x_0)|]\geq c_e$ for some constant $c_e>0$ depending only on $s$, $C_Y$, and the distribution of $\varepsilon$. To do so, observe that for all $x\in\mathcal X$,
\begin{equation}\label{eq: step 3 f bound}
|f(x)|=|E[Y\mid X=x]| \leq E[|Y|\mid X = x] \leq (E[Y^2\mid X=x])^{1/2} \leq C_Y
\end{equation}
by Jensen's inequality and \ref{as: finite moment}. Also, again for all $x\in\mathcal X$,
\begin{equation}\label{eq: step 3 epsilon first moment conditional}
E[\varepsilon^2\mid X=x]
 \leq 
E[Y^{2}\mid X = x]
\leq 
C_Y^2
\end{equation}
by $\varepsilon = Y - E[Y\mid X]$ and \ref{as: finite moment}. Thus,
\begin{equation}\label{eq: step 3 epsilon first moment}
E[|\varepsilon|] \leq (E[\varepsilon^2])^{1/2} \leq C_Y
\end{equation}
by Jensen's inequality and \ref{as: independence}.

Now, note that by \ref{as: unboundedness}, $\varepsilon$ is unbounded either from above or from below (or from both sides). We show the argument for the case where $\varepsilon$ is unbounded from above and note that the argument for the case where $\varepsilon$ is unbounded from below is analogous. We have
\begin{align*}
E[|\widehat f^{\mathrm{RF}}_{n, B}(x_0) - f(x_0)|]
& \overset{(i)}{\geq} E[|E[\widehat f^{\mathrm{RF}}_{n, B}(x_0) - f(x_0)\mid \{(X_i,Y_i)\}_{i=1}^n]|] \\ 
& \overset{(ii)}{=} E\left[\left|\sum_{i=1}^n w_i Y_i - f(x_0)\right|\right] 
\overset{(iii)}{=} E\left[\left|\sum_{i=1}^n w_i (Y_i - f(x_0))\right|\right] \\ 
& \overset{(iv)}{\geq} E\left[\left(\sum_{i=1}^n w_i (Y_i - f(x_0))\right)_+\right]
\overset{(v)}{\geq} E\left[\left(\sum_{i=1}^n w_i \varepsilon_i - 2C_Y \right)_+\right] \\
& \overset{(vi)}{\geq} E\left[\left( w_{i^*} \varepsilon_{i^*} - \sum_{i\neq i^*} w_i|\varepsilon_i| - 2C_Y \right)_+\right] \\ 
& \overset{(vii)}{\geq} 
E\left[\left( (1/s)(1-1/e) \varepsilon_{i^*} - \sum_{i\neq i^*} \frac{C_s|\varepsilon_i|}{(1+|I_i|)^2} - 2C_Y \right)_+\right] \\ 
& \overset{(viii)}{\geq} 
E\left[\left( (1/s)(1-1/e) \varepsilon_{i^*} - \sum_{i\neq i^*} \frac{C_sE[|\varepsilon|]}{(1+|I_i|)^2} - 2C_Y \right)_+\right] \\  
& \overset{(ix)}{\geq} E\left[\left( (1/s)(1-1/e) \varepsilon - C_e \right)_+\right] \\ 
& \overset{(x)}{\geq} c_e 
\end{align*}
for some constants $c_e, C_e > 0$ depending only on $s$, $C_Y$, and the distribution of $\varepsilon$, where (i) follows from the law of iterated expectations, Jensen's inequality, and convexity of the function $x\mapsto |x|$, (ii) from \eqref{eq: rf via weights}, (iii) from the equality $\sum_{i=1}^n w_i = 1$, (iv) from the definition $(x)_+ := \max(0,x)$ for all $x\in\mathbb R$, (v) from \eqref{eq: step 3 f bound}, (vi) from the fact that weights $w_i$ satisfy $w_i\geq 0$, (vii) from Steps 1 and 2 (if $\varepsilon_{i^*}<0$, the expression on the right-hand side of (vii) is equal to zero because the subtracted terms are positive, so that the lower bound on $w_{i^*}$ from Step 1 can be used regardless of the sign of $\varepsilon_{i^*}$), (viii) from the law of iterated expectations, Jensen's inequality, convexity of the function $x\mapsto (x)_+$, and \ref{as: independence}, (ix) from setting $C_e := 2C_Y + 2C_sC_Y\sum_{l=0}^\infty 1/(1+l)^2$ and using \ref{as: independence}, \eqref{eq: sum bound}, and \eqref{eq: step 3 epsilon first moment}, and (x) from unboundedness of $\varepsilon$ from above. This completes Step 3.

{\bf Step 4.} Here, we complete the proof. We have
\begin{align}
& E[| \widehat f^{\mathrm{RF}}_{n,B}(x_0) - f(x_0) |^2]
 \overset{(i)}{\leq} \frac{1}{B}\sum_{b=1}^B E[| \widehat f^{\mathrm{RT}}(x_0; \{(X_i^{*b},Y_i^{*b})\}_{i=1}^n) - f(x_0) |^2] \nonumber\\
& \qquad\overset{(ii)}{=}
E\left[\left| \frac{\sum_{i=1}^n N_i D_i (Y_i - f(x_0))}{\sum_{i=1}^n N_i D_i} \right|^2\right]
\overset{(iii)}{\leq}
E\left[ \frac{\sum_{i=1}^n N_i D_i (Y_i - f(x_0))^2}{\sum_{i=1}^n N_i D_i} \right] \nonumber\\
& \qquad 
\overset{(iv)}{\leq} 
\sum_{i=1}^n E[w_i| Y_i - f(x_0) |^2]
\overset{(v)}{\leq} 
2\sum_{i=1}^n E[w_i \varepsilon_i ^2 + w_i( f(X_i) - f(x_0) )^2] \nonumber\\
& \qquad 
\overset{(vi)}{\leq} 
2\sum_{i=1}^n E[w_i|\varepsilon_i|^2] + 8C_Y^2
\overset{(vii)}{\leq} 
2\sum_{i=1}^n E\left[\frac{C_s \varepsilon_i^2}{(1+|I_i|)^2}\right] + 8C_Y^2 \nonumber\\
& \qquad 
\overset{(viii)}{\leq} 
2C_s\sum_{i=1}^n E\left[\frac{E[\varepsilon_i^2\mid X_i]}{(1+|I_i|)^{2}}\right] + 8C_Y^2 
\overset{(ix)}{\leq} 
C, \label{eq: upper bound in step 4}
\end{align}
for some constant $C>0$ depending only on $s$ and $C_Y$, where (i) follows from Jensen's inequality, (ii) from the definition of the regression tree estimator, (iii) from Jensen's inequality, (iv) from the law of iterated expectations and \eqref{eq: weights}, (v) from the inequality $(a+b)^2 \leq 2(a^2 + b^2)$ for all $a, b\in\mathbb R$, (vi) from \eqref{eq: step 3 f bound}, which gives $(f(X_i)-f(x_0))^2\leq 4C_Y^2$, and the fact that $\sum_{i=1}^n w_i = 1$, (vii) from Step 2, (viii) from the law of iterated expectations, and (ix) from setting $C := 4C_sC_Y^2\sum_{l=0}^{\infty}1/(1+l)^{2} + 8C_Y^2$ and using \eqref{eq: sum bound} and \eqref{eq: step 3 epsilon first moment conditional}. 

Also, for any constant $L>0$, by Step 3 and H\"{o}lder's inequality,
\begin{align*}
c_e & \leq E[| \widehat f^{\mathrm{RF}}_{n,B}(x_0) - f(x_0) |] \\
& \leq L + E[| \widehat f^{\mathrm{RF}}_{n,B}(x_0) - f(x_0) | \mathbf 1\{ | \widehat f^{\mathrm{RF}}_{n,B}(x_0) - f(x_0) | > L\}] \\
& \leq L + ( E[| \widehat f^{\mathrm{RF}}_{n,B}(x_0) - f(x_0) |^2]  )^{1/2}(P(| \widehat f^{\mathrm{RF}}_{n,B}(x_0) - f(x_0) | > L))^{1/2}.
\end{align*}
Setting here $L:=c_e/2$ and rearranging yields
$$
P(| \widehat f^{\mathrm{RF}}_{n,B}(x_0) - f(x_0) | > c_e/2) \geq \frac{(c_e/2)^2}{E[| \widehat f^{\mathrm{RF}}_{n,B}(x_0) - f(x_0) |^2]} \geq \frac{c_e^2}{4C},
$$
where the second inequality follows from \eqref{eq: upper bound in step 4}. This completes Step 4 and the proof of the theorem.
\end{proof}

\begin{proof}[Proof of Theorem \ref{thm: main} for Child-Size Rule]
Throughout this proof, the trees are constructed as in Section~\ref{sec: regression forests} but with the child-size rule of Appendix~\ref{sec: appendix child-size}, i.e., with $\mathcal S_{\mathrm{CSR}}$ defined in \eqref{eq: CSR candidate split points} in place of $\mathcal S_{\mathrm{PSR}}$. To prove the asserted claim, we use the notation introduced in the proof for the parent-size rule and proceed with the same four steps as we did there. The main difference is that we need new bounds in Steps 1 and 2 since the terminal node $\mathcal I^*(x_0)$ is now different. As in the proof for the parent-size rule, we also restrict attention to the event that $\mathcal M$ is a singleton and the $X_i$ are all different.

{\bf Step 1.} Here, we show that $w_{i^*} \geq c_s$ for some constant $c_s>0$ that depends only on $s$. To do so, consider first the case $n\leq 4s$. In this case,
$$
P(N_1=\dots=N_n = 1) = \frac{n!}{n^n} \geq \frac{(4s)!}{(4s)^{4s}}
$$
since
$$
\frac{n!}{n^n} = \frac{1}{n}\cdot\frac{2}{n}\cdot\dots\cdot\frac{n-1}{n}\cdot\frac{n}{n} \leq \frac{1}{n-1}\cdot\frac{2}{n-1}\cdot\dots\cdot\frac{n-1}{n-1}=\frac{(n-1)!}{(n-1)^{n-1}}.
$$
Thus,
$$
w_{i^*} \geq \frac{1}{n}\cdot \frac{(4s)!}{(4s)^{4s}} \geq \frac{(4s)!}{(4s)^{4s+1}},
$$
as required. Now consider the case $n\geq 4s+1$. In this case, let $X^{(1)} < \dots < X^{(n)}$ be the values of $\{X_i\}_{i=1}^n$ arranged in increasing order, let $N^{(1)},\dots,N^{(n)}$ be the corresponding frequencies in the bootstrap sample $\{(X_i^*,Y_i^*)\}_{i=1}^n$, and let $r^*$ be the rank of $X_{i^*}$, so that $X_{i^*} = X^{(r^*)}$. Define $i_{min}$ and $i_{max}$ by the following conditions:
\begin{itemize}
\item if $r^*<1 + 2s$, then $i_{min} := 1$ and $i_{max} := 4s+1$;
\item if $1+2s \leq r^* \leq n-2s$, then $i_{min} := r^* - 2s$ and $i_{max} := r^* + 2s$;
\item if $r^* > n-2s$, then $i_{min} := n-4s$ and $i_{max} := n$.
\end{itemize}
Then on the event $N^{(i_{\min})} = \dots = N^{(i_{max})} = 1$, we have $D_{i^*} = 1$ and $\sum_{j=1}^n N_jD_j \leq 2s$ by construction of the terminal node $\mathcal I^*(x_0)$. Also, denoting $k:=4s+1$,
$$
P(N^{(i_{\min})} = \dots = N^{(i_{max})} = 1\mid\{(X_i,Y_i)\}_{i=1}^n) = \frac{n!}{(n-k)!}\left(\frac{1}{n}\right)^{k}\left(\frac{n-k}{n}\right)^{n-k}.
$$
Here,
$$
\frac{n!}{(n-k)!}\left(\frac{1}{n}\right)^{k} = \prod_{j=0}^{k-1}\left(1-\frac{j}{n}\right)\geq \prod_{j=0}^{k-1}\left(1-\frac{j}{k}\right) = \frac{k!}{k^k} = \frac{(4s+1)!}{(4s+1)^{4s+1}}
$$
and
$$
\left(\frac{n-k}{n}\right)^{n-k} \geq e^{-k} = e^{-4s-1}.
$$
This follows immediately when $n=k$, using the convention $0^0=1$. For the case $n>k$, it follows from
$$
(n-k)\log\left(1 - \frac{k}{n}\right) = (k-n)\log\left(\frac{n}{n-k}\right) \geq (k-n)\left(\frac{n}{n-k} -1 \right) = -k,
$$
where the inequality uses $\log(1+x)\leq x$ for all $x>0$. Therefore,
$$
w_{i^*} \geq (2s)^{-1}\cdot P(N^{(i_{\min})} = \dots = N^{(i_{max})} = 1\mid\{(X_i,Y_i)\}_{i=1}^n) \geq \frac{(4s+1)!}{2s(4s+1)^{4s+1}e^{4s+1}},
$$
as required. Combining two cases completes Step 1.

{\bf Step 2.} Here, we show that with probability one, $w_i\leq \tilde C_s/(1+|I_i|)^2$ for all $i=1,\dots,n$ and some constant $\tilde C_s>0$ depending only on $s$. To do so, observe that, with $\tilde C_s := 8C_s\geq 16s^2$ as defined below, the inequality is trivial if $n\leq 4s$ by the same argument as that in Step 2 of the proof for the parent-size rule. We thus assume throughout this step that $n\geq 4s+1$. Now, fix $i=1,\dots, n$. If $|I_i|\leq 1$, the inequality is again trivial since $w_i\leq 1$ and $\tilde C_s\geq 4$, so we also assume that $|I_i|\geq 2$. Let $X^{(1)} < \dots < X^{(|I_i|)}$ be the values of $\{X_j\}_{j\in I_i}$ arranged in increasing order. Denote $I_{i,1} := \{j\in I_i\colon X_j \leq X^{(\lfloor |I_i|/2\rfloor)}\}$ and $I_{i,2} := \{j\in I_i\colon X_j \geq X^{(\lceil |I_i|/2 + 1\rceil)}\}$ and observe that
\begin{equation}\label{eq: equal size}
|I_{i,1}| = |I_{i,2}| = \lfloor |I_{i}|/2\rfloor
\end{equation} 
since the $X_j$ are all different. Next, by the same argument as that used in Step 2 of the proof for the parent-size rule, it follows that if $\sum_{j\in I_{i,1}}N_j \geq s$ and $\sum_{j\in I_{i,2}}N_j \geq s$, then $D_i = 0$. Thus,
\begin{align*}
w_i & \leq 1\cdot \left(1 - P\left(\sum_{j\in I_{i,1}}N_j \geq s, \sum_{j\in I_{i,2}}N_j \geq s \mid \{(X_j,Y_j)\}_{j=1}^n\right)\right) \\
& \overset{(i)}{\leq} P\left(\sum_{j\in I_{i,1}}N_j < s \mid \{(X_j,Y_j)\}_{j=1}^n\right) + P\left(\sum_{j\in I_{i,2}}N_j < s \mid \{(X_j,Y_j)\}_{j=1}^n\right) \\
& \overset{(ii)}{\leq} \frac{2C_s}{(1 + \lfloor |I_i|/2\rfloor)^2} 
\overset{(iii)}{\leq} \frac{\tilde C_s}{(1+|I_i|)^2},
\end{align*}
for some constants $C_s,\tilde C_s>0 $ that depend only on $s$, where (i) follows from the chain $1 - P(A\cap B) = P((A\cap B)') = P(A'\cup B') \leq P(A') + P(B')$ for any events $A$ and $B$, (ii) from \eqref{eq: equal size} and the argument in Step 2 of the proof for the parent-size rule (with the same constant $C_s$ as appeared there), and (iii) from setting $\tilde C_s := 8C_s$. This completes Step 2.

{\bf Step 3.} The bound $E[|\widehat f^{\mathrm{RF}}_{n,B}(x_0) - f(x_0)|]\geq c_e$ holding for some constant $c_e>0$ depending only on $s$, $C_Y$, and the distribution of $\varepsilon$ follows from the same argument as that used in Step 3 of the proof for the parent-size rule.

{\bf Step 4.} The asserted claim follows from the same argument as that used in Step 4 of the proof for the parent-size rule.
\end{proof}

\begin{proof}[Proof of Theorem \ref{thm: main 2} for Parent-Size Rule]
To prove the asserted claim, we use the notation introduced in the proof of Theorem \ref{thm: main} for the parent-size rule and proceed with the same four steps as we did there. The main difference is that we need a new bound in Step 3 since $\varepsilon$ is now allowed to be bounded. In addition, we provide some auxiliary calculations in Step 5. As in the proof of Theorem \ref{thm: main}, since the random variable $X$ is continuous, now by \ref{as: continuity 2}, we restrict attention to the event that $\mathcal M$ is a singleton and the $X_i$ are all different.

{\bf Step 1.} By the same argument as that used in Step 1 of the proof of Theorem \ref{thm: main} for the parent-size rule, $w_{i^*} \geq (1/s)(1-1/e)$.

{\bf Step 2.} By the same argument as that used in Step 2 of the proof of Theorem \ref{thm: main} for the parent-size rule, $w_i\leq C_s/(1+|I_i|)^2$ for all $i=1,\dots,n$ and some constant $C_s>0$ depending only on $s$.

{\bf Step 3.} Here, we show that $E[|\widehat f^{\mathrm{RF}}_{n,B}(x_0) - f(x_0)|]\geq c_e$ for all $n\geq n_0$ and some constant $c_e>0$, where both $n_0$ and $c_e$ are independent of $n$ and $B$. To do so, let $\eta$ and $c_m$ be constants appearing in Step 5 below. Also, choose a positive integer $j_0$ such that
\begin{equation}\label{eq: step 3 initial bound general theorem 1}
16C_sC_Y\sum_{l=j_0}^{\infty}\frac{1}{(1+l)^2} < c_m(1/s)(1-1/e)
\end{equation}
and let $\omega\in(0,\eta)$ be a constant such that
\begin{equation}\label{eq: step 3 initial bound general theorem 2}
4|f(x)-f(x_0)|\leq c_m(1/s)(1-1/e)\quad\text{whenever }|x-x_0|<\omega,
\end{equation}
which exists by \ref{as: regression continuity 2}. In addition, let
$$
\mathcal D := \left\{ \sum_{i=1}^n \mathbf 1\{x_0 \leq X_i < x_0 + \omega\}\geq j_0,\quad \sum_{i=1}^n \mathbf 1\{x_0 - \omega < X_i \leq x_0\}\geq j_0 \right\}
$$
and let $n_0$ be a positive integer such that for all $n\geq n_0$, the event $\mathcal D$ happens with probability at least $1/2$, which exists by \ref{as: continuity 2}. Moreover, denote
$$
\tilde I := \{i\in\{1,\dots,n\}\colon |I_i|\geq j_0\}\quad\text{and}\quad \tilde I^c := \{1,\dots,n\}\setminus\tilde I,
$$
so that
\begin{equation}\label{eq: tail sum bound regression}
\sum_{i\in\tilde I}\frac{1}{(1+|I_i|)^2} \leq \sum_{l=j_0}^\infty\frac{2}{(1+l)^2}.
\end{equation}
since the $X_i$ are all different. Finally, let $\mathcal E := \{\varepsilon_i > c_m\text{ for all }i\in\tilde I^c\}\cap\mathcal D$. Then for all $n\geq n_0$,
\begin{align*}
& E[|\widehat f^{\mathrm{RF}}_{n, B}(x_0) - f(x_0)|]
 \overset{(i)}{\geq} E[|E[\widehat f^{\mathrm{RF}}_{n, B}(x_0) - f(x_0)\mid \{(X_i,Y_i)\}_{i=1}^n]|] \\
&\quad
\overset{(ii)}{=} E\left[\left|\sum_{i=1}^n w_i Y_{i} - f(x_0)\right|\right] 
\overset{(iii)}{=} E\left[\left|\sum_{i=1}^n w_i (Y_{i} - f(x_0))\right|\right] \\
&\quad
 \overset{(iv)}{\geq} E\left[\left(\sum_{i=1}^n w_i (Y_{i} - f(x_0))\right)_+\right]
\overset{(v)}{\geq} E\left[\left(\sum_{i=1}^n w_i (Y_{i} - f(x_0))\right)_+\times \mathbf 1\{\mathcal E\}\right] \\
&\quad
\overset{(vi)}{\geq}E\left[\left(\sum_{i\in\tilde I^c} w_i(Y_i - f(x_0)) - \sum_{i\in\tilde I}w_i|Y_i - f(x_0)|\right)_+\times \mathbf 1\{\mathcal E\}\right] \\ 
&\quad
\overset{(vii)}{\geq}E\left[\left(\sum_{i\in\tilde I^c} w_i(Y_i - f(x_0)) - \sum_{i\in\tilde I}\frac{C_s|Y_i - f(x_0)|}{(1 + |I_i|)^2}\right)_+\times \mathbf 1\{\mathcal E\}\right]\\
&\quad
\overset{(viii)}{\geq}E\left[\left(\frac{3}{4}c_m(1/s)(1-1/e) - \sum_{i\in\tilde I}\frac{C_s|Y_i - f(x_0)|}{(1 + |I_i|)^2}\right)_+\times \mathbf 1\{\mathcal E\}\right]\\
&\quad
\overset{(ix)}{\geq}E\left[\left(\frac{3}{4}c_m(1/s)(1-1/e) - \sum_{i\in\tilde I}\frac{2C_sC_Y}{(1 + |I_i|)^2}\right)_+\times \mathbf 1\{\mathcal E\}\right]
\overset{(x)}{\geq} C_e P(\mathcal E)
\overset{(xi)}{\geq} c_e,
\end{align*}
for some constants $c_e, C_e>0$ that are independent of $n$ and $B$, where (i) follows from the law of iterated expectations, Jensen's inequality, and convexity of the function $x\mapsto |x|$, (ii) from \eqref{eq: rf via weights}, (iii) from the equality $\sum_{i=1}^n w_i = 1$, (iv) from the definition $(x)_+ := \max(0,x)$ for all $x\in\mathbb R$, (v) from $\mathbf 1\{\mathcal E\}\in\{0,1\}$, (vi) from the fact that the weights $w_i$ satisfy $w_i\geq 0$, (vii) from Step 2, (viii) from the bound
\begin{equation}\label{eq: step 3 regression complement bound}
\sum_{i\in\tilde I^c} w_i(Y_i - f(x_0)) \geq \frac{3}{4}c_m(1/s)(1-1/e)\quad\text{on }\mathcal E,
\end{equation}
which we verify below, (ix) from the law of iterated expectations applied conditional on $\{X_i\}_{i=1}^n$ and $\{Y_i\}_{i\in\tilde I^c}$, with respect to which $\tilde I$, the $|I_i|$, and $\mathbf 1\{\mathcal E\}$ are measurable, Jensen's inequality, convexity of the function $x\mapsto (x)_{+}$, independence of the pairs $(X_i,Y_i)$, $i=1,\dots,n$, and the bound $E[|Y_i - f(x_0)|\mid X_i]\leq 2C_Y$, which follows from \ref{as: moment bound 2} and \eqref{eq: step 5 f and epsilon bounds}, (x) from setting $C_e := (c_m/2)(1/s)(1-1/e)$ and using \eqref{eq: step 3 initial bound general theorem 1} and \eqref{eq: tail sum bound regression}, and (xi) from setting $c_e := C_ec_p^{2j_0}/2$ and using $P(\mathcal E)\geq c_p^{2j_0}/2$. To verify the inequality $P(\mathcal E)\geq c_p^{2j_0}/2$, note that $|\tilde I^c|\leq 2j_0$ since the $X_i$ are all different, so that at most two indices $i$ satisfy $|I_i| = l$ for each $l$; that on $\mathcal D$, every $i\in\tilde I^c$ satisfies $|X_i - x_0|<\omega<\eta$; and that conditional on $\{X_i\}_{i=1}^n$, the $\varepsilon_i$ are independent. Hence, by Step 5, $P(\mathcal E\mid\{X_i\}_{i=1}^n)\geq c_p^{|\tilde I^c|}\mathbf 1\{\mathcal D\}\geq c_p^{2j_0}\mathbf 1\{\mathcal D\}$, where we used $c_p\leq 1$, and $P(\mathcal D)\geq 1/2$ for $n\geq n_0$.

To verify \eqref{eq: step 3 regression complement bound}, suppose that $\mathcal E$ holds. Then every $i\in\tilde I^c$ satisfies $|X_i - x_0|<\omega$. Indeed, if, for example, $X_i\geq x_0+\omega$, then $I_i$ contains all indices $j$ with $x_0\leq X_j<x_0+\omega$, so that $|I_i|\geq j_0$ on $\mathcal D$; the case $X_i\leq x_0-\omega$ is analogous. Hence, by \eqref{eq: step 3 initial bound general theorem 2} and the definition of $\mathcal E$, for all $i\in\tilde I^c$,
$$
Y_i - f(x_0) = \varepsilon_i + f(X_i) - f(x_0) > c_m - \frac{c_m}{4}(1/s)(1-1/e) \geq \frac{3}{4}c_m > 0.
$$
Since $|I_{i^*}| = 0 < j_0$, we have $i^*\in\tilde I^c$. Therefore, since the weights $w_i$ are nonnegative,
\begin{align*}
\sum_{i\in\tilde I^c} w_i(Y_i - f(x_0)) & \geq w_{i^*}(Y_{i^*} - f(x_0)) \\
& \geq (1/s)(1-1/e)\left(c_m - \frac{c_m}{4}(1/s)(1-1/e)\right) \geq \frac{3}{4}c_m(1/s)(1-1/e)
\end{align*}
by Step 1 and $(1/s)(1-1/e)\leq 1$, which is \eqref{eq: step 3 regression complement bound}.

Note that we bound the sum over $i\in\tilde I^c$ in (viii) before applying Jensen's inequality in (ix), and that this order matters. Unlike their upper bounds in Step 2, the weights $w_i$ depend not only on $\{X_j\}_{j=1}^n$ but on all outcomes $\{Y_j\}_{j=1}^n$, including the $Y_j$ with $j\in\tilde I$. Thus, the sum $\sum_{i\in\tilde I^c} w_i(Y_i - f(x_0))$ is not measurable with respect to the conditioning variables in (ix). After (vii) and (viii), however, the expression inside the positive part no longer involves any weights, and the conditioning argument in (ix) applies. This completes Step 3.

{\bf Step 4.} The asserted claim of the theorem follows from the same argument as that used in Step 4 of the proof of Theorem \ref{thm: main} for the parent-size rule, where we now use \ref{as: moment bound 2} instead of \ref{as: finite moment}.

{\bf Step 5.} Here, we show that $P(\varepsilon > c_m\mid X=x)\geq c_p$ for all $x\in(x_0 - \eta, x_0 + \eta)$ and some constants $\eta, c_m, c_p>0$ that are independent of $n$ and $B$. To do so,
observe that for all $x\in\mathcal X$,
\begin{equation}\label{eq: step 5 f and epsilon bounds}
|f(x)| \leq C_Y
\quad\text{and}\quad 
E[\varepsilon^2\mid X = x] \leq C_Y^2
\end{equation}
as in Step 3 of the proof of Theorem \ref{thm: main} for the parent-size rule, with \ref{as: moment bound 2} replacing \ref{as: finite moment}. Also, by \ref{as: nontrivial variance 2}, there exist constants $\eta, \tilde c_m>0$ depending only on the function $m$ such that 
\begin{equation}\label{eq: step 5 variance lower bound}
E[|\varepsilon|\mid X = x]\geq \tilde c_m,\quad\text{for all }x\in(x_0 - \eta, x_0 + \eta).
\end{equation}
Now, fix $x\in(x_0 - \eta, x_0 + \eta)$ and observe that for any constant $L>0$,
\begin{align*}
\tilde c_m
&\overset{(i)}{\leq}
E[|\varepsilon|\mid X = x]
\overset{(ii)}{\leq}
L + E[|\varepsilon|\mathbf 1\{|\varepsilon|>L\}\mid X = x] \\
&\overset{(iii)}{\leq}
L + (E[\varepsilon^2\mid X = x])^{1/2}(P(|\varepsilon|>L\mid X = x))^{1/2} \\
&\overset{(iv)}{\leq}
L + C_Y(P(|\varepsilon|>L\mid X = x))^{1/2},
\end{align*}
where (i) follows from \eqref{eq: step 5 variance lower bound}, (ii) from $1 = \mathbf 1\{|\varepsilon|\leq L\} + \mathbf 1\{|\varepsilon|>L\}$, (iii) from H\"{o}lder's inequality, and (iv) from \eqref{eq: step 5 f and epsilon bounds}. Setting here $L:=\tilde c_m/2$ and rearranging yields
\begin{equation}\label{eq: step 5 intermediate bound}
P(|\varepsilon|> \tilde c_m/2\mid X = x)\geq \tilde c_p
\end{equation}
for some constant $\tilde c_p>0$ depending only on $\tilde c_m$ and $C_Y$.

Next, \eqref{eq: step 5 intermediate bound} implies, via the union bound, that either $P(\varepsilon > \tilde c_m/2\mid X = x)\geq \tilde c_p/2$ or $P(\varepsilon < -\tilde c_m/2\mid X = x)\geq \tilde c_p/2$. In the first case, $P(\varepsilon > \tilde c_m/2\mid X = x)\geq \tilde c_p/2$. Suppose therefore that the second inequality holds. In this case, denoting $(\varepsilon)_{+} := \max(0,\varepsilon)$ and $(\varepsilon)_{-} := \max(0,-\varepsilon)$, we have
$$
0 = E[\varepsilon\mid X=x] = E[(\varepsilon)_{+}\mid X=x] - E[(\varepsilon)_{-}\mid X = x],
$$
and so
\begin{equation}\label{eq: step 5 positive part mean}
E[(\varepsilon)_{+}\mid X=x] = E[(\varepsilon)_{-}\mid X = x] \geq (\tilde c_m/2)(\tilde c_p/2).
\end{equation}
Also,
\begin{equation}\label{eq: step 5 positive part second moment}
E[(\varepsilon)_{+}^{2}\mid X=x] \leq E[\varepsilon^{2}\mid X=x] \leq C_Y^{2}
\end{equation}
by \eqref{eq: step 5 f and epsilon bounds}. In turn, combining \eqref{eq: step 5 positive part mean} and \eqref{eq: step 5 positive part second moment} and proceeding through the same argument as above with $(\varepsilon)_+$ in place of $|\varepsilon|$ and $L := \tilde c_m\tilde c_p/8$, we have
$$
P(\varepsilon > \tilde c_m\tilde c_p/8 \mid X=x) = P((\varepsilon)_{+}>\tilde c_m\tilde c_p/8 \mid X=x) \geq \left(\frac{\tilde c_m\tilde c_p}{8C_Y}\right)^2.
$$
Now set
$$
c_m := \min\left\{\frac{\tilde c_m}{2}, \frac{\tilde c_m\tilde c_p}{8}\right\}
\quad\text{and}\quad
c_p := \min\left\{\frac{\tilde c_p}{2}, \left(\frac{\tilde c_m\tilde c_p}{8C_Y}\right)^2\right\},
$$
which depend only on $\tilde c_m$, $\tilde c_p$, and $C_Y$, and in particular do not depend on $x$. Since $c\mapsto P(\varepsilon>c\mid X=x)$ is nonincreasing, we have $P(\varepsilon > c_m\mid X=x)\geq c_p$ in both cases. Since $x\in(x_0 - \eta, x_0 + \eta)$ was arbitrary, this completes Step 5 and the proof of the theorem.
\end{proof}

\begin{proof}[Proof of Theorem \ref{thm: main 2} for Child-Size Rule]
Throughout this proof, the trees are constructed as in Section~\ref{sec: regression forests} but with the child-size rule of Appendix~\ref{sec: appendix child-size}, i.e., with $\mathcal S_{\mathrm{CSR}}$ defined in \eqref{eq: CSR candidate split points} in place of $\mathcal S_{\mathrm{PSR}}$. The proof is the same as that for the parent-size rule, with the only difference that we now use the results from Steps 1 and 2 of the proof of Theorem \ref{thm: main} for the child-size rule instead of the corresponding results for the parent-size rule.
\end{proof}

\begin{corollary}\label{cor: regression forest L2}
  For a function $g$, let $\|g\|^2:=\int_{\mathcal X}|g(x)|^2 dF_X(x)$. Suppose that the assumptions of Theorem~\ref{thm: main 2} hold. Let
  $\widehat f^{\mathrm{RF}}_{n,B}$ be the deep regression random forest
  estimator with fixed node-size parameter $s$. Then there exist constants
  $n_0\geq 1$ and $c_1,c_2>0$, independent of $n$ and $B$, such that
  \[
    P\Big(\big\|\widehat f^{\mathrm{RF}}_{n,B} - f\big\| \geq c_1\Big)
    \geq c_2
  \]
  for all $n\geq n_0$ and all $B\geq 1$. 
  \end{corollary}
  
  \begin{proof}
    We use the notation of the proof of Theorem~\ref{thm: main 2}. For the
    parent-size rule, set $c_s:=(1/s)(1-1/e)$, the lower bound on $w_{i^*}$
    in Step~1. Let $c_m$, $c_p$, and $\eta$ be the constants from Step~5.
    By \ref{as: continuity 2} and \ref{as: regression continuity 2}, choose
    $\omega\in(0,\eta/2)$ such that the density of $X$ is bounded below by
    some $c_X>0$ on $(x_0-2\omega,x_0+2\omega)$ and
    $|f(u)-f(x_0)|\leq c_mc_s/8$ whenever $|u-x_0|<2\omega$. Set
    $J:=(x_0-\omega,x_0+\omega)$. Then
    \[
      4|f(u)-f(x)|\leq c_mc_s
      \quad\text{for all }x\in J\text{ and }|u-x|<\omega.
    \]
    This gives \eqref{eq: step 3 initial bound general theorem 2} with $x$
    in place of $x_0$. With the same $j_0$ as in Step~3, let $\mathcal D(x)$
    be the event $\mathcal D$ with $x$ in place of $x_0$. Each of its two
    intervals has probability at least $c_X\omega$. Hence
    $P(\mathcal D(x)^c)\leq 2P(Z_n<j_0)$ for
    $Z_n\sim\operatorname{Binomial}(n,c_X\omega)$, so there exists an $n_0$
    such that $P(\mathcal D(x))\geq 1/2$ for all $x\in J$ and $n\geq n_0$.
    Since the bound $c_p$ from Step~5 applies throughout both intervals,
    Step~3 gives the same lower bound $c_e$ for all $x\in J$.
    The second-moment bound in Step~4 is also independent of $x$ by the
    weight bound in Step~2 and \ref{as: moment bound 2}. Thus, by Step~4,
    there exist $c_1',c_2'>0$, independent of $x$, $n$, and $B$, such that
    \[
      P\Big(|\widehat f^{\mathrm{RF}}_{n,B}(x)-f(x)|\geq c_1'\Big)
      \geq c_2'
      \quad\text{for all }x\in J,\ n\geq n_0,\ \text{and }B\geq 1.
    \]
    For the child-size rule, use the corresponding bounds from Steps~1
    and~2 of the proof for that rule.
    
    Let $F_X$ denote the distribution of $X$ and set
    \[
      Q_{n,B} := \frac{1}{P(X\in J)}\int_J
      \mathbf 1\{|\widehat f^{\mathrm{RF}}_{n,B}(x)-f(x)|\geq c_1'\}
      \,dF_X(x).
    \]
    By Fubini's theorem and $0\leq Q_{n,B}\leq 1$,
    \[
      c_2' \leq E[Q_{n,B}] \leq c_2'/2 + P(Q_{n,B}\geq c_2'/2).
    \]
    On $\{Q_{n,B}\geq c_2'/2\}$, we have
    $\|\widehat f^{\mathrm{RF}}_{n,B}-f\|^2
    \geq (c_1')^2P(X\in J)c_2'/2$. The claim follows by setting
    $c_1:=c_1'\sqrt{P(X\in J)c_2'/2}$ and $c_2:=c_2'/2$.
  \end{proof}

\begin{proof}[Proof of Lemma~\ref{lemma: variance bound}]
  For any $x\in\mathbb R$, let $(x)_+ := \max(0,x)$ and $(x)_- := \max(0,-x)$.
  Set
  \[
    T_n := \sum_{i=1}^n w_i(Y_i-f(x_0))
    = E\left[\widehat f^{\mathrm{RF}}_{n,B}(x_0)
      \,\middle|\,\{(X_i,Y_i)\}_{i=1}^n\right]-f(x_0).
  \]
  In Step 3 of the proof of Theorem \ref{thm: main 2}, we show that, for all $n\geq n_0$,
  \begin{equation}\label{eq: pos lower bound}
    E[(T_n)_+] \geq c_e.
  \end{equation}
  Here $c_e>0$ and $n_0$ are independent of $n$ and $B$. We can repeat the argument for the negative part to show that, for all $n\geq \tilde{n}_0$,
  \begin{equation}\label{eq: neg lower bound}
    E[(T_n)_-] \geq \tilde c_e
  \end{equation}
  for some $\tilde c_e>0$ and $\tilde{n}_0$ independent of $n$ and $B$. Indeed the argument establishing \eqref{eq: neg lower bound} is almost identical to the one establishing \eqref{eq: pos lower bound}. Step 3 relies on a uniform probability bound established in Step 5, but the latter can be replicated with $-\varepsilon$ to obtain: for suitable constants $c_m',c_p'>0$, $P(\varepsilon < -c_m' \mid X=x) \geq c_p'$ in a neighborhood of $x_0$. 
  
  The second-moment bound in Step 4 and conditional Jensen's inequality
  imply that $E[T_n^2]<\infty$. Since
  $|T_n|=(T_n)_++(T_n)_-$ and $T_n=(T_n)_+-(T_n)_-$,
  Jensen's inequality together with \eqref{eq: pos lower bound} and \eqref{eq: neg lower bound} then yields
  \begin{align*}
    \Var(T_n)
    &= E[T_n^2]-(E[T_n])^2\\
    &\geq (E[|T_n|])^2-(E[T_n])^2\\
    &= \bigl(E[(T_n)_+]+E[(T_n)_-]\bigr)^2
       -\bigl(E[(T_n)_+]-E[(T_n)_-]\bigr)^2\\
    &= 4E[(T_n)_+]E[(T_n)_-]
    \geq 4c_e\tilde c_e.
  \end{align*}
  Finally, the law of total variance gives
  \[
    \Var\left(\widehat f^{\mathrm{RF}}_{n,B}(x_0)\right)
    \geq \Var\left(
      E\left[\widehat f^{\mathrm{RF}}_{n,B}(x_0)
        \,\middle|\,\{(X_i,Y_i)\}_{i=1}^n\right]\right)
    = \Var(T_n)
    \geq 4c_e\tilde c_e.
  \]
  Taking $c_v:=4c_e\tilde c_e$ and letting $n_0$ in the lemma's statement be the maximum of $n_0$ and $\tilde n_0$ proves the claim.
\end{proof}

\subsection{Proofs for Section~\ref{sec: classification forests}}

\begin{proof}[Proof of Theorem \ref{thm: classification random forest} for Parent-Size Rule]
The proof is similar to that of Theorem \ref{thm: main 2} for the parent-size rule, but we provide the details for completeness. The main difference is that we do not assume continuity of the functions $x\mapsto E[\mathbf 1\{Y=k\}\mid X = x]$ here. Also, we do not need auxiliary calculations in Step 5. 

Let $\mathcal M$, $i^*$, and the $I_i$ be defined as in the proof of Theorem \ref{thm: main} for the parent-size rule. As in that proof, because the random variable $X$ is continuous, now by \ref{eq: classification continuity}, we restrict attention to the event that $\mathcal M$ is a singleton and the $X_i$ are all different. In addition, note that 
\begin{equation}\label{eq: cf weights}
E[\widehat f^{\mathrm{CRF}}_{k, n, B}(x_0)\mid \{(X_i,Y_i)\}_{i=1}^n] = \sum_{i=1}^n w_i \mathbf 1\{Y_i = k\}
\end{equation}
for all $k=1,\dots,K$, where the weights $w_i$ are nonnegative and satisfy $\sum_{i=1}^n w_i = 1$.

{\bf Step 1.} By the same argument as that used in Step 1 of the proof of Theorem \ref{thm: main} for the parent-size rule, $w_{i^*} \geq (1/s)(1-1/e)$.

{\bf Step 2.} By the same argument as that used in Step 2 of the proof of Theorem \ref{thm: main} for the parent-size rule, $w_i\leq C_s/(1+|I_i|)^2$ for all $i=1,\dots,n$ and some constant $C_s>0$ depending only on $s$.

{\bf Step 3.} Here, we show that $E[|\widehat f^{\mathrm{CRF}}_{k, n, B}(x_0) - f_k(x_0)|] \geq c_e$ for all $k=1,\dots,K$ and some constant $c_e>0$ depending only on $s$ and $c_f$. To do so, choose a positive integer $j_0$ such that
\begin{equation}\label{eq: classification proof inequality}
4\sum_{l=j_0}^{\infty}\frac{C_s}{(1+l)^2} < c_f(1/s)(1-1/e)
\end{equation}
and denote
\begin{equation}\label{eq: classification proof notation}
\tilde I := \{i\in\{1,\dots,n\}\colon |I_i| \geq j_0\}\quad\text{and}\quad \tilde I^c := \{1,\dots,n\}\setminus\tilde I.
\end{equation}
Since the $X_i$ are all different,
\begin{equation}\label{eq: tail sum bound classification}
\sum_{i\in\tilde I}\frac{1}{(1+|I_i|)^2} \leq \sum_{l=j_0}^\infty\frac{2}{(1+l)^2}.
\end{equation}
Now, fix any $k=1,\dots,K$ and denote $Y_{ik} := \mathbf 1\{Y_i = k\}$ for all $i=1,\dots,n$. Also, let $\mathcal E := \{Y_i = k\text{ for all }i\in\tilde I^c\}$. Then
\begin{align*}
& E[|\widehat f^{\mathrm{CRF}}_{k ,n, B}(x_0) - f_k(x_0)|]
 \overset{(i)}{\geq} E[|E[\widehat f^{\mathrm{CRF}}_{k, n, B}(x_0) - f_k(x_0)\mid \{(X_i,Y_i)\}_{i=1}^n]|] \\
&\qquad
\overset{(ii)}{=} E\left[\left|\sum_{i=1}^n w_i Y_{ik} - f_k(x_0)\right|\right] 
\overset{(iii)}{=} E\left[\left|\sum_{i=1}^n w_i (Y_{ik} - f_k(x_0))\right|\right] \\
&\qquad
 \overset{(iv)}{\geq} E\left[\left(\sum_{i=1}^n w_i (Y_{ik} - f_k(x_0))\right)_+\right]
\overset{(v)}{\geq} E\left[\left(\sum_{i=1}^n w_i (Y_{ik} - f_k(x_0))\right)_+\times \mathbf 1\{\mathcal E\}\right] \\
&\qquad
\overset{(vi)}{\geq}E\left[\left(w_{i^*} (1 - f_k(x_0)) - \sum_{i\in\tilde I}w_i\right)_+\times \mathbf 1\{\mathcal E\}\right] \\ 
&\qquad
\overset{(vii)}{\geq}E\left[\left(c_f(1/s)(1-1/e) - \sum_{i\in\tilde I}\frac{C_s}{(1 + |I_i|)^2}\right)_+\times \mathbf 1\{\mathcal E\}\right] 
\overset{(viii)}{\geq} C_e P(\mathcal E)
\overset{(ix)}{\geq} c_e,
\end{align*}
for some constants $c_e,C_e >0$ depending only on $s$ and $c_f$, where (i) follows from the law of iterated expectations, Jensen's inequality, and convexity of the function $x\mapsto |x|$, (ii) from \eqref{eq: cf weights}, (iii) from the equality $\sum_{i=1}^n w_i = 1$, (iv) from the definition $(x)_+ := \max(0,x)$ for all $x\in\mathbb R$, (v) from $\mathbf 1\{\mathcal E\}\in\{0,1\}$, (vi) from the definition of $\mathcal E$, the inequality $f_k(x_0)\leq 1$, and the fact that the weights $w_i$ satisfy $w_i\geq 0$, (vii) from \ref{eq: classification mean bound} and Steps 1 and 2, (viii) from setting $C_e := (c_f/2)(1/s)(1-1/e)$ and using \eqref{eq: classification proof inequality}, \eqref{eq: classification proof notation}, and \eqref{eq: tail sum bound classification}, and (ix) from \ref{eq: classification mean bound}. This completes Step 3.

{\bf Step 4.} Here, we complete the proof. To do so, fix any $k=1,\dots,K$ and observe that
\begin{equation}
 E[| \widehat f^{\mathrm{CRF}}_{k, n, B}(x_0) - f_k(x_0) |^2] \leq 1 \label{eq: upper bound in step 4 theorem 2}
\end{equation}
since $0\leq \widehat f^{\mathrm{CRF}}_{k, n, B}(x_0)\leq 1$ and $0\leq f_k(x_0)\leq 1$. Also, for any constant $L>0$, by Step 3 and H\"{o}lder's inequality,
\begin{align*}
c_e & \leq E[| \widehat f^{\mathrm{CRF}}_{k, n, B}(x_0) - f_k(x_0) |] \\
& \leq L + E[| \widehat f^{\mathrm{CRF}}_{k, n, B}(x_0) - f_k(x_0) | \mathbf 1\{ | \widehat f^{\mathrm{CRF}}_{k, n, B}(x_0) - f_k(x_0) | > L\}] \\
& \leq L + ( E[| \widehat f^{\mathrm{CRF}}_{k, n, B}(x_0) - f_k(x_0) |^{2}]  )^{1/2}(P(| \widehat f^{\mathrm{CRF}}_{k, n, B}(x_0) - f_k(x_0) | > L))^{1/2}.
\end{align*}
Setting here $L:=c_e/2$ and rearranging yields
$$
P(| \widehat f^{\mathrm{CRF}}_{k, n, B}(x_0) - f_k(x_0) | > c_e/2) \geq \frac{c_e^2}{4 E[| \widehat f^{\mathrm{CRF}}_{k, n, B}(x_0) - f_k(x_0) |^{2}]} \geq \frac{c_e^2}{4},
$$
where the second inequality follows from \eqref{eq: upper bound in step 4 theorem 2}. This completes Step 4 and the proof of the theorem.
\end{proof}

\begin{proof}[Proof of Theorem \ref{thm: classification random forest} for Child-Size Rule]
Throughout this proof, the trees are constructed as in Section~\ref{sec: classification forests} but with the child-size rule of Appendix~\ref{sec: appendix child-size}, i.e., with $\mathcal S_{\mathrm{CSR}}$ defined in \eqref{eq: CSR candidate split points} in place of $\mathcal S_{\mathrm{PSR}}$. The proof is the same as that for the parent-size rule, with the only difference that we now use the results from Steps 1 and 2 of the proof of Theorem \ref{thm: main} for the child-size rule instead of the corresponding results for the parent-size rule.
\end{proof}

\subsection{Proofs for Section~\ref{sec: causal forests}}

\begin{proof}[Proof of Theorem \ref{thm: causal forest} for Parent-Size Rule]
Let $\mathcal M$, $i^*$, and the $I_i$ be defined as in the proof of Theorem \ref{thm: main} for the parent-size rule. As in that proof, because the random variable $X$ is continuous, now by \ref{as: continuity causal}, we restrict attention to the event that $\mathcal M$ is a singleton and the $X_i$ are all different. 

In addition, let $\{(X_i^*, T_i^*, Y_i^*)\}_{i=1}^n$ be a bootstrap sample and for all $i=1,\dots,n$ let $N_i$ be the number of times observation $(X_i, T_i, Y_i)$ appears in this bootstrap sample. Also, let $\mathcal I^*(x_0)$ be the terminal node associated with $x_0$ in the causal tree underlying the estimator $\widehat \tau^{\mathrm{CaT}}(x_0; \{(X_i^*, T_i^*, Y_i^*)\}_{i=1}^n)$ and for all $i=1,\dots, n$, let $D_i\in\{0,1\}$ indicate whether observation $(X_i, T_i, Y_i)$ is included in $\mathcal I^*(x_0)$. Moreover, let $\mathcal B$ be the event that the bootstrap sample contains at least one treated and at least one untreated unit, i.e., $1\leq\sum_{i=1}^n T_iN_i\leq n-1$. On $\mathcal B$, the initial node of the causal tree contains at least one treated and at least one untreated unit, and since every candidate split point in $\mathcal S_{\mathrm{PSR}}^{\mathrm{CaT}}$ leaves at least one treated and at least one untreated unit in each child node, so does every node of the causal tree, including the terminal node $\mathcal I^*(x_0)$, so that $\sum_{j=1}^n T_jN_jD_j\geq 1$ and $\sum_{j=1}^n (1-T_j)N_jD_j\geq 1$. On $\mathcal B^c$, the causal tree estimator is equal to zero by definition. Below, we use the convention that any expression multiplied by $\mathbf 1\{\mathcal B\}$ is equal to zero on $\mathcal B^c$, even if it is undefined there.

Using this notation, we have
\begin{align}
E[\widehat \tau^{\mathrm{CaF}}_{n, B}(x_0)\mid \{(X_i, T_i, Y_i)\}_{i=1}^n] 
& = E[\widehat \tau^{\mathrm{CaT}}(x_0; \{(X_i^*, T_i^*, Y_i^*)\}_{i=1}^n)\mid \{(X_i, T_i, Y_i)\}_{i=1}^n] \nonumber\\
& = \sum_{i=1}^n w_{i,1} Y_i - \sum_{i=1}^n w_{i,0} Y_i,\label{eq: caf from weights}
\end{align}
where the weights $w_{i,1}$ and $w_{i,0}$ are defined as
\begin{equation}\label{eq: treatment weights}
w_{i, 1} := E\left[\mathbf 1\{\mathcal B\}\frac{T_i N_i D_i}{\sum_{j=1}^n T_j N_j D_j}\mid \{(X_j, T_j, Y_j)\}_{j=1}^n\right],\quad i=1,\dots, n,
\end{equation}
and
\begin{equation}\label{eq: non-treatment weights}
w_{i, 0} := E\left[\mathbf 1\{\mathcal B\}\frac{(1-T_i) N_i D_i}{\sum_{j=1}^n (1-T_j) N_j D_j}\mid \{(X_j, T_j, Y_j)\}_{j=1}^n\right],\quad i=1,\dots, n,
\end{equation}
so that $w_{i,1}\geq 0$ and $w_{i,0}\geq 0$ for all $i=1,\dots, n$ and
\begin{equation}\label{eq: causal weight sums}
\sum_{i=1}^n w_{i,1} = \sum_{i=1}^n w_{i,0} = \pi_n := P(\mathcal B\mid \{(X_j, T_j, Y_j)\}_{j=1}^n) = 1 - \left(\frac{S_1}{n}\right)^n - \left(\frac{S_0}{n}\right)^n,
\end{equation}
where $S_1 := \sum_{i=1}^n T_i$ and $S_0 := n - S_1$ are the numbers of treated and untreated units in the original sample. Here, the last equality holds because each of the $n$ independent draws forming the bootstrap sample is a treated unit with probability $S_1/n$ and an untreated unit with probability $S_0/n$. Moreover, let
$$
\mathcal E^{(0)} := \{c_pn/2\leq S_1\leq (1-c_p/2)n\}.
$$
On $\mathcal E^{(0)}$, we have $S_1/n\leq 1-c_p/2$ and $S_0/n\leq 1-c_p/2$, and so
\begin{equation}\label{eq: causal pi bound}
1 - \pi_n \leq 2(1-c_p/2)^n.
\end{equation}
Also, since $E[T_i] = E[P(T=1\mid X=X_i)]\in[c_p,1-c_p]$ by \ref{as: overlap condition causal}, Hoeffding's inequality yields
\begin{equation}\label{eq: causal E0 probability}
P((\mathcal E^{(0)})^c) \leq 2\exp(-c_p^2n/2).
\end{equation}
Note also that for all $i=1,\dots, n$, we have $w_{i,1}=0$ if $T_i = 0$ and $w_{i,0}=0$ if $T_i = 1$.

We now proceed with the same four steps as we did in the proofs of Theorems \ref{thm: main} and \ref{thm: main 2} for the parent-size rule. The main difference is that we need new bounds in Steps 1 and 2 since the terminal node $\mathcal I^*(x_0)$ is now different and new bounds in Steps 3 and 4 to reflect new bounds in Steps 1 and 2.

{\bf Step 1.}  Here, we show that there exist an event $\mathcal E^{(1)}$ depending only on $\{(X_i, T_i)\}_{i=1}^n$ and a constant $c_s>0$ depending only on $s$ and $c_p$, such that $P(\mathcal E^{(1)})\geq 1-c_p/4$ and $w_{i^*,1} + w_{i^*,0} \geq c_s$ on $\mathcal E^{(1)}$ whenever $n\geq 4L+1$, where $L$ is a positive integer depending only on $s$ and $c_p$ defined below. To do so, choose a positive integer $L\geq s$ such that 
\begin{equation}\label{eq: L bound step 1 causal}
(1-2(1-c_p)^L)^4\geq 1-c_p/4
\end{equation}
and assume that $n\geq 4L+1$. Smaller values of $n$ need not be considered because we choose $n_0\geq 4L+1$ in Step 3 below. Let $X^{(1)} < \dots < X^{(n)}$ be the values of $\{X_i\}_{i=1}^n$ arranged in increasing order, let $N^{(1)},\dots,N^{(n)}$ be the corresponding frequencies in the bootstrap sample $\{(X_i^*, T_i^*, Y_i^*)\}_{i=1}^n$, and let $r^*$ be the rank of $X_{i^*}$, so that $X_{i^*} = X^{(r^*)}$. Also, define $i_{\min}$ and $i_{\max}$ by the following conditions:
\begin{itemize}
\item if $r^*<1 + 2L$, then $i_{min} := 1$ and $i_{max} := 4L+1$;
\item if $1+2L \leq r^* \leq n-2L$, then $i_{min} := r^* - 2L$ and $i_{max} := r^* + 2L$;
\item if $r^* > n-2L$, then $i_{min} := n-4L$ and $i_{max} := n$.
\end{itemize}
Then the block
\[
\bar I
:=
\Big\{i \in \{1,\dots, n\} \colon X_i\in\{X^{(i_{\min})},\dots, X^{(i_{\max})}\}\Big\}
\]
contains $4L+1$ elements including $i^*$. Partition $\bar I\setminus \{i^*\}$ into four consecutive (in terms of the $X_i$ values) blocks
$\bar I_1,\dots,\bar I_4$, each containing $L$ elements, and define
$$
\mathcal E^{(1)} := \bigcap_{\ell=1}^4 \left\{ 1\leq\sum_{j\in\bar I_\ell}T_j \leq L-1 \right\}.
$$
In words, on $\mathcal E^{(1)}$, each of the four blocks $\bar I_1,\dots,\bar I_4$ contains at least one treated and at least one untreated unit. Then
$$
P(\mathcal E^{(1)} \mid\{X_i\}_{i=1}^n) \geq (1-2(1-c_p)^L)^4 \geq 1-c_p/4
$$
by \ref{as: overlap condition causal} and \eqref{eq: L bound step 1 causal}.

Next, suppose that $\mathcal E^{(1)}$ holds. Then on the event $N^{(i_{\min})} = \dots = N^{(i_{\max})} = 1$, the event $\mathcal B$ holds because the block $\bar I$ contains both treated and untreated units, and we have $D_{i^*} = 1$ and $\sum_{j=1}^n N_j D_j \leq 3L$ by construction of the terminal node $\mathcal I^*(x_0)$. Indeed, if we had $\sum_{j=1}^n N_j D_j > 3L$, then the terminal node $\mathcal I^*(x_0)$ would contain all observations from at least two of the four blocks $\bar I_1,\dots,\bar I_4$ and thus would contain a candidate split point, contradicting the fact that $\mathcal I^*(x_0)$ is terminal. On the other hand,
$$
P(N^{(i_{\min})} = \dots = N^{(i_{\max})} = 1\mid \{(X_i, T_i, Y_i)\}_{i=1}^n) \geq \frac{(4L + 1)!}{(4L+1)^{4L+1}e^{4L+1}}
$$
by the same argument as in Step 1 of the proof of Theorem \ref{thm: main} for the child-size rule. Therefore,
$$ 
w_{i^*,1} + w_{i^*,0} \geq \frac{(4L + 1)!}{(3L)(4L+1)^{4L+1}e^{4L+1}}
$$
by \eqref{eq: treatment weights} and \eqref{eq: non-treatment weights}, since on this event, $\mathbf 1\{\mathcal B\}=1$, $N_{i^*}=D_{i^*}=1$, and the denominator in \eqref{eq: treatment weights} (if $T_{i^*}=1$) or in \eqref{eq: non-treatment weights} (if $T_{i^*}=0$) for $i=i^*$ is at most $\sum_{j=1}^nN_jD_j\leq 3L$, as required. This completes Step 1.

{\bf Step 2.} 
Here, we show that there exists an event $\mathcal E^{(2)}$ depending only on $\{(X_i, T_i)\}_{i=1}^n$ and a constant $C_{s}>0$ depending only on $s$ and $c_p$, such that
$P(\mathcal E^{(2)})\geq 1-c_p/4$ and $w_{i,1} + w_{i,0} \leq C_s/(1+|I_i|)^2$ for all $i=1,\dots, n$ on $\mathcal E^{(2)}$. To do so, choose an integer $j_1\geq 2$ such that
\begin{equation}\label{eq: definition j1 causal}
8\sum_{l=j_1}^{\infty}\exp\left(-\frac{c_p^2}{2}\lfloor l/2\rfloor\right)\leq c_p/4
\end{equation}
and fix $i\in\{1,\dots, n\}$ such that $|I_i|\geq j_1$. Let $X^{(1)}<\dots<X^{(|I_i|)}$ be the values of $\{X_j\}_{j\in I_i}$ arranged in increasing order. Denote
$$
I_{i,1}:=\{j\in I_i:X_j\leq X^{(\lfloor |I_i|/2\rfloor)}\}
\quad\text{and}\quad
I_{i,2}:=\{j\in I_i:X_j\geq X^{(\lceil |I_i|/2+1\rceil)}\},
$$
so that
\begin{equation}\label{eq: Ii split causal}
|I_{i,1}|=|I_{i,2}|=\lfloor |I_i|/2\rfloor.
\end{equation}
For $a=1,2$, define
$$
S_{i, a, 1}:=\sum_{j\in I_{i, a}}T_j,
\quad\text{and}\quad
S_{i, a, 0}:=\sum_{j\in I_{i, a}}(1-T_j),
$$
and let
$$
\mathcal E_i:=\bigcap_{a=1}^2
\left\{S_{i, a, 1}\geq \frac{c_p}{2}|I_{i, a}|,
\
S_{i, a, 0}\geq \frac{c_p}{2}|I_{i, a}|
\right\}.
$$
Then
\begin{equation}\label{eq: hoeffding}
P(\mathcal E_i^c\mid \{X_j\}_{j=1}^n)\leq 4\exp\left(-\frac{c_p^2}{2}\lfloor |I_i|/2\rfloor\right)
\end{equation}
by \ref{as: overlap condition causal}, Hoeffding's inequality, and \eqref{eq: Ii split causal}. Defining $\mathcal E^{(2)}:=\cap_{\{i:|I_i|\geq j_1\}}\mathcal E_i$, we therefore have
$$
P(\mathcal E^{(2)}\mid \{X_j\}_{j=1}^n) 
\geq
1- \sum_{\{i:|I_i|\geq j_1\}}P(\mathcal E_i^c\mid \{X_j\}_{j=1}^n)
\geq
 1-c_p/4,
$$
where the first inequality follows from the union bound and the second from \eqref{eq: definition j1 causal} and \eqref{eq: hoeffding}.

Next, suppose that $\mathcal E^{(2)}$ holds and fix $i=1,\dots, n$. If $|I_i| < j_1$, the bound $w_{i,1} + w_{i,0} \leq C_s/(1+|I_i|)^2$ is trivial. We therefore assume that $|I_i|\geq j_1$. For $a=1,2$ and $d=0,1$, let
$
Z_{i, a, d}:=\sum_{j\in I_{i, a}}\mathbf 1\{T_j=d\}N_j
$
denote the number of observations from treatment group $d$ and set
$I_{i, a}$ appearing in the bootstrap sample. Also, let $Z_i:=\sum_{j\in I_i}N_j$.
We claim that a necessary condition for $D_i=1$ is
\begin{equation}\label{eq: necessary condition step 2 causal}
Z_i<s
\quad\text{or}\quad
Z_{i, a, d}=0 \text{ for some $(a, d)\in\{1,2\}\times\{0,1\}$}.
\end{equation}
Indeed, suppose instead that $Z_i\geq s$ and
$Z_{i, a, d}\geq1$ for all $(a, d) \in \{1,2\}\times\{0,1\}$. If $D_i=1$, then all observations from
$I_i$ that appear in the bootstrap sample belong to the terminal node
$\mathcal I^*(x_0)$. Since $Z_i\geq s$, this node satisfies the split size requirement of the parent-size rule. Thus, because each of $I_{i,1}$ and $I_{i,2}$ contains
at least one treated and one untreated unit in the
bootstrap sample, $\mathcal I^*(x_0)$ contains at least one candidate split point, contradicting the fact that $\mathcal I^*(x_0)$ is terminal and yielding the necessary condition for $D_i=1$ in \eqref{eq: necessary condition step 2 causal}.

Thus, 
\begin{align*}
&w_{i,1} + w_{i,0}
\leq 
P(D_i=1\mid \{(X_j,T_j,Y_j)\}_{j=1}^n)\\
&\qquad\leq
P(Z_i<s\mid \{(X_j,T_j,Y_j)\}_{j=1}^n) +
\sum_{a=1}^2\sum_{d=0}^1
P(Z_{i, a, d}=0\mid \{(X_j,T_j,Y_j)\}_{j=1}^n),
\end{align*}
where the first inequality follows from \eqref{eq: treatment weights} and \eqref{eq: non-treatment weights}, since the expressions inside the conditional expectations there are at most one and are equal to zero unless $D_i=1$, and the second from \eqref{eq: necessary condition step 2 causal}.
Here, by the same argument as that used in Step 2 of the proof of Theorem \ref{thm: main}
for the parent-size rule,
$$
P(Z_i<s\mid \{(X_j,T_j,Y_j)\}_{j=1}^n) \leq \frac{C_s'}{(1+|I_i|)^2}
$$
for some constant $C_s'>0$ depending only on $s$. Also, since $\mathcal E^{(2)}$ is a subset of $\mathcal E_i$, for all $(a, d)\in\{1,2\}\times\{0,1\}$,
$$
P(Z_{i, a, d}=0\mid \{(X_j,T_j,Y_j)\}_{j=1}^n) = \left(1-\frac{S_{i, a, d}}{n}\right)^n
\leq \exp(-S_{i, a, d}) \leq
\exp\left(-\frac{c_p}{2}\lfloor |I_i|/2\rfloor\right).
$$
Consequently,
$$
w_{i,1} + w_{i,0} \leq \frac{C_s'}{(1+|I_i|)^2} + 4\exp\left( -\frac{c_p}{2}\lfloor |I_i|/2\rfloor \right) \leq \frac{C_s}{(1+|I_i|)^2}
$$
for some constant $C_s>0$ depending only on $s$ and $c_p$. This completes Step 2.

{\bf Step 3.} Here, we show that there exists an event $\mathcal E$ depending only on $\{(X_i, T_i, Y_i)\}_{i=1}^n$ and a constant $c_e>0$ depending only on $s$, $c_p$, $c_{m,0}$, $c_{m,1}$, and $C_Y$ such that $E[|\widehat \tau^{\mathrm{CaF}}_{n, B}(x_0) - \tau(x_0)|\times \mathbf 1\{\mathcal E\}] \geq c_e$ for all $n\geq n_0$, where $n_0$ is a positive integer depending only on $s$, $c_p$, $c_{m,1}$, and $C_Y$. To do so, choose a positive integer $j_0$ such that
\begin{equation}\label{eq: causal proof inequality}
16\sum_{l=j_0}^{\infty}\frac{C_sC_Y}{(1+l)^2} < c_s c_{m,1}
\end{equation}
and denote
\begin{equation}\label{eq: causal proof notation}
\tilde I := \{i\in\{1,\dots, n\}\colon |I_i| \geq j_0\}\quad\text{and}\quad \tilde I^c := \{1,\dots,n\}\setminus\tilde I.
\end{equation}
Since the $X_i$ are all different,
\begin{equation}\label{eq: tail sum bound causal}
\sum_{i\in\tilde I}\frac{1}{(1+|I_i|)^2} \leq \sum_{l=j_0}^\infty\frac{2}{(1+l)^2}.
\end{equation}
Also, let
$$
\mathcal E^{(3)} := \bigcap_{i\in\tilde I^c\colon T_i = 1}\{Y_i \geq C_{Y} + c_{m,1}\}\ \cap \bigcap_{i\in\tilde I^c\colon T_i = 0}\{Y_i \leq -C_{Y}\}.
$$
Further, let $n_0\geq 4L+1$ be a positive integer such that
\begin{equation}\label{eq: causal n0}
2\exp(-c_p^2n/2)\leq c_p/4\quad\text{and}\quad 4C_Y(1-c_p/2)^n\leq c_sc_{m,1}/4\quad\text{for all }n\geq n_0,
\end{equation}
and assume that $n\geq n_0$. In addition, let
$\mathcal E := \mathcal E^{(0)}\cap\mathcal E^{(1)}\cap \mathcal E^{(2)}\cap \mathcal E^{(3)}\cap\{T_{i^*}=1\}$.
Then
\begin{align*}
& E[|\widehat \tau^{\mathrm{CaF}}_{n, B}(x_0) - \tau(x_0)|
\times \mathbf 1\{\mathcal E\}]
 \overset{(i)}{\geq} E[|E[\widehat \tau^{\mathrm{CaF}}_{n, B}(x_0) - \tau(x_0)\mid \{(X_i, T_i, Y_i)\}_{i=1}^n]|\mathbf 1\{\mathcal E\}] \\
&\quad
\overset{(ii)}{=} E\left[\left|\sum_{i=1}^n w_{i,1} Y_{i} - \sum_{i=1}^n w_{i,0}Y_i - \tau(x_0)\right|\times\mathbf 1\{\mathcal E\}\right] \\
& \quad
\overset{(iii)}{=} E\left[\left|\sum_{i=1}^n w_{i,1} (Y_{i} - f_1(x_0)) - \sum_{i=1}^n w_{i,0} (Y_{i} - f_0(x_0)) - (1-\pi_n)\tau(x_0)\right|\times\mathbf 1\{\mathcal E\}\right] \\
 &\quad
\overset{(iv)}{\geq} E\left[\left(\sum_{i=1}^n w_{i,1} (Y_{i} - f_1(x_0)) - \sum_{i=1}^n w_{i,0} (Y_{i} - f_0(x_0)) - (1-\pi_n)|\tau(x_0)|\right)_+ \times \mathbf 1\{\mathcal E\}\right] \\
&\quad
\overset{(v)}{\geq}E\left[\left(w_{i^*,1}c_{m,1}  - \sum_{i\in\tilde I}w_{i,1}|Y_i - f_1(x_0)| - \sum_{i\in\tilde I}w_{i,0}|Y_i - f_0(x_0)| - \frac{c_sc_{m,1}}{4}\right)_+\times \mathbf 1\{\mathcal E\}\right] \\ 
&\quad
\overset{(vi)}{\geq}E\left[\left(\frac{3c_s c_{m,1}}{4}  - \sum_{i\in\tilde I}\frac{C_sT_i |Y_i - f_1(x_0)|}{(1+|I_i|)^2} - \sum_{i\in\tilde I}\frac{C_s(1-T_{i})|Y_i - f_0(x_0)|}{(1+|I_i|)^2}\right)_+\times \mathbf 1\{\mathcal E\}\right] \\ 
&\quad
\overset{(vii)}{\geq}E\left[\left(\frac{3c_s c_{m,1}}{4}  - \sum_{i\in\tilde I}\frac{2C_sC_Y}{(1+|I_i|)^2} \right)_+\times \mathbf 1\{\mathcal E\}\right] \\ 
&\quad
\overset{(viii)}{\geq}C_{e,1} P(\mathcal E)
\overset{(ix)}{\geq} C_{e,2} P(\mathcal E^{(0)}\cap\mathcal E^{(1)}\cap \mathcal E^{(2)}\cap\{T_{i^*}=1\})
\overset{(x)}{\geq} c_e,
\end{align*}
for some constants $c_e, C_{e,1}, C_{e,2}>0$ depending only on $s$, $c_p$, $c_{m,0}$, $c_{m,1}$, and $C_Y$ where (i) follows from the law of iterated expectations, Jensen's inequality, and convexity of the function $x\mapsto |x|$, (ii) from \eqref{eq: caf from weights}, (iii) from \eqref{eq: causal weight sums} and the equality $\tau(x_0) = f_1(x_0) - f_0(x_0)$, (iv) from the definition $(x)_+ := \max(0,x)$ for all $x\in\mathbb R$ and the inequality $|a-b|\geq (a-|b|)_+$ for all $a,b\in\mathbb R$, (v) from the definition of $\mathcal E$, \ref{as: expectation squared upper bound causal}, the fact that the weights $w_{i,1}$ and $w_{i,0}$ are nonnegative, and the bound $(1-\pi_n)|\tau(x_0)|\leq 4C_Y(1-c_p/2)^n\leq c_sc_{m,1}/4$, which holds on $\mathcal E^{(0)}$ by \eqref{eq: causal pi bound}, the inequality $|\tau(x_0)|\leq|f_1(x_0)|+|f_0(x_0)|\leq 2C_Y$, and \eqref{eq: causal n0}, (vi) from Steps 1 and 2 and the observation that $w_{i,1} = T_i w_{i,1}$ and $w_{i,0} = (1-T_i)w_{i,0}$ for all $i=1,\dots, n$, (vii) from the law of iterated expectations, applied conditional on $\{(X_i,T_i)\}_{i=1}^n$ and $\{Y_i\}_{i\in\tilde I^c}$, with respect to which $\mathbf 1\{\mathcal E\}$ is measurable, Jensen's inequality, convexity of the function $x\mapsto (x)_+$, independence of the observations $(X_i,T_i,Y_i)$, $i=1,\dots,n$, and the bounds $E[|Y_i - f_d(x_0)|\mid X_i, T_i = d]\leq 2C_Y$ for $d\in\{0,1\}$, which follow from \ref{as: expectation squared upper bound causal} and $|f_d(x_0)|\leq C_Y$, (viii) from setting $C_{e,1} := c_s c_{m,1}/ 2$, using \eqref{eq: causal proof inequality}, \eqref{eq: causal proof notation}, and \eqref{eq: tail sum bound causal}, (ix) from setting $C_{e,2} := C_{e,1}\min\{c_{m,0},c_{m,1}\}^{2j_0}$ and using $P(\mathcal E^{(3)}\mid\{(X_i,T_i)\}_{i=1}^n)\geq \min\{c_{m,0},c_{m,1}\}^{|\tilde I^c|}\geq \min\{c_{m,0},c_{m,1}\}^{2j_0}$, which holds by \ref{as: probability upper bound causal}, \ref{as: probability lower bound causal}, independence of the observations, $\min\{c_{m,0},c_{m,1}\}\leq 1$, and $|\tilde I^c|\leq 2j_0$ (since the $X_i$ are all different, at most two indices $i$ satisfy $|I_i| = l$ for each $l$), together with the fact that $\mathcal E^{(0)}$, $\mathcal E^{(1)}$, $\mathcal E^{(2)}$, and $\{T_{i^*}=1\}$ depend only on $\{(X_i,T_i)\}_{i=1}^n$, and (x) from setting $c_e := C_{e,2}c_p/4$ and using the inequality $P(\mathcal E^{(0)}\cap\mathcal E^{(1)}\cap \mathcal E^{(2)}\cap\{T_{i^*}=1\}) \geq P(\mathcal E^{(0)}) + P(\mathcal E^{(1)}) + P(\mathcal E^{(2)}) + P(T_{i^*}=1) - 3\geq c_p/4$, which follows from \eqref{eq: causal E0 probability}, \eqref{eq: causal n0}, Steps 1 and 2, and \ref{as: overlap condition causal}. This completes Step 3.

{\bf Step 4.} Here, we complete the proof. Denote $C := \sum_{l=0}^\infty1/(1+l)^2$ and observe that
\begin{equation}\label{eq: sum bound causal}
\sum_{i=1}^n \frac{1}{(1+|I_i|)^2} \leq 2C
\end{equation}
since the $X_i$ are all different. Then
\begin{align}
& 
E\left[ \mathbf 1\{\mathcal B\}\left| \frac{\sum_{i=1}^nT_i N_i D_i (Y_i - f_1(x_0))}{\sum_{i=1}^n T_i N_i D_i} \right|^2 \times\mathbf 1\{\mathcal E\}\right]
\overset{(i)}{\leq} E\left[ \mathbf 1\{\mathcal B\} \frac{\sum_{i=1}^nT_i N_i D_i (Y_i - f_1(x_0))^2}{\sum_{i=1}^n T_i N_i D_i} \times\mathbf 1\{\mathcal E\}\right] \nonumber\\
& \qquad
\overset{(ii)}{=} E\left[ \sum_{i=1}^n w_{i,1}(Y_i - f_1(x_0))^2\times\mathbf 1\{\mathcal E\} \right]
 \overset{(iii)}{\leq} C_s\sum_{i=1}^n E\left[ \frac{T_i(Y_i - f_1(x_0))^2}{(1 + |I_i|)^2} \times\mathbf 1\{\mathcal E\}\right] \nonumber\\
 & \qquad
 \overset{(iv)}{\leq} C_s\sum_{i=1}^n E\left[ \frac{T_i(Y_i - f_1(x_0))^2}{(1 + |I_i|)^2}\right]
 \overset{(v)}{\leq} 4C_sC_Y^2\sum_{i=1}^n E\left[\frac{1}{(1+|I_i|)^2}\right] 
\overset{(vi)}{\leq} 8C_sC_Y^2 C,\label{eq: step 4 causal 1}
\end{align}
where (i) follows from Jensen's inequality, (ii) from the law of iterated expectations and \eqref{eq: treatment weights}, (iii) from Step 2 and the observation that $w_{i,1} = T_i w_{i,1}$ for all $i=1,\dots, n$, (iv) from $\mathbf 1\{\mathcal E\}\in\{0,1\}$, (v) from the law of iterated expectations and \ref{as: expectation squared upper bound causal}, and (vi) from \eqref{eq: sum bound causal}. Similarly,
\begin{equation}\label{eq: step 4 causal 2}
E\left[ \mathbf 1\{\mathcal B\}\left| \frac{\sum_{i=1}^n(1-T_i) N_i D_i (Y_i - f_0(x_0))}{\sum_{i=1}^n (1-T_i) N_i D_i} \right|^2 \times\mathbf 1\{\mathcal E\}\right] \leq 8C_sC_Y^2 C.
\end{equation}
Thus,
\begin{align}
&
E[| \widehat\tau^{\mathrm{CaF}}_{n,B}(x_0) - \tau(x_0) |^2\times \mathbf 1\{\mathcal E\}]
\overset{(i)}{\leq} \frac{1}{B}\sum_{b=1}^BE[| \widehat\tau^{\mathrm{CaT}}(x_0; \{(X_i^{*b},T_i^{*b},Y_i^{*b})\}_{i=1}^n) - \tau(x_0) |^2\times\mathbf 1\{\mathcal E\}] \nonumber\\
& \qquad
\overset{(ii)}{=} E\left[\mathbf 1\{\mathcal B\}\left| \frac{\sum_{i=1}^n T_i N_i D_i Y_i}{\sum_{i=1}^n T_i N_i D_i} - \frac{\sum_{i=1}^n (1-T_i) N_i D_i Y_i}{\sum_{i=1}^n (1-T_i) N_i D_i} - \tau(x_0) \right|^2\times\mathbf 1\{\mathcal E\}\right] \nonumber\\
& \qquad\quad
+ E\left[\mathbf 1\{\mathcal B^c\}\tau(x_0)^2\times\mathbf 1\{\mathcal E\}\right] \nonumber\\
& \qquad
\overset{(iii)}{\leq} 2E\left[\mathbf 1\{\mathcal B\}\left| \frac{\sum_{i=1}^n T_i N_i D_i (Y_i - f_1(x_0))}{\sum_{i=1}^n T_i N_i D_i} \right|^2\times \mathbf 1\{\mathcal E\}\right] \nonumber\\
&
\qquad \quad + 2E\left[\mathbf 1\{\mathcal B\}\left| \frac{\sum_{i=1}^n (1-T_i) N_i D_i (Y_i - f_0(x_0))}{\sum_{i=1}^n (1-T_i) N_i D_i} \right|^2\times \mathbf 1\{\mathcal E\}\right] + 4C_Y^2
\overset{(iv)}{\leq} 32C_sC_Y^2 C + 4C_Y^2,\label{eq: step 4 causal final bound}
\end{align}
where (i) follows from Jensen's inequality, (ii) from the definition of the causal tree estimator, which is equal to zero on $\mathcal B^c$, (iii) from the equality $\tau(x_0) = f_1(x_0) - f_0(x_0)$, the bound $|\tau(x_0)|\leq 2C_Y$, and the inequality $(a-b)^2 \leq 2a^2 + 2b^2$ for all $a, b\in\mathbb R$, and (iv) from \eqref{eq: step 4 causal 1} and \eqref{eq: step 4 causal 2}.

Also, for any constant $L>0$, by Step 3 and H\"{o}lder's inequality,
\begin{align*}
c_e & \leq E[| \widehat \tau^{\mathrm{CaF}}_{n,B}(x_0) - \tau(x_0) |\times\mathbf 1\{\mathcal E\}]\\
& \leq L + E[| \widehat \tau^{\mathrm{CaF}}_{n,B}(x_0) - \tau(x_0) |\times \mathbf 1\{\mathcal E\}\times \mathbf 1\{ | \widehat \tau^{\mathrm{CaF}}_{n,B}(x_0) - \tau(x_0) | > L\}] \\
& \leq L + ( E[| \widehat \tau^{\mathrm{CaF}}_{n,B}(x_0) - \tau(x_0) |^2\times\mathbf 1\{\mathcal E\}]  )^{1/2}(P(| \widehat \tau^{\mathrm{CaF}}_{n,B}(x_0) - \tau(x_0) | > L))^{1/2}.
\end{align*}
Setting here $L:=c_e/2$ and rearranging yields
$$
P(| \widehat \tau^{\mathrm{CaF}}_{n,B}(x_0) - \tau(x_0) | > c_e/2) \geq \frac{c_e^2}{4E[| \widehat \tau^{\mathrm{CaF}}_{n,B}(x_0) - \tau(x_0) |^{2}\times\mathbf 1\{\mathcal E\}]} \geq \frac{c_e^2}{128C_sC_Y^2 C + 16C_Y^2},
$$
where the second inequality follows from \eqref{eq: step 4 causal final bound}. This completes Step 4 and the proof of the theorem.
\end{proof}

\begin{proof}[Proof of Theorem \ref{thm: causal forest} for Child-Size Rule]
Throughout this proof, the causal trees are constructed as in Section~\ref{sec: causal forests} but with the child-size rule of Appendix~\ref{sec: appendix child-size}, i.e., with $\mathcal S_{\mathrm{CSR}}^{\mathrm{CaT}}$ in place of $\mathcal S_{\mathrm{PSR}}^{\mathrm{CaT}}$. The proof is the same as that for the parent-size rule, with the only difference in Step 2, where we now need a new version of the necessary condition in \eqref{eq: necessary condition step 2 causal}. To clarify, with the child-size rule, a necessary condition for $D_i=1$ is
\begin{equation}\label{eq: necessary condition for split causal child rule}
Z_{i,1} < s\quad\text{or}\quad Z_{i,2}<s\quad\text{or}\quad
Z_{i, a, d}=0 \text{ for some $(a, d)\in\{1,2\}\times\{0,1\}$},
\end{equation}
where $Z_{i,1} := \sum_{j\in I_{i,1}} N_j$ and $Z_{i,2} := \sum_{j\in I_{i,2}} N_j$.
Indeed, suppose instead that $Z_{i,1}\geq s$, $Z_{i,2}\geq s$, and
$Z_{i, a, d}\geq1$ for all $(a, d) \in \{1,2\}\times\{0,1\}$. If $D_i=1$, then all observations from
$I_i$ that appear in the bootstrap sample belong to the terminal node
$\mathcal I^*(x_0)$. Since $Z_{i,1}\geq s$ and $Z_{i,2}\geq s$, this node satisfies the split size requirement for both children of the child-size rule. Thus, because each of $I_{i,1}$ and $I_{i,2}$ contains at least one treated and one untreated unit in the
bootstrap sample, $\mathcal I^*(x_0)$ contains at least one candidate split point, contradicting the fact that $\mathcal I^*(x_0)$ is terminal and yielding the necessary condition for $D_i=1$ in \eqref{eq: necessary condition for split causal child rule}.

In turn, using \eqref{eq: necessary condition for split causal child rule} instead of \eqref{eq: necessary condition step 2 causal}, we now have
\begin{align*}
&w_{i,1} + w_{i,0} 
\leq 
P(D_i=1\mid \{(X_j,T_j,Y_j)\}_{j=1}^n)\\
&\quad \leq 
\sum_{a=1}^2 P(Z_{i,a}<s\mid \{(X_j,T_j,Y_j)\}_{j=1}^n) +
\sum_{a=1}^2\sum_{d=0}^1
P(Z_{i, a, d}=0\mid \{(X_j,T_j,Y_j)\}_{j=1}^n),
\end{align*}
where
$$
\sum_{a=1}^2 P(Z_{i, a}<s \mid \{(X_j,T_j,Y_j)\}_{j=1}^n)\leq \frac{C_s'}{(1+|I_i|)^2}
$$
for some constant $C_s'>0$ depending only on $s$ by the same argument as that used in Step 2 of the proof of Theorem \ref{thm: main} for the child-size rule. The rest of the proof is the same as that for the parent-size rule.
\end{proof}

\subsection{Proofs for Section~\ref{sec: dml}}

\begin{proof}[Proof of Theorem \ref{thm: dml consistency}]
We first introduce some notation. For $t\in\{0,1\}$, let $N_t:=\sum_{i=1}^n\mathbf 1\{T_i=t\}$ and $\pi_t:=P(T=t)$, and note that $\pi_t\geq c_p$ by \ref{as: dml overlap}. Let $\mathcal F_n$ be the $\sigma$-field generated by $\{(X_i,T_i)\}_{i=1}^n$ and by the bootstrap resampling indices (as well as any randomization used for tie-breaking) underlying $\widehat f_0$, $\widehat f_1$, and $\widetilde p_n$, and let $\mathcal A_n$ be the $\sigma$-field generated by $\mathcal F_n$ and $\{Y_i\}_{i=1}^n$. Also, let $Z=(X,T,Y)$ be a random vector that has the same distribution as $Z_1^e$ and is independent of $\mathcal A_n$, and let $\mathcal N:=\{N_0N_1>0\}$, which is $\mathcal F_n$-measurable. On $\mathcal N$, conditional on $\mathcal A_n$, the scores $\widehat\psi_1^\delta,\dots,\widehat\psi_m^\delta$ are i.i.d.\ with the same distribution as $\psi(Z;\widehat f_0,\widehat f_1,\widehat p_{n,\delta})$, so that
$$
\mu_n:=E[\widehat\theta_{n,m}^{\delta}\mid\mathcal A_n] = E[\psi(Z;\widehat f_0,\widehat f_1,\widehat p_{n,\delta})\mid\mathcal A_n]\quad\text{on }\mathcal N.
$$
Since the event that some of the $X_i$ coincide has probability zero by \ref{as: dml density}, we restrict attention throughout the proof to the event that the $X_i$ are all different.

Next, fix $t\in\{0,1\}$ and suppose that $N_t\geq 1$. Since $s_t=2$, the trees underlying $\widehat f_t$ are fully grown, and since the $X_i$ are all different, each terminal node of such a tree contains (copies of) a single observation. Hence, the tree estimate at $x\in[0,1]$ is equal to $Y_i$, where $i$ is the index of the observation whose covariate is closest to $x$ among the observations in the bootstrap sample, with ties, which occur only for finitely many $x$, resolved as in Section~\ref{sec: regression forests}. In particular, the tree estimate does not depend on which split points are selected at the nonterminal nodes. Therefore,
\begin{equation}\label{eq: dml outcome weights}
\widehat f_t(x)=\sum_{i\colon T_i=t}w_{i,t}(x)Y_i,\quad x\in[0,1],
\end{equation}
where $w_{i,t}(x)$ is the fraction of the $B_t$ trees in which observation $i$ is the observation whose covariate is closest to $x$ among the observations in the bootstrap sample (or the conditional probability of this event given $\{(X_j,T_j)\}_{j=1}^n$ if $B_t=\infty$). The weights $w_{i,t}(x)$ are $\mathcal F_n$-measurable and satisfy $w_{i,t}(x)\geq 0$ and $\sum_{i\colon T_i=t}w_{i,t}(x)=1$. Further, denote
$$
\varepsilon_i:=Y_i-f_{T_i}(X_i),\quad b_t(x):=\sum_{i\colon T_i=t}w_{i,t}(x)\big(f_t(X_i)-f_t(x)\big),\quad\text{and}\quad \bar w_{i,t}:=\int w_{i,t}(x)\,dF_X(x),
$$
so that
\begin{equation}\label{eq: dml outcome error}
\widehat f_t(x)-f_t(x)=b_t(x)+\sum_{i\colon T_i=t}w_{i,t}(x)\varepsilon_i,\quad x\in[0,1].
\end{equation}
Conditional on $\mathcal F_n$, the $\varepsilon_i$ are independent and satisfy $E[\varepsilon_i\mid\mathcal F_n]=0$ and $E[\varepsilon_i^2\mid\mathcal F_n]\leq E[Y_i^2\mid X_i,T_i]\leq C_Y^2$ by \ref{as: dml moments}.

We now proceed in five steps. In the first step, we bound the integrated weights $\bar w_{i,t}$. In the second step, we bound the integrated smoothing bias $b_t$. In the third step, we bound the conditional bias $\mu_n-\theta_0$. In the fourth step, we bound the deviation of $\widehat\theta_{n,m}^{\delta}$ from $\mu_n$. In the fifth step, we complete the proof.

{\bf Step 1.} Here, we show that for $t\in\{0,1\}$,
\begin{equation}\label{eq: dml integrated weights}
E\left[\sum_{i\colon T_i=t}\bar w_{i,t}^2\,\mathbf 1\{N_t\geq 1\}\right]\leq\frac{C_1}{n}
\end{equation}
for some constant $C_1>0$ depending only on $c_p$. To do so, fix $t\in\{0,1\}$ and consider a single tree underlying $\widehat f_t$, constructed from a bootstrap sample of size $N_t\geq 1$ drawn from the observations with $T_i=t$. Let $R$ be the set of indices of the observations appearing in this bootstrap sample and let $K:=|R|$. For all $i\in R$, let $a_i$ be the $F_X$-measure of the set of points $x\in[0,1]$ such that $X_i$ is closest to $x$ among $\{X_j\}_{j\in R}$, and for all $i\notin R$ with $T_i=t$, let $a_i:=0$. Then $\bar w_{i,t}$ is the average of the $a_i$ over the $B_t$ trees (or their conditional expectation given $\{(X_j,T_j)\}_{j=1}^n$ if $B_t=\infty$). Since the trees are identically distributed conditional on $\{(X_j,T_j)\}_{j=1}^n$, Jensen's inequality yields
\begin{equation}\label{eq: dml one tree reduction}
E\left[\sum_{i\colon T_i=t}\bar w_{i,t}^2\,\mathbf 1\{N_t\geq 1\}\right]\leq E\left[\sum_{i\in R}a_i^2\,\mathbf 1\{N_t\geq 1\}\right].
\end{equation}

To bound the right-hand side of \eqref{eq: dml one tree reduction}, let $F_t$ denote the conditional distribution of $X$ given $T=t$ and $G_t$ the corresponding cumulative distribution function, which is continuous and satisfies $G_t(0)=0$ and $G_t(1)=1$ by \ref{as: dml density}. For any Borel set $A\subset[0,1]$,
\begin{equation}\label{eq: dml measure comparison}
P(X\in A)\leq\frac1{c_p}\int_A P(T=t\mid X=x)\,dF_X(x)=\frac{\pi_t}{c_p}F_t(A)\leq\frac{F_t(A)}{c_p}
\end{equation}
by \ref{as: dml overlap}. Let $X_{(1)}<\dots<X_{(K)}$ be the values of $\{X_i\}_{i\in R}$ arranged in increasing order, set $X_{(0)}:=0$ and $X_{(K+1)}:=1$, and let $a_{(j)}$ denote the $a_i$ corresponding to $X_{(j)}$. Since the set of points closest to $X_{(j)}$ is contained in $[X_{(j-1)},X_{(j+1)}]$, \eqref{eq: dml measure comparison} gives
$$
a_{(j)}\leq\frac{\Delta_j+\Delta_{j+1}}{c_p},\quad j=1,\dots,K,
$$
where $\Delta_j:=G_t(X_{(j)})-G_t(X_{(j-1)})$ for $j=1,\dots,K+1$. Let $\mathcal T$ be the $\sigma$-field generated by $\{T_i\}_{i=1}^n$ and the bootstrap draws. Conditional on $\mathcal T$, the $X_i$ with $i\in R$ are i.i.d.\ with distribution $F_t$, so that the $G_t(X_i)$ with $i\in R$ are i.i.d.\ uniform on $[0,1]$ and each $\Delta_j$ has the $\operatorname{Beta}(1,K)$ distribution. Hence,
\begin{align}
E\left[\sum_{i\in R}a_i^2\Bigm|\mathcal T\right]
&\overset{(i)}{\leq}\frac{2}{c_p^2}\sum_{j=1}^{K}E[\Delta_j^2+\Delta_{j+1}^2\mid\mathcal T]
\overset{(ii)}{\leq}\frac{4}{c_p^2}\sum_{j=1}^{K+1}E[\Delta_j^2\mid\mathcal T]
\overset{(iii)}{=}\frac{8}{c_p^2(K+2)},\label{eq: dml spacing bound}
\end{align}
where (i) follows from the inequality $(a+b)^2\leq 2a^2+2b^2$ for all $a,b\in\mathbb R$, (ii) from the fact that each $\Delta_j$ appears at most twice in the sum, and (iii) from $E[\Delta_j^2\mid\mathcal T]=2/((K+1)(K+2))$.

Next, we bound $E[(K+2)^{-1}\mid\{T_i\}_{i=1}^n]$. Observe that $K=\sum_{i\colon T_i=t}\mathbf 1\{i\in R\}$, where
$$
E[K\mid\{T_i\}_{i=1}^n]=N_t\big(1-(1-1/N_t)^{N_t}\big)\geq(1-e^{-1})N_t,
$$
and the indicators $\mathbf 1\{i\in R\}$ are pairwise nonpositively correlated since $(1-2/N_t)^{N_t}\leq(1-1/N_t)^{2N_t}$, so that $\Var(K\mid\{T_i\}_{i=1}^n)\leq N_t/4$. Therefore, by Chebyshev's inequality,
$$
P\Big(K\leq E[K\mid\{T_i\}_{i=1}^n]/2\Bigm|\{T_i\}_{i=1}^n\Big)\leq\frac{4\Var(K\mid\{T_i\}_{i=1}^n)}{(E[K\mid\{T_i\}_{i=1}^n])^2}\leq\frac{1}{(1-e^{-1})^2N_t}.
$$
Since $(K+2)^{-1}\leq 1/2$ always and $(K+2)^{-1}\leq 2/((1-e^{-1})N_t)$ whenever $K>E[K\mid\{T_i\}_{i=1}^n]/2$, it follows that
\begin{equation}\label{eq: dml occupancy bound}
E\big[(K+2)^{-1}\mid\{T_i\}_{i=1}^n\big]\leq\left(\frac{1}{2(1-e^{-1})^2}+\frac{2}{1-e^{-1}}\right)\frac{1}{N_t}\leq\frac{5}{N_t}.
\end{equation}
Finally, since $N_t$ has the binomial distribution with $n$ trials and success probability $\pi_t\geq c_p$,
$$
E\left[\frac{\mathbf 1\{N_t\geq1\}}{N_t}\right]\leq 2E\left[\frac{1}{N_t+1}\right]=\frac{2(1-(1-\pi_t)^{n+1})}{(n+1)\pi_t}\leq\frac{2}{c_pn}.
$$
Combining this bound with \eqref{eq: dml one tree reduction}, \eqref{eq: dml spacing bound}, \eqref{eq: dml occupancy bound}, and the law of iterated expectations yields \eqref{eq: dml integrated weights} with $C_1:=80/c_p^3$. This completes Step 1.

{\bf Step 2.} Here, we show that for $t\in\{0,1\}$,
\begin{equation}\label{eq: dml smoothing bias}
E\left[\left(\int|b_t(x)|\,dF_X(x)\right)^2\mathbf 1\{N_t\geq1\}\right]\leq\frac{C_2}{n^2}
\end{equation}
for some constant $C_2>0$ depending only on $c_X$, $c_p$, and $L_f$. To do so, fix $t\in\{0,1\}$ and, for a single tree underlying $\widehat f_t$, let $D(x):=\min_{i\in R}|X_i-x|$ be the distance between $x$ and the closest covariate among the observations in the bootstrap sample, with $R$ as in Step 1. By \ref{as: dml smoothness} and the definition of the weights $w_{i,t}(x)$, $|b_t(x)|\leq L_f\sum_{i\colon T_i=t}w_{i,t}(x)|X_i-x|$, where the right-hand side is $L_f$ times the average of $D(x)$ over the $B_t$ trees (or its conditional expectation given $\{(X_j,T_j)\}_{j=1}^n$ if $B_t=\infty$). Hence, by Jensen's inequality, applied first to the integral and then to the average over trees, and since the trees are identically distributed,
\begin{equation}\label{eq: dml bias reduction}
E\left[\left(\int|b_t(x)|\,dF_X(x)\right)^2\mathbf 1\{N_t\geq1\}\right]\leq L_f^2\sup_{x\in[0,1]}E[D(x)^2\mathbf 1\{N_t\geq 1\}].
\end{equation}
Now, fix $x\in[0,1]$ and $r\in(0,1]$, and let $L(x,r):=\sum_{i=1}^n\mathbf 1\{T_i=t,\ |X_i-x|\leq r\}$. If $N_t\geq 1$, then
$$
P\big(D(x)>r\mid\{(X_i,T_i)\}_{i=1}^n\big)=\left(1-\frac{L(x,r)}{N_t}\right)^{N_t}\leq e^{-L(x,r)}
$$
by the inequality $1-u\leq e^{-u}$ for all $u\in\mathbb R$. Also, $L(x,r)$ has the binomial distribution with $n$ trials and success probability $P(T=t,|X-x|\leq r)\geq c_pc_Xr$ by \ref{as: dml density} and \ref{as: dml overlap}, since $[x-r,x+r]\cap[0,1]$ has length at least $r$. Therefore,
$$
P(D(x)>r,\ N_t\geq1)\leq E\big[e^{-L(x,r)}\big]\leq\big(1-(1-e^{-1})c_pc_Xr\big)^n\leq e^{-\kappa nr},
$$
where $\kappa:=(1-e^{-1})c_pc_X$. Since $D(x)\leq 1$, it follows that
$$
E[D(x)^2\mathbf 1\{N_t\geq1\}]=\int_0^1 2rP(D(x)>r,\ N_t\geq1)\,dr\leq\int_0^\infty 2re^{-\kappa nr}\,dr=\frac{2}{\kappa^2n^2}.
$$
Combining this bound with \eqref{eq: dml bias reduction} yields \eqref{eq: dml smoothing bias} with $C_2:=2L_f^2/\kappa^2$. This completes Step 2.

{\bf Step 3.} Here, we show that
\begin{equation}\label{eq: dml conditional bias bound}
E[(\mu_n-\theta_0)^2\mathbf 1_{\mathcal N}]\leq\frac{C_3}{n}
\end{equation}
for some constant $C_3>0$ depending only on $c_X$, $c_p$, $L_f$, $C_Y$, and $\delta$, where $\mathbf 1_{\mathcal N}:=\mathbf 1\{\mathcal N\}$. To do so, denote
$$
h_1(x):=\frac{\widehat p_{n,\delta}(x)-p(x)}{\widehat p_{n,\delta}(x)}\quad\text{and}\quad h_0(x):=\frac{\widehat p_{n,\delta}(x)-p(x)}{1-\widehat p_{n,\delta}(x)},\quad x\in[0,1].
$$
These functions are $\mathcal F_n$-measurable since $\widehat p_{n,\delta}$ depends only on $\{(X_i,T_i)\}_{i=1}^n$ and the bootstrap samples underlying $\widetilde p_n$, and they satisfy $|h_t(x)|\leq 1/\delta$ since $\delta\leq\widehat p_{n,\delta}(x)\leq 1-\delta$ and $|\widehat p_{n,\delta}(x)-p(x)|\leq 1$. By \eqref{eq: dml bias} and \eqref{eq: dml outcome error}, on $\mathcal N$,
$$
\mu_n-\theta_0=\int\big(h_1(x)b_1(x)+h_0(x)b_0(x)\big)\,dF_X(x)+\sum_{t=0}^1\sum_{i\colon T_i=t}\gamma_{i,t}\varepsilon_i,
$$
where $\gamma_{i,t}:=\int h_t(x)w_{i,t}(x)\,dF_X(x)$ is $\mathcal F_n$-measurable and satisfies $|\gamma_{i,t}|\leq\bar w_{i,t}/\delta$. Therefore,
\begin{align*}
E[(\mu_n-\theta_0)^2\mathbf 1_{\mathcal N}]
&\overset{(i)}{\leq}2E\left[\left(\int\big(|h_1b_1|+|h_0b_0|\big)\,dF_X\right)^2\mathbf 1_{\mathcal N}\right]+2E\left[\left(\sum_{t=0}^1\sum_{i\colon T_i=t}\gamma_{i,t}\varepsilon_i\right)^2\mathbf 1_{\mathcal N}\right]\\
&\overset{(ii)}{\leq}\frac{4}{\delta^2}\sum_{t=0}^1E\left[\left(\int|b_t|\,dF_X\right)^2\mathbf 1_{\mathcal N}\right]+\frac{2C_Y^2}{\delta^2}\sum_{t=0}^1E\left[\sum_{i\colon T_i=t}\bar w_{i,t}^2\,\mathbf 1_{\mathcal N}\right]\\
&\overset{(iii)}{\leq}\frac{8C_2}{\delta^2n^2}+\frac{4C_Y^2C_1}{\delta^2n}\leq\frac{C_3}{n},
\end{align*}
where (i) follows from the inequality $(a+b)^2\leq2a^2+2b^2$ for all $a,b\in\mathbb R$, (ii) from $|h_t|\leq 1/\delta$, the same inequality, the law of iterated expectations applied conditional on $\mathcal F_n$, with respect to which the $\gamma_{i,t}$ and $\mathbf 1_{\mathcal N}$ are measurable, the properties of the $\varepsilon_i$ stated before Step 1, and $|\gamma_{i,t}|\leq\bar w_{i,t}/\delta$, and (iii) from Steps 1 and 2 and $\mathbf 1_{\mathcal N}\leq\mathbf 1\{N_t\geq1\}$, with $C_3:=(8C_2+4C_Y^2C_1)/\delta^2$. This completes Step 3.

{\bf Step 4.} Here, we show that
\begin{equation}\label{eq: dml evaluation bound}
E[(\widehat\theta_{n,m}^{\delta}-\mu_n)^2\mathbf 1_{\mathcal N}]\leq\frac{36C_Y^2}{\delta^2m}.
\end{equation}
To do so, observe that on $\mathcal N$, since the evaluation scores are i.i.d.\ conditional on $\mathcal A_n$,
$$
E[(\widehat\theta_{n,m}^{\delta}-\mu_n)^2\mid\mathcal A_n]\leq\frac1m E[\psi(Z;\widehat f_0,\widehat f_1,\widehat p_{n,\delta})^2\mid\mathcal A_n].
$$
Since $\delta\leq\widehat p_{n,\delta}\leq1-\delta$ and at most one of $T$ and $1-T$ is nonzero, the definition of $\psi$ in \eqref{eq: dml score} gives
$$
|\psi(Z;\widehat f_0,\widehat f_1,\widehat p_{n,\delta})|\leq|\widehat f_1(X)|+|\widehat f_0(X)|+\frac{|Y|+|\widehat f_1(X)|+|\widehat f_0(X)|}{\delta}\leq\frac{2}{\delta}\big(|Y|+|\widehat f_1(X)|+|\widehat f_0(X)|\big),
$$
and so $\psi(Z;\widehat f_0,\widehat f_1,\widehat p_{n,\delta})^2\leq 12\delta^{-2}(Y^2+\widehat f_1(X)^2+\widehat f_0(X)^2)$. Here, $E[Y^2]\leq C_Y^2$ by \ref{as: dml moments}. Also, by \eqref{eq: dml outcome weights} and Jensen's inequality, $\widehat f_t(x)^2\leq\sum_{i\colon T_i=t}w_{i,t}(x)Y_i^2$ for all $x\in[0,1]$, so that $E[\widehat f_t(x)^2\mid\mathcal F_n]\leq C_Y^2$ on $\{N_t\geq1\}$ by \ref{as: dml moments}, and hence $E[\widehat f_t(X)^2\mathbf 1_{\mathcal N}]\leq C_Y^2$ since $X$ is independent of $\mathcal A_n$. Combining these bounds with the law of iterated expectations yields \eqref{eq: dml evaluation bound}. This completes Step 4.

{\bf Step 5.} Here, we complete the proof. Observe that $|f_t(x)|\leq (E[Y^2\mid T=t,X=x])^{1/2}\leq C_Y$ for all $x\in[0,1]$ and $t\in\{0,1\}$ by Jensen's inequality and \ref{as: dml moments}, so that $|\theta_0|\leq 2C_Y$. Also,
$$
P(\mathcal N^c)\leq(1-\pi_0)^n+(1-\pi_1)^n\leq2(1-c_p)^n\leq 2e^{-c_pn}\leq\frac{2}{c_pn},
$$
and $\widehat\theta_{n,m}^{\delta}=0$ on $\mathcal N^c$. Moreover, $E[(\widehat\theta_{n,m}^{\delta}-\mu_n)(\mu_n-\theta_0)\mathbf 1_{\mathcal N}]=0$ by the law of iterated expectations, since $\mu_n$ and $\mathbf 1_{\mathcal N}$ are $\mathcal A_n$-measurable and $E[\widehat\theta_{n,m}^{\delta}-\mu_n\mid\mathcal A_n]=0$ on $\mathcal N$. Therefore,
\begin{align*}
E\big[(\widehat\theta_{n,m}^{\delta}-\theta_0)^2\big]
&=\theta_0^2P(\mathcal N^c)+E[(\widehat\theta_{n,m}^{\delta}-\mu_n)^2\mathbf 1_{\mathcal N}]+E[(\mu_n-\theta_0)^2\mathbf 1_{\mathcal N}]\\
&\leq\frac{8C_Y^2}{c_pn}+\frac{36C_Y^2}{\delta^2m}+\frac{C_3}{n}
\end{align*}
by Steps 3 and 4. This yields \eqref{eq: dml mse} with a constant $C>0$ depending only on $c_X$, $c_p$, $L_f$, $C_Y$, and $\delta$, and in particular independent of $n$, $m$, $B_0$, $B_1$, and $B_p$. This completes Step 5 and the proof of the theorem.
\end{proof}

\begin{proof}[Proof of Theorem \ref{thm: dml no trimming}]
We first introduce some notation. Let $\lambda:=\log 2<1$. Since $m=O(n)$, there exists a constant $C_m>0$ such that $m\leq C_mn$ for all sufficiently large $n$. For $m\geq3$, let
$$
K:=\big\lceil\log m+(s_p+3)\log\log m\big\rceil.
$$
Then, given that $m\to\infty$ as $n$ gets large, we have $K\leq2\log m\leq2\log(C_mn)$ for all sufficiently large $n$, so that $K/n\to0$ and $K\leq n$ eventually. Also, define
\[
\mathcal X_n:=\{x\in[0,1]: |x-X_i|\neq |x-X_j|
\text{ for all }1\leq i<j\leq n\}.
\]
By continuity of the distribution of $X$ and independence of the training and evaluation samples, all evaluation covariates belong to $\mathcal X_n$ almost surely. In addition, for each $x\in\mathcal X_n$, let $S_K(x)$ be the set of indices of the $K$ training covariates closest to $x$.

We proceed in three steps. In the first step, we show that for each $x\in\mathcal X_n$, $\widetilde p_n(x)$ is small whenever all training observations with indices in $S_K(x)$ are untreated. In the second step, we show that the number of treated evaluation observations at which this happens diverges. In the third step, we complete the proof.

{\bf Step 1.} Here, we show that there exists a positive integer $n_1$ such that for all $n\geq n_1$ and all $x\in\mathcal X_n$ such that $T_j=0$ for every $j\in S_K(x)$,
\begin{equation}\label{eq: dml small propensity}
\widetilde p_n(x)\leq\frac1m.
\end{equation}
To do so, we first establish a property of the binary classification splitting criterion under the parent-size rule. Call a nonempty set of observations in a bootstrap sample an untreated block if their treatment indicators are all zero and their covariates are consecutive among covariates present in the bootstrap sample. Also, call a node mixed if it contains both treated and untreated observations. We claim that an optimizing split of a mixed node containing an untreated block never separates observations of that block.

To prove this claim, order the $N$ observations of such a node by their covariates, counting bootstrap multiplicities, let $S$ be their total treated count, and let $S_j$ be the treated count among the first $j$ observations. Minimizing the weighted Gini impurity is equivalent to maximizing
$$
Q(j):=\frac{S_j^2}{j}+\frac{(S-S_j)^2}{N-j}
$$
over the admissible split positions $j$. Let $j_s$ be the number of observations preceding the block and $j_e$ the number up to its end. For $j_s\leq j\leq j_e$, we have $S_j=S_{j_s}$. Since the node is mixed, we have $S>0$, and so it follows that $Q(j)$ is strictly convex on $(j_s, j_e)$. If $j_s\geq1$ and $j_e\leq N-1$, both block boundaries can be used for the split under the parent-size rule, and $Q(j)<\max\{Q(j_s),Q(j_e)\}$ for all $j$ such that $j_s < j < j_e$. If $j_s=0$, then $Q(j)=S^2/(N-j)$ is strictly increasing within the block, and the right boundary of the block can be used for the split because the node is mixed. The case $j_e=N$ is analogous. Thus no maximizing split separates observations of the block, which proves the claim. It follows by considering the successive splits from the initial node that every mixed node containing an observation of the block contains the entire block.

Now, fix $x\in\mathcal X_n$ with all training observations with indices in $S_K(x)$ untreated and consider one bootstrap tree underlying $\widetilde p_n$. Let $Z_K$ be the total bootstrap multiplicity of the observations with indices in $S_K(x)$, so that, conditional on the training data, $Z_K$ is binomial with $n$ trials and success probability $K/n$. On the event $\{Z_K\geq s_p\}$, the bootstrap observation closest to $x$ has index in $S_K(x)$, and the copies of the observations with indices in $S_K(x)$ form an untreated block. If the terminal node containing the closest bootstrap observation were mixed, it would contain this entire block by the claim above. It would then contain at least $s_p$ untreated observations and a treated observation with a distinct covariate, and would have an admissible split under the parent-size rule, contradicting terminality. Consequently the tree estimate at $x$ is zero on $\{Z_K\geq s_p\}$.

Since tree estimates lie in $[0,1]$ and $B_p=\infty$, we obtain
$$
\widetilde p_n(x)\leq P(Z_K<s_p)
\leq e^{s_pK/n}s_pK^{s_p-1}e^{-K},
$$
where the second inequality follows from
$$
P(Z_K<s_p)=\sum_{j=0}^{s_p-1}\binom nj\left(\frac Kn\right)^j\left(1-\frac Kn\right)^{n-j}
\leq\sum_{j=0}^{s_p-1}\frac{K^j}{j!}e^{-K(n-j)/n}
\leq e^{s_pK/n}s_pK^{s_p-1}e^{-K}
$$
for all sufficiently large $n$, where we used $\binom nj\leq n^j/j!$, $1-u\leq e^{-u}$, and $K\geq1$. Since $e^{s_pK/n}\leq2$, $K\leq2\log m$, and $e^{-K}\leq m^{-1}(\log m)^{-(s_p+3)}$ eventually,
$$
\widetilde p_n(x)\leq\frac{s_p2^{s_p}}{m(\log m)^4}\leq\frac1m
$$
for all sufficiently large $n$, completing Step 1.

{\bf Step 2.} Here, we show that the number $H_{n,m}$ of evaluation observations $i$ with $T_i^e=1$ and $T_j=0$ for every $j\in S_K(X_i^e)$ satisfies $H_{n,m}\to_P\infty$. Define
$$
I_i:=\mathbf 1\{T_i^e=1,\ T_j=0\text{ for every }j\in S_K(X_i^e)\},\qquad
H_{n,m}:=\sum_{i=1}^m I_i.
$$
Let $\mathcal X$ be the $\sigma$-field generated by all training and evaluation covariates. Conditional on $\mathcal X$, all treatment indicators are independent Bernoulli random variables with success probability $1/2$. Therefore $E[I_i\mid\mathcal X]=2^{-K-1}$ and
\begin{equation}\label{eq: dml bad count mean}
E[H_{n,m}]=m2^{-K-1}=:\nu_{n,m}.
\end{equation}
By the definition of $K$,
$$
2^{-K}\geq\frac12m^{-\lambda}(\log m)^{-\lambda(s_p+3)},
$$
and so
\begin{equation}\label{eq: weird convergence statement}
\nu_{n,m}\geq\frac14m^{1-\lambda}(\log m)^{-\lambda(s_p+3)}\to\infty\quad\text{and}\quad K/\nu_{n, m}\to0
\end{equation}
since $\lambda=\log2<1$.

Next, fix $i\neq j$ and let $\mathcal O_{ij}$ be the event that $S_K(X_i^e)\cap S_K(X_j^e)\neq\emptyset$. Conditional on $\mathcal X$, the joint probability of $I_i=I_j=1$ is $2^{-2K-2}$ when $\mathcal O_{i j}$ does not hold and is at most $2^{-K-2}$ when $\mathcal O_{i j}$ holds. It follows that
$$
\operatorname{Cov}(I_i,I_j)\leq 2^{-K-2}P(\mathcal O_{ij}).
$$
On $\mathcal O_{ij}$, fewer than $2K$ training covariates lie between $X_i^e$ and $X_j^e$. Also, the ranks of $X_i^e$ and $X_j^e$ among these two covariates and the $n$ training covariates form a uniformly distributed ordered pair of distinct elements of $\{1,\dots,n+2\}$. At most $4K(n+2)$ of the $(n+2)(n+1)$ such pairs have ranks differing by at most $2K$, so
$$
P(\mathcal O_{ij})\leq\frac{4K}{n+1}.
$$
Using $\Var(I_i)\leq E[I_i]$, we conclude that
\begin{equation}\label{eq: dml bad count concentration}
\frac{\Var(H_{n,m})}{\nu_{n,m}^2}
\leq\frac1{\nu_{n,m}}+\frac{4K2^K}{n+1}
\leq\frac1{\nu_{n,m}}+\frac{2C_mK}{\nu_{n,m}}\to0,
\end{equation}
where the second inequality uses $m\leq C_mn$ and \eqref{eq: dml bad count mean}, and the convergence follows from \eqref{eq: weird convergence statement}. Chebyshev's inequality now gives $H_{n,m}/\nu_{n,m}\to_P1$, and hence $H_{n,m}\to_P\infty$, completing Step 2.

{\bf Step 3.} Here, we complete the proof. Let $\mathcal N:=\{N_0N_1>0\}$, where $N_t:=\sum_{i=1}^n\mathbf 1\{T_i=t\}$, so that $P(\mathcal N^c)=2^{1-n}\to0$. On $\mathcal N$, we have $0<\widetilde p_n(x)<1$ for all $x\in[0,1]$. Indeed, since $B_p=\infty$, $\widetilde p_n(x)$ is the conditional expectation of a tree estimate given the training data. Bootstrap samples containing only treated observations give tree estimate one, and those containing only untreated observations give tree estimate zero. Both events have positive conditional probability on $\mathcal N$. In particular, $\widehat\theta_{n,m}^0$ is well defined on $\mathcal N$.

Let $\mathcal C$ be the $\sigma$-field generated by the training sample, the bootstrap samples and any tie-breaking randomization underlying all three forests, and $\{(X_i^e,T_i^e)\}_{i=1}^m$. Under \eqref{eq: dml gaussian}, conditional on $\mathcal C$, the evaluation outcomes $Y_1^e,\dots,Y_m^e$ remain independent standard normal random variables. On $\mathcal N$, by \eqref{eq: dml score} and \eqref{eq: dml estimator},
$$
\widehat\theta_{n,m}^0=\alpha_{n,m}+\frac1m\sum_{i=1}^m\left(\frac{T_i^e}{\widetilde p_n(X_i^e)}-\frac{1-T_i^e}{1-\widetilde p_n(X_i^e)}\right)Y_i^e
$$
for some $\mathcal C$-measurable random variable $\alpha_{n,m}$. Thus its conditional distribution is normal with variance
\begin{equation}\label{eq: dml exploding variance}
S_{n,m}^2:=\frac1{m^2}\sum_{i=1}^m\left(\frac{T_i^e}{\widetilde p_n(X_i^e)^2}+\frac{1-T_i^e}{(1-\widetilde p_n(X_i^e))^2}\right)\geq H_{n,m}
\end{equation}
for all $n\geq n_1$, where the inequality follows from Step 1, since every evaluation observation counted by $H_{n, m}$ satisfies $T_i^e=1$ and $\widetilde p_n(X_i^e)\leq1/m$.

A normal random variable with variance at least $h>0$ belongs to $[-M,M]$ with probability at most $2M/\sqrt{2\pi h}$, regardless of its mean. Since $H_{n,m}$ is $\mathcal C$-measurable, for every constant $M>0$ and all $n\geq n_1$,
$$
P\big(|\widehat\theta_{n,m}^0|\leq M\big)
\leq P(\mathcal N^c)+E\left[\min\left\{1,\frac{2M}{\sqrt{2\pi H_{n,m}}}\right\}\right]\to0
$$
by Step 2. This completes the proof.
\end{proof}

\begin{proof}[Proof of Theorem \ref{thm: dml inference}]
We first introduce some notation. Under \eqref{eq: dml gaussian}, we have $\theta_0=0$, $f_0=f_1=0$, and $F_X$ is the uniform distribution on $[0,1]$, so that all integrals in this proof are over $[0,1]$ with respect to Lebesgue measure. For $t\in\{0,1\}$, let $N_t:=\sum_{i=1}^n\mathbf 1\{T_i=t\}$, and let $\mathcal N:=\{N_0N_1>0\}$, so that $P(\mathcal N^c)=2^{1-n}$. Also, let $\mathcal F_n$ be the $\sigma$-field generated by $\{(X_i,T_i)\}_{i=1}^n$ and by the bootstrap resampling indices underlying $\widehat f_0$, $\widehat f_1$, and $\widetilde p_n$, write $\widehat p:=\widehat p_{n,\delta}$ and $z:=z_{1-\alpha/2}$, let $P_m$ denote averaging over the evaluation sample, i.e., $P_mg:=m^{-1}\sum_{j=1}^mg(Z_j^e)$ for any function $g$, and let $Z=(X,T,Y)$ be a random vector that has the same distribution as $Z_1^e$ and is independent of the training sample and of all bootstrap samples. Finally, since the event that some of the $X_i$ coincide has probability zero, we restrict attention throughout the proof to the event that the $X_i$ are all different.

We proceed in four steps. In the first step, we show that the trimmed propensity score estimator is bounded away from $1/2$ in an integrated sense with nonnegligible probability. In the second step, we decompose the estimated score into a part depending on the evaluation sample and a Gaussian part depending on the training sample. In the third step, we derive a conditional normal approximation and show that the empirical score variance only estimates the variance of the first part. In the fourth step, we complete the proof.

{\bf Step 1.} Here, we show that
\begin{equation}\label{eq: dml inference positive J}
P\big(J_n\geq k_\delta/2\mid\{(X_i,T_i)\}_{i=1}^n\big)\geq 2a_0^2,
\quad\text{where}\quad
J_n:=\int\{\widehat p(x)-1/2\}^2\,dx,
\end{equation}
$a_0:=1/2-e^{-1}$, and $k_\delta:=(1-2\delta)^2a_0^2$. To do so, observe that, as explained before \eqref{eq: dml outcome weights} in the proof of Theorem~\ref{thm: dml consistency}, each tree underlying $\widetilde p_n$ predicts at $x$ the treatment indicator of the observation whose covariate is closest to $x$ among the observations in its bootstrap sample. Let $\widetilde p_{n,\infty}(x)$ be the conditional expectation of a tree estimate at $x$ given $\{(X_i,T_i)\}_{i=1}^n$, so that $\widetilde p_{n,\infty}(x)=E[\widetilde p_n(x)\mid\{(X_i,T_i)\}_{i=1}^n]$. For all $x\in[0,1]$ except finitely many, there is a unique observation, say $i(x)$, whose covariate is closest to $x$ among $X_1,\dots,X_n$, and the tree estimate at $x$ is equal to $T_{i(x)}$ whenever this observation appears in the bootstrap sample, which happens with probability $1-(1-1/n)^n\geq1-e^{-1}$. Hence, $\widetilde p_{n,\infty}(x)\geq1-e^{-1}$ if $T_{i(x)}=1$ and $\widetilde p_{n,\infty}(x)\leq e^{-1}$ if $T_{i(x)}=0$, so that
$$
|\widetilde p_{n,\infty}(x)-1/2|\geq a_0\quad\text{for almost all }x\in[0,1].
$$
Also, for all $u\in[0,1]$,
\begin{equation}\label{eq: dml trimming inequality}
\big|\min\{1-\delta,\max\{\delta,u\}\}-1/2\big|\geq(1-2\delta)|u-1/2|.
\end{equation}
Therefore,
\begin{align*}
E\big[J_n\mid\{(X_i,T_i)\}_{i=1}^n\big]&\overset{(i)}{\geq}(1-2\delta)^2\int E\big[\{\widetilde p_n(x)-1/2\}^2\mid\{(X_i,T_i)\}_{i=1}^n\big]\,dx\\
&\overset{(ii)}{\geq}(1-2\delta)^2\int\{\widetilde p_{n,\infty}(x)-1/2\}^2\,dx\overset{(iii)}{\geq}k_\delta,
\end{align*}
where (i) follows from \eqref{eq: dml trimming inequality} and Fubini's theorem, (ii) from Jensen's inequality, and (iii) from the bound on $|\widetilde p_{n,\infty}(x)-1/2|$ derived above. Moreover, $0\leq J_n\leq L_\delta^2$, where $L_\delta:=1/2-\delta$, since $\widehat p(x)\in[\delta,1-\delta]$. Hence,
$$
k_\delta\leq E\big[J_n\mid\{(X_i,T_i)\}_{i=1}^n\big]\leq k_\delta/2+L_\delta^2P\big(J_n\geq k_\delta/2\mid\{(X_i,T_i)\}_{i=1}^n\big),
$$
and rearranging yields \eqref{eq: dml inference positive J} since $k_\delta/(2L_\delta^2)=2a_0^2$. This completes Step 1.

{\bf Step 2.} Here, we decompose the estimated score. On $\mathcal N$, by \eqref{eq: dml outcome weights}, for $t\in\{0,1\}$,
$$
\widehat f_t(x)=\bar Y_t+r_t(x),\quad\text{where}\quad \bar Y_t:=\frac1{N_t}\sum_{i\colon T_i=t}Y_i\quad\text{and}\quad r_t(x):=\sum_{i\colon T_i=t}w_{i,t}(x)(Y_i-\bar Y_t),
$$
and the weights $w_{i,t}(x)$ are $\mathcal F_n$-measurable, nonnegative, and sum to one. Let $\mathcal H_n$ be the $\sigma$-field generated by $\mathcal F_n$ and $\{Y_i-\bar Y_{T_i}\}_{i=1}^n$. Under \eqref{eq: dml gaussian}, conditional on $\mathcal F_n$, the training outcomes are i.i.d.\ standard normal. Since the sample mean of i.i.d.\ normal random variables is independent of the vector of deviations from it, it follows that on $\mathcal N$, conditional on $\mathcal H_n$, the random variables $\bar Y_0$ and $\bar Y_1$ are independent of each other and of the evaluation sample, and
\begin{equation}\label{eq: dml inference Gaussian means}
\bar Y_t\mid\mathcal H_n\sim N(0,1/N_t),\quad t\in\{0,1\}.
\end{equation}
Next, define
$$
a(Z):=\frac{T}{\widehat p(X)}-\frac{1-T}{1-\widehat p(X)},\quad b_1(Z):=1-\frac{T}{\widehat p(X)},\quad b_0(Z):=-1+\frac{1-T}{1-\widehat p(X)},
$$
and $\psi_n^r(Z):=a(Z)Y+b_1(Z)r_1(X)+b_0(Z)r_0(X)$. Note that $|a(Z)|$, $|b_0(Z)|$, and $|b_1(Z)|$ are bounded by $1/\delta$ since $\widehat p(X)\in[\delta,1-\delta]$ and $\delta<1/2$. By \eqref{eq: dml score},
\begin{equation}\label{eq: dml inference score decomposition}
\psi(Z;\widehat f_0,\widehat f_1,\widehat p)=\psi_n^r(Z)+b_1(Z)\bar Y_1+b_0(Z)\bar Y_0.
\end{equation}
Let $A_{t,n}:=E[b_t(Z)\mid\mathcal H_n]$ for $t\in\{0,1\}$. Since $P(T=1\mid X)=1/2$,
$$
A_{1,n}=\int\frac{\widehat p(x)-1/2}{\widehat p(x)}\,dx\quad\text{and}\quad A_{0,n}=\int\frac{\widehat p(x)-1/2}{1-\widehat p(x)}\,dx,
$$
and so
\begin{equation}\label{eq: dml inference coefficient gap}
A_{0,n}-A_{1,n}=2\int\frac{\{\widehat p(x)-1/2\}^2}{\widehat p(x)\{1-\widehat p(x)\}}\,dx\geq8J_n
\end{equation}
since $\widehat p(x)\{1-\widehat p(x)\}\leq1/4$. By \eqref{eq: dml inference Gaussian means}, on $\mathcal N$, conditional on $\mathcal H_n$, $\sqrt m(A_{1,n}\bar Y_1+A_{0,n}\bar Y_0)$ is normally distributed with mean zero and variance
\begin{equation}\label{eq: dml inference training variance}
W_n:=m\left(\frac{A_{1,n}^2}{N_1}+\frac{A_{0,n}^2}{N_0}\right)\overset{(i)}{\geq}\frac mn(A_{0,n}-A_{1,n})^2\overset{(ii)}{\geq}64\frac mnJ_n^2,
\end{equation}
where (i) follows from the Cauchy--Schwarz inequality and $N_0+N_1=n$, and (ii) from \eqref{eq: dml inference coefficient gap}. This completes Step 2.

{\bf Step 3.} Here, we derive a conditional normal approximation and show that the empirical score variance is consistent for the conditional variance of $\psi_n^r(Z)$. To do so, let
$$
\beta_n:=E[\psi_n^r(Z)\mid\mathcal H_n],\quad V_n:=\Var(\psi_n^r(Z)\mid\mathcal H_n),\quad\text{and}\quad K_\delta:=3\delta^{-2}.
$$
Throughout this step, we work on $\mathcal N$. Since $Y$ is standard normal and independent of $(X,T)$ and $\mathcal H_n$, and since $a(Z)^2=T/\widehat p(X)^2+(1-T)/(1-\widehat p(X))^2$,
\begin{equation}\label{eq: dml inference evaluation variance lower}
V_n\geq E\big[\Var(\psi_n^r(Z)\mid\mathcal H_n,X,T)\mid\mathcal H_n\big]=E[a(Z)^2\mid\mathcal H_n]=\frac12\int\left\{\frac1{\widehat p(x)^2}+\frac1{(1-\widehat p(x))^2}\right\}dx\geq4.
\end{equation}
Moreover, conditional on $\mathcal F_n$ and $(X,T)$, the random variables $Y$, $r_1(X)$, and $r_0(X)$ are independent and normally distributed with mean zero, where the variance of $r_t(X)$ is $\sum_{i\colon T_i=t}(w_{i,t}(X)-1/N_t)^2=\sum_{i\colon T_i=t}w_{i,t}(X)^2-1/N_t\leq1$. Hence, conditional on $\mathcal F_n$ and $(X,T)$, $\psi_n^r(Z)$ is normally distributed with mean zero and variance at most $K_\delta$, so that
\begin{equation}\label{eq: dml inference moment bounds}
E[V_n\mid\mathcal F_n]\leq E[\psi_n^r(Z)^2\mid\mathcal F_n]\leq K_\delta
\quad\text{and}\quad
E[\psi_n^r(Z)^4\mid\mathcal F_n]\leq3K_\delta^2.
\end{equation}

Now, let
$$
U_n:=\sqrt m\,P_m\psi_n^r+\sqrt m(A_{1,n}\bar Y_1+A_{0,n}\bar Y_0)
$$
and
$$
\mathcal K_n:=\sup_{u\in\mathbb R}\left|P(U_n\leq u\mid\mathcal H_n)-\Phi\left(\frac{u-\sqrt m\beta_n}{\sqrt{V_n+W_n}}\right)\right|.
$$
We show that $E[\mathcal K_n\mathbf 1_{\mathcal N}]\to0$, where $\mathbf 1_{\mathcal N}:=\mathbf 1\{\mathcal N\}$. Conditional on $\mathcal H_n$, the random variables $\psi_n^r(Z_1^e),\dots,\psi_n^r(Z_m^e)$ are i.i.d.\ with mean $\beta_n$, variance $V_n$, and third absolute central moment $\rho_n:=E[|\psi_n^r(Z)-\beta_n|^3\mid\mathcal H_n]$. Hence, by the Berry--Esseen theorem,
$$
\sup_{u\in\mathbb R}\left|P\big(\sqrt m(P_m\psi_n^r-\beta_n)\leq u\mid\mathcal H_n\big)-\Phi\big(u/\sqrt{V_n}\big)\right|\leq\frac{C_{BE}\rho_n}{V_n^{3/2}\sqrt m}\leq\frac{C_{BE}\rho_n}{8\sqrt m},
$$
where $C_{BE}$ is a universal constant and the second inequality follows from \eqref{eq: dml inference evaluation variance lower}. Conditional on $\mathcal H_n$, the second term in $U_n$ is independent of the first, is normally distributed with mean zero and variance $W_n$, and convolution with a distribution does not increase the Kolmogorov distance between two distributions. Since the convolution of $N(0,V_n)$ and $N(0,W_n)$ is $N(0,V_n+W_n)$, it follows that $\mathcal K_n\leq C_{BE}\rho_n/(8\sqrt m)$. Moreover,
$$
E[\rho_n\mathbf 1_{\mathcal N}]\overset{(i)}{\leq}E\big[(E[(\psi_n^r(Z)-\beta_n)^4\mid\mathcal H_n])^{3/4}\mathbf 1_{\mathcal N}\big]\overset{(ii)}{\leq}\big(16E[\psi_n^r(Z)^4\mathbf 1_{\mathcal N}]\big)^{3/4}\overset{(iii)}{\leq}(48K_\delta^2)^{3/4},
$$
where (i) follows from Jensen's inequality, (ii) from the inequality $(a+b)^4\leq8(a^4+b^4)$ for all $a,b\in\mathbb R$, the bound $\beta_n^4\leq E[\psi_n^r(Z)^4\mid\mathcal H_n]$, and Jensen's inequality, and (iii) from \eqref{eq: dml inference moment bounds}. Therefore,
\begin{equation}\label{eq: dml inference conditional normal approximation}
E[\mathcal K_n\mathbf 1_{\mathcal N}]\leq\frac{C_{BE}(48K_\delta^2)^{3/4}}{8\sqrt m}\to0.
\end{equation}

Next, by \eqref{eq: dml estimator} and \eqref{eq: dml inference score decomposition},
\begin{equation}\label{eq: dml inference score remainder}
\sqrt m\,\widehat\theta_{n,m}^{\delta}-U_n=\sum_{t=0}^1\bar Y_t\sqrt m(P_mb_t-A_{t,n})=O_P(n^{-1/2}),
\end{equation}
where the second equality follows since $\sqrt n\bar Y_t=O_P(1)$ by \eqref{eq: dml inference Gaussian means} and $N_t/n\to_P1/2$, and since $E[m(P_mb_t-A_{t,n})^2\mid\mathcal H_n]\leq E[b_t(Z)^2\mid\mathcal H_n]\leq\delta^{-2}$.

Finally, we show that
\begin{equation}\label{eq: dml inference variance consistency}
\widehat V_{n,m}^{\delta}=V_n+o_P(1).
\end{equation}
To do so, denote $\widehat\psi_j:=\psi(Z_j^e;\widehat f_0,\widehat f_1,\widehat p)$, $\psi_j^r:=\psi_n^r(Z_j^e)$, and $d_j:=\widehat\psi_j-\psi_j^r=b_1(Z_j^e)\bar Y_1+b_0(Z_j^e)\bar Y_0$, and, for any $g_1,\dots,g_m$ and $g_1',\dots,g_m'$, let $\widehat{\operatorname{Cov}}(g,g'):=m^{-1}\sum_{j=1}^m(g_j-\bar g)(g_j'-\bar g')$ with $\bar g:=m^{-1}\sum_{j=1}^mg_j$, and $\widehat{\Var}(g):=\widehat{\operatorname{Cov}}(g,g)$. By the conditional Chebyshev inequality and \eqref{eq: dml inference moment bounds},
$$
P_m(\psi_n^r)^2-E[\psi_n^r(Z)^2\mid\mathcal H_n]=o_P(1)\quad\text{and}\quad P_m\psi_n^r-\beta_n=o_P(1),
$$
since the conditional variances given $\mathcal H_n$ of the left-hand sides are bounded by $E[\psi_n^r(Z)^4\mid\mathcal H_n]/m$ and $V_n/m$, respectively, whose expectations on $\mathcal N$ are $O(1/m)$. Since $|\beta_n|\leq(E[\psi_n^r(Z)^2\mid\mathcal H_n])^{1/2}=O_P(1)$ by \eqref{eq: dml inference moment bounds}, it follows that $\widehat\Var(\psi^r)=P_m(\psi_n^r)^2-(P_m\psi_n^r)^2=V_n+o_P(1)$. Also, $\widehat\Var(d)\leq m^{-1}\sum_{j=1}^md_j^2\leq2\delta^{-2}(\bar Y_0^2+\bar Y_1^2)=O_P(1/n)$. Since $\widehat V_{n,m}^{\delta}=\widehat\Var(\psi^r)+2\widehat{\operatorname{Cov}}(\psi^r,d)+\widehat\Var(d)$ and $|\widehat{\operatorname{Cov}}(\psi^r,d)|\leq(\widehat\Var(\psi^r)\widehat\Var(d))^{1/2}$ by the Cauchy--Schwarz inequality, \eqref{eq: dml inference variance consistency} follows. This completes Step 3.

{\bf Step 4.} Here, we complete the proof. To do so, we first show that for any constant $M>0$,
\begin{equation}\label{eq: dml inference coverage bound}
P\Big(\sqrt m|\widehat\theta_{n,m}^{\delta}|\leq M\sqrt{\widehat V_{n,m}^{\delta}}\Big)\leq E\left[\left\{2\Phi\left(M\sqrt{\frac{V_n}{V_n+W_n}}\right)-1\right\}\mathbf 1_{\mathcal N}\right]+o(1).
\end{equation}
Fix $h\in(0,1]$. On $\mathcal N$, $V_n\geq4$ by \eqref{eq: dml inference evaluation variance lower}, so that $|\sqrt{\widehat V_{n,m}^{\delta}}-\sqrt{V_n}|\leq|\widehat V_{n,m}^{\delta}-V_n|/2$. Hence, if $\sqrt m|\widehat\theta_{n,m}^{\delta}|\leq M\sqrt{\widehat V_{n,m}^{\delta}}$, $|\sqrt m\widehat\theta_{n,m}^{\delta}-U_n|\leq h$, and $M|\widehat V_{n,m}^{\delta}-V_n|\leq2h$, then $|U_n|\leq M\sqrt{V_n}+2h\leq(M+h)\sqrt{V_n}$. Therefore, by \eqref{eq: dml inference score remainder}, \eqref{eq: dml inference variance consistency}, and $P(\mathcal N^c)\to0$,
$$
P\Big(\sqrt m|\widehat\theta_{n,m}^{\delta}|\leq M\sqrt{\widehat V_{n,m}^{\delta}}\Big)\leq E\big[P\big(|U_n|\leq(M+h)\sqrt{V_n}\mid\mathcal H_n\big)\mathbf 1_{\mathcal N}\big]+o(1).
$$
Here, by the definition of $\mathcal K_n$ and since, for any $c,\sigma>0$, the function $\mu\mapsto\Phi((c-\mu)/\sigma)-\Phi((-c-\mu)/\sigma)$ is maximized at $\mu=0$,
\begin{align*}
P\big(|U_n|\leq(M+h)\sqrt{V_n}\mid\mathcal H_n\big)&\leq2\Phi\left((M+h)\sqrt{\frac{V_n}{V_n+W_n}}\right)-1+2\mathcal K_n\\
&\leq2\Phi\left(M\sqrt{\frac{V_n}{V_n+W_n}}\right)-1+\frac{2h}{\sqrt{2\pi}}+2\mathcal K_n,
\end{align*}
where the second inequality follows since $\Phi$ has derivative bounded by $1/\sqrt{2\pi}$ and $V_n/(V_n+W_n)\leq1$. Combining these bounds with \eqref{eq: dml inference conditional normal approximation} and noting that $h\in(0,1]$ is arbitrary yields \eqref{eq: dml inference coverage bound}.

Next, let $\mathcal E_n:=\{J_n\geq k_\delta/2,\ V_n\leq2K_\delta\}\cap\mathcal N$. Since $J_n$ and $\mathcal N$ are $\mathcal F_n$-measurable, \eqref{eq: dml inference moment bounds} and the conditional Markov inequality give $P(V_n\leq2K_\delta\mid\mathcal F_n)\geq1/2$ on $\mathcal N$, so that
$$
P(\mathcal E_n)\geq\frac12P\big(\{J_n\geq k_\delta/2\}\cap\mathcal N\big)\geq\frac12\big(2a_0^2-P(\mathcal N^c)\big)=a_0^2-2^{-n}
$$
by \eqref{eq: dml inference positive J}. Also, on $\mathcal E_n$, by \eqref{eq: dml inference training variance},
$$
\frac{W_n}{V_n}\geq\frac{64(m/n)(k_\delta/2)^2}{2K_\delta}=\frac{8(m/n)k_\delta^2}{K_\delta}.
$$
Since $2\Phi(z\sqrt{v/(v+w)})-1=2\Phi(z/\sqrt{1+w/v})-1$ is at most $2\Phi(z)-1=1-\alpha$ and is decreasing in $w/v$, applying \eqref{eq: dml inference coverage bound} with $M=z$ yields
$$
P\big(\theta_0\in C_{n,m}^\delta(1-\alpha)\big)\leq1-\alpha-2P(\mathcal E_n)\left\{\Phi(z)-\Phi\left(\frac{z}{\sqrt{1+8(m/n)k_\delta^2/K_\delta}}\right)\right\}+o(1).
$$
Since $m/n\to\rho$ and $\liminf_{n\to\infty}P(\mathcal E_n)\geq a_0^2$, it follows that \eqref{eq: dml coverage} holds with
$$
c:=2a_0^2\left\{\Phi(z)-\Phi\left(\frac{z}{\sqrt{1+8\rho k_\delta^2/K_\delta}}\right)\right\}>0,
$$
which depends only on $\alpha$, $\delta$, and $\rho$, and in particular not on $n$, $m$, $B_0$, $B_1$, and $B_p$. This completes Step 4 and the proof of the theorem.
\end{proof}

\begin{proof}[Proof of Theorem~\ref{thm: dml evaluation large}]
To prove the asserted claims, we use the notation introduced in the proof of Theorem~\ref{thm: dml inference}. We proceed in three steps. In the first step, we show that $J_n$ is bounded away from zero with probability approaching one. In the second step, we show that $\widehat\theta_{n,m}^{\delta}=O_P(n^{-1/2})$. In the third step, we show that the absolute value of the Wald statistic diverges and complete the proof.

{\bf Step 1.} Here, we show that
\begin{equation}\label{eq: dml large J bound}
P(J_n\geq j_\delta)\to1,\quad\text{where}\quad j_\delta:=(1-2\delta)^2(1-e^{-1})^2/32.
\end{equation}
To do so, observe that, as in Step 1 of the proof of Theorem~\ref{thm: dml inference}, each tree underlying $\widetilde p_n$ predicts at $x$ the treatment indicator of the observation whose covariate is closest to $x$ among the observations in its bootstrap sample. Hence,
$$
\widetilde p_n(x)=\sum_{i=1}^nw_i(x)T_i,\quad x\in[0,1],
$$
where $w_i(x)$ is the fraction of the $B_p$ trees in which observation $i$ is the observation whose covariate is closest to $x$ among the observations in the bootstrap sample (or the conditional probability of this event given $\{X_j\}_{j=1}^n$ if $B_p=\infty$). Let $\mathcal G_n$ be the $\sigma$-field generated by $\{X_i\}_{i=1}^n$ and the bootstrap resampling indices underlying $\widetilde p_n$. The weights $w_i(x)$ are $\mathcal G_n$-measurable and satisfy $w_i(x)\geq0$ and $\sum_{i=1}^nw_i(x)=1$. Denote
$$
\xi_i:=T_i-\frac12,\quad \alpha_i:=\int w_i(x)\,dx,\quad H_{ij}:=\int w_i(x)w_j(x)\,dx,\quad Q_n:=\int\{\widetilde p_n(x)-1/2\}^2\,dx,
$$
so that $Q_n=\sum_{i,j=1}^nH_{ij}\xi_i\xi_j$. Under \eqref{eq: dml gaussian}, conditional on $\mathcal G_n$, the $\xi_i$ are i.i.d.\ and take the values $-1/2$ and $1/2$ with probability $1/2$ each. Since $\xi_i^2=1/4$ and the products $\xi_i\xi_j$ with $i<j$ are pairwise uncorrelated with variance $1/16$ conditional on $\mathcal G_n$,
$$
E[Q_n\mid\mathcal G_n]=\frac14\sum_{i=1}^nH_{ii}\quad\text{and}\quad\Var(Q_n\mid\mathcal G_n)=\frac14\sum_{i<j}H_{ij}^2\leq\frac18\sum_{i,j=1}^nH_{ij}^2\leq\frac18\sum_{i=1}^n\alpha_i^2,
$$
where the last inequality follows from
$$
\sum_{i,j=1}^nH_{ij}^2=\int\!\!\int\Big(\sum_{i=1}^nw_i(x)w_i(y)\Big)^2dx\,dy\leq\int\!\!\int\sum_{i=1}^nw_i(x)w_i(y)\,dx\,dy=\sum_{i=1}^n\alpha_i^2
$$
and $0\leq\sum_{i=1}^nw_i(x)w_i(y)\leq1$. Here, by the argument in Step 1 of the proof of Theorem~\ref{thm: dml consistency}, applied with the full training sample in place of the observations with $T_i=t$ and with $F_X$, the uniform distribution on $[0,1]$, in place of $F_t$ (so that $c_p$ can be replaced by one in \eqref{eq: dml measure comparison}), \eqref{eq: dml one tree reduction}, \eqref{eq: dml spacing bound}, and \eqref{eq: dml occupancy bound} yield $E[\sum_{i=1}^n\alpha_i^2]\leq40/n$. Therefore, by the conditional Chebyshev inequality,
\begin{equation}\label{eq: dml large quadratic concentration}
Q_n-\frac14\sum_{i=1}^nH_{ii}\to_P0.
\end{equation}

Next, we bound $\sum_{i=1}^nH_{ii}$ from below. For $i=1,\dots,n$, let $C_i$ be the set of points $x\in[0,1]$ such that $X_i$ is closest to $x$ among $X_1,\dots,X_n$, and let $v_i$ be its length, so that $\sum_{i=1}^nv_i=1$ and, by \eqref{eq: dml spacing bound} with $K=n$ and $c_p$ replaced by one, $E[\sum_{i=1}^nv_i^2]\leq8/(n+2)$. If $B_p<\infty$, let $I_{ib}$ indicate whether observation $i$ appears in the $b$-th bootstrap sample underlying $\widetilde p_n$ and set $h_i:=B_p^{-1}\sum_{b=1}^{B_p}I_{ib}$. If $B_p=\infty$, set $h_i:=a_n:=1-(1-1/n)^n$. In both cases, $w_i(x)\geq h_i$ for all $x$ in the interior of $C_i$, since a tree whose bootstrap sample contains observation $i$ predicts $T_i$ at such $x$. Hence, denoting $S_n:=\sum_{i=1}^nv_ih_i$,
\begin{equation}\label{eq: dml large trace bound}
\sum_{i=1}^nH_{ii}\geq\sum_{i=1}^nv_ih_i^2\geq S_n^2
\end{equation}
by Jensen's inequality and $\sum_{i=1}^nv_i=1$. If $B_p=\infty$, then $S_n=a_n\geq1-e^{-1}$. If $B_p<\infty$, then $E[I_{ib}\mid\{X_j\}_{j=1}^n]=a_n$ and, for $i\neq j$, $\operatorname{Cov}(I_{ib},I_{jb}\mid\{X_k\}_{k=1}^n)=(1-2/n)^n-(1-1/n)^{2n}\leq0$, so that, since the bootstrap samples are independent,
$$
E[S_n\mid\{X_j\}_{j=1}^n]=a_n\quad\text{and}\quad\Var(S_n\mid\{X_j\}_{j=1}^n)\leq B_p^{-1}\sum_{i=1}^nv_i^2\leq\sum_{i=1}^nv_i^2.
$$
In both cases, it follows from the conditional Chebyshev inequality and $a_n\geq1-e^{-1}$ that $P(S_n\geq(1-e^{-1})/2)\to1$. Combining this result with \eqref{eq: dml large quadratic concentration} and \eqref{eq: dml large trace bound} gives $P(Q_n\geq(1-e^{-1})^2/32)\to1$. Since $J_n\geq(1-2\delta)^2Q_n$ by \eqref{eq: dml trimming inequality}, \eqref{eq: dml large J bound} follows. This completes Step 1.

{\bf Step 2.} Here, we show that $\widehat\theta_{n,m}^{\delta}-\theta_0=O_P(n^{-1/2})$. Under \eqref{eq: dml gaussian}, conditions \ref{as: dml density}--\ref{as: dml moments} hold. Hence, by Theorem~\ref{thm: dml consistency},
$$
E\big[(\widehat\theta_{n,m}^{\delta}-\theta_0)^2\big]\leq C\left(\frac1n+\frac1m\right)\leq\frac{2C}{n}
$$
for all sufficiently large $n$, since $m/n\to\infty$. The claim follows from Markov's inequality. This completes Step 2.

{\bf Step 3.} Here, we complete the proof. Steps 2 and 3 of the proof of Theorem~\ref{thm: dml inference}, as well as \eqref{eq: dml inference coverage bound} in Step 4 of that proof, do not use the condition $m/n\to\rho$, and so they remain valid here. In particular, by \eqref{eq: dml inference training variance} and \eqref{eq: dml large J bound}, $W_n\geq64(m/n)J_n^2\to_P\infty$ since $m/n\to\infty$, and $V_n=O_P(1)$ by \eqref{eq: dml inference moment bounds}, so that $V_n/(V_n+W_n)\to_P0$. Therefore, by \eqref{eq: dml inference coverage bound}, for any constant $M>0$,
$$
P\left(\left|\frac{\sqrt m(\widehat\theta_{n,m}^{\delta}-\theta_0)}{\sqrt{\widehat V_{n,m}^{\delta}}}\right|\leq M\right)\leq E\left[\left\{2\Phi\left(M\sqrt{\frac{V_n}{V_n+W_n}}\right)-1\right\}\mathbf 1_{\mathcal N}\right]+o(1)\to0,
$$
where we used $\theta_0=0$, and the convergence follows from the bounded convergence theorem since the expression in curly brackets takes values in $[0,1]$ and converges to zero in probability. This yields the asserted divergence of the absolute value of the Wald statistic. In addition, $\theta_0\in C_{n,m}^\delta(1-\alpha)$ if and only if the absolute value of the Wald statistic is at most $z_{1-\alpha/2}$, and so $P(\theta_0\in C_{n,m}^\delta(1-\alpha))\to0$. This completes Step 3 and the proof of the theorem.
\end{proof}

\begin{proof}[Proof of Theorem \ref{thm: dml small evaluation sample}]
We first introduce some notation. Let $N_t$, $\mathcal F_n$, $\mathcal A_n$, $Z=(X,T,Y)$, $\mathcal N$, $\mathbf 1_{\mathcal N}$, and $\mu_n$ be defined as in the proof of Theorem~\ref{thm: dml consistency}. On $\mathcal N$, denote
$$
S_n(Z):=\psi(Z;\widehat f_0,\widehat f_1,\widehat p_{n,\delta}),\quad V_n:=\Var(S_n(Z)\mid\mathcal A_n),\quad\text{and}\quad U_{n,j}:=S_n(Z_j^e)-\mu_n,\ j=1,\dots,m,
$$
so that, conditional on $\mathcal A_n$, the $U_{n,j}$ are i.i.d.\ with mean zero and variance $V_n$. On $\mathcal N^c$, set $V_n:=1$ and $U_{n,j}:=0$. Recall that $P(\mathcal N^c)\leq 2(1-c_p)^n\to0$, as shown in Step 5 of the proof of Theorem~\ref{thm: dml consistency}. Also, let $\sigma_t^2(x):=\Var(Y\mid T=t,X=x)$ for $t\in\{0,1\}$ and $x\in[0,1]$, and let $v_*:=E[\Var(Y\mid X,T)]$, which is positive by \ref{as: dml positive variance}.

We proceed in four steps. In the first step, we bound $V_n$ from below and derive moment bounds for the scores. In the second step, we establish a conditional central limit theorem. In the third step, we show that the empirical score variance is consistent for $V_n$. In the fourth step, we complete the proof.

{\bf Step 1.} Here, we show that on $\mathcal N$,
\begin{equation}\label{eq: dml small ratio variance lower}
V_n\geq v_*
\end{equation}
and that
\begin{equation}\label{eq: dml small ratio score moments}
E\big[E[|U_{n,1}|^{2+\eta}\mid\mathcal A_n]\mathbf 1_{\mathcal N}\big]\leq C_U
\end{equation}
for some constant $C_U>0$ depending only on $\delta$, $\eta$, and $C_{2+\eta}$. To do so, observe that on $\mathcal N$, by \eqref{eq: dml score},
$$
S_n(Z)=a(Z)Y+b_1(Z)\widehat f_1(X)+b_0(Z)\widehat f_0(X),
$$
where $a(Z):=T/\widehat p_{n,\delta}(X)-(1-T)/(1-\widehat p_{n,\delta}(X))$, $b_1(Z):=1-T/\widehat p_{n,\delta}(X)$, and $b_0(Z):=-1+(1-T)/(1-\widehat p_{n,\delta}(X))$ are bounded in absolute value by $1/\delta$. Since $Z$ is independent of $\mathcal A_n$, conditional on $\mathcal A_n$ and $(X,T)$, the only random component of $S_n(Z)$ is $a(Z)Y$, whose conditional variance is $a(Z)^2\sigma_T^2(X)$. Therefore,
\begin{align*}
V_n&\overset{(i)}{\geq}E\big[a(Z)^2\sigma_T^2(X)\mid\mathcal A_n\big]\overset{(ii)}{=}\int\left\{\frac{p(x)\sigma_1^2(x)}{\widehat p_{n,\delta}(x)^2}+\frac{(1-p(x))\sigma_0^2(x)}{(1-\widehat p_{n,\delta}(x))^2}\right\}dF_X(x)\\
&\overset{(iii)}{\geq}\int\big\{p(x)\sigma_1^2(x)+(1-p(x))\sigma_0^2(x)\big\}\,dF_X(x)\overset{(iv)}{=}v_*,
\end{align*}
where (i) follows from the law of total variance, (ii) from $a(Z)^2=T/\widehat p_{n,\delta}(X)^2+(1-T)/(1-\widehat p_{n,\delta}(X))^2$, (iii) from $\widehat p_{n,\delta}(x)\leq1$ and $1-\widehat p_{n,\delta}(x)\leq1$, and (iv) from the definition of $v_*$. This gives \eqref{eq: dml small ratio variance lower}. Next, by \eqref{eq: dml outcome weights} and Jensen's inequality, for $t\in\{0,1\}$ and $x\in[0,1]$, on $\mathcal N$,
$$
E\big[|\widehat f_t(x)|^{2+\eta}\mid\mathcal F_n\big]\leq\sum_{i\colon T_i=t}w_{i,t}(x)E\big[|Y_i|^{2+\eta}\mid X_i,T_i\big]\leq C_{2+\eta}
$$
by \ref{as: dml higher moments}. Since $X$ is independent of $\mathcal A_n$, it follows that $E[|\widehat f_t(X)|^{2+\eta}\mathbf 1_{\mathcal N}]\leq C_{2+\eta}$. Also, $E[|Y|^{2+\eta}]\leq C_{2+\eta}$ by \ref{as: dml higher moments}. Hence, using $|U_{n,1}|^{2+\eta}\leq 2^{1+\eta}(|S_n(Z_1^e)|^{2+\eta}+|\mu_n|^{2+\eta})$, $|\mu_n|^{2+\eta}\leq E[|S_n(Z)|^{2+\eta}\mid\mathcal A_n]$, and $|S_n(Z)|^{2+\eta}\leq3^{1+\eta}\delta^{-2-\eta}(|Y|^{2+\eta}+|\widehat f_1(X)|^{2+\eta}+|\widehat f_0(X)|^{2+\eta})$, we obtain \eqref{eq: dml small ratio score moments} with $C_U:=2^{2+\eta}3^{2+\eta}\delta^{-2-\eta}C_{2+\eta}$. In particular, by \eqref{eq: dml small ratio score moments} and Jensen's inequality, $E[V_n\mathbf 1_{\mathcal N}]\leq C_U^{2/(2+\eta)}$, so that $V_n=O_P(1)$. This completes Step 1.

{\bf Step 2.} Here, we show that
\begin{equation}\label{eq: dml small ratio conditional clt}
\mathcal K_n:=\sup_{u\in\mathbb R}\left|P\left(\frac{1}{\sqrt{mV_n}}\sum_{j=1}^mU_{n,j}\leq u\,\middle|\,\mathcal A_n\right)-\Phi(u)\right|\mathbf 1_{\mathcal N}\to_P0.
\end{equation}
To do so, for $\epsilon>0$, let
$$
\mathcal L_n(\epsilon):=\frac{1}{V_n}E\big[U_{n,1}^2\mathbf 1\{|U_{n,1}|>\epsilon\sqrt{mV_n}\}\mid\mathcal A_n\big]\mathbf 1_{\mathcal N}
$$
denote the conditional Lindeberg expression. Then
$$
\mathcal L_n(\epsilon)\leq\frac{E[|U_{n,1}|^{2+\eta}\mid\mathcal A_n]\mathbf 1_{\mathcal N}}{\epsilon^\eta m^{\eta/2}V_n^{1+\eta/2}}\leq\frac{E[|U_{n,1}|^{2+\eta}\mid\mathcal A_n]\mathbf 1_{\mathcal N}}{\epsilon^\eta m^{\eta/2}v_*^{1+\eta/2}}\to_P0
$$
by \eqref{eq: dml small ratio variance lower}, \eqref{eq: dml small ratio score moments}, Markov's inequality, and $m\to\infty$. Now, take any subsequence of $n$. Since $\mathcal L_n(\epsilon)$ is nonincreasing in $\epsilon$, a diagonal argument yields a further subsequence along which $\mathcal L_n(\epsilon)\to0$ for all $\epsilon>0$ almost surely. Along this further subsequence, for almost every realization of the training sample and the bootstrap samples, either $\mathcal N$ fails eventually, in which case $\mathcal K_n=0$ eventually, or the Lindeberg--Feller theorem, applied to the triangular array $\{U_{n,j}/\sqrt{mV_n}\}_{j=1}^m$ under its conditional distribution given $\mathcal A_n$, gives $P((mV_n)^{-1/2}\sum_{j=1}^mU_{n,j}\leq u\mid\mathcal A_n)\to\Phi(u)$ for all $u\in\mathbb R$, which holds uniformly in $u$ by P\'olya's theorem since $\Phi$ is continuous. Hence, $\mathcal K_n\to0$ almost surely along the further subsequence. Since the subsequence was arbitrary, \eqref{eq: dml small ratio conditional clt} follows. This completes Step 2.

{\bf Step 3.} Here, we show that
\begin{equation}\label{eq: dml small ratio variance consistency}
\widehat V_{n,m}^{\delta}-V_n\to_P0\quad\text{and}\quad\widehat V_{n,m}^{\delta}/V_n\to_P1.
\end{equation}
To do so, let $r:=\min\{1+\eta/2,2\}\in(1,2]$. On $\mathcal N$, conditional on $\mathcal A_n$, the random variables $U_{n,j}^2-V_n$, $j=1,\dots,m$, are i.i.d.\ with mean zero, so that the von Bahr--Esseen inequality gives
\begin{align*}
E\left[\left|\frac1m\sum_{j=1}^m(U_{n,j}^2-V_n)\right|^r\middle|\,\mathcal A_n\right]
&\overset{(i)}{\leq}2m^{1-r}E\big[|U_{n,1}^2-V_n|^r\mid\mathcal A_n\big]
\overset{(ii)}{\leq}2^{r+1}m^{1-r}E\big[|U_{n,1}|^{2r}\mid\mathcal A_n\big]\\
&\overset{(iii)}{\leq}2^{r+1}m^{1-r}\big(1+E[|U_{n,1}|^{2+\eta}\mid\mathcal A_n]\big),
\end{align*}
where (i) follows from the von Bahr--Esseen inequality, (ii) from the inequality $|a-b|^r\leq2^{r-1}(|a|^r+|b|^r)$ for all $a,b\in\mathbb R$ and $V_n^r\leq E[|U_{n,1}|^{2r}\mid\mathcal A_n]$, and (iii) from $2r\leq2+\eta$ and the inequality $u^{2r}\leq1+u^{2+\eta}$ for all $u\geq0$. By \eqref{eq: dml small ratio score moments} and $r>1$, the expectation of the right-hand side times $\mathbf 1_{\mathcal N}$ converges to zero, and so $m^{-1}\sum_{j=1}^mU_{n,j}^2-V_n\to_P0$ by Markov's inequality and $P(\mathcal N^c)\to0$. Moreover, on $\mathcal N$, $E[(m^{-1}\sum_{j=1}^mU_{n,j})^2\mid\mathcal A_n]=V_n/m$, so that $m^{-1}\sum_{j=1}^mU_{n,j}\to_P0$ since $V_n=O_P(1)$ by Step 1. Since, on $\mathcal N$,
$$
\widehat V_{n,m}^{\delta}=\frac1m\sum_{j=1}^mU_{n,j}^2-\left(\frac1m\sum_{j=1}^mU_{n,j}\right)^2,
$$
the first claim in \eqref{eq: dml small ratio variance consistency} follows, and the second follows from the first and \eqref{eq: dml small ratio variance lower}. This completes Step 3.

{\bf Step 4.} Here, we complete the proof. By Step 3 of the proof of Theorem~\ref{thm: dml consistency}, which applies under \ref{as: dml density}--\ref{as: dml moments} with $s_0=s_1=2$ and any fixed propensity node-size parameter $s_p$, we have $E[(\mu_n-\theta_0)^2\mathbf 1_{\mathcal N}]\leq C_3/n$. Hence, by \eqref{eq: dml small ratio variance lower}, Markov's inequality, and $m/n\to0$,
$$
\frac{\sqrt m(\mu_n-\theta_0)}{\sqrt{V_n}}\mathbf 1_{\mathcal N}\to_P0.
$$
Also, by \eqref{eq: dml small ratio conditional clt} and the bounded convergence theorem, for all $u\in\mathbb R$,
$$
\left|P\left(\frac{1}{\sqrt{mV_n}}\sum_{j=1}^mU_{n,j}\leq u\right)-\Phi(u)\right|\leq E[\mathcal K_n]+P(\mathcal N^c)\to0.
$$
Since, on $\mathcal N$,
$$
\frac{\sqrt m(\widehat\theta_{n,m}^{\delta}-\theta_0)}{\sqrt{\widehat V_{n,m}^{\delta}}}=\left(\frac{V_n}{\widehat V_{n,m}^{\delta}}\right)^{1/2}\left(\frac{1}{\sqrt{mV_n}}\sum_{j=1}^mU_{n,j}+\frac{\sqrt m(\mu_n-\theta_0)}{\sqrt{V_n}}\right),
$$
\eqref{eq: dml small ratio variance consistency}, $P(\mathcal N^c)\to0$, and Slutsky's lemma yield the asserted convergence in distribution. Finally, $\theta_0\in C_{n,m}^\delta(1-\alpha)$ if and only if the absolute value of the left-hand side of the last display is at most $z_{1-\alpha/2}$, and so, since the standard normal distribution is continuous, $P(\theta_0\in C_{n,m}^\delta(1-\alpha))\to2\Phi(z_{1-\alpha/2})-1=1-\alpha$. This completes Step 4 and the proof of the theorem.
\end{proof}

\section{Bias of the Regression Random Forest Estimator}

\subsection{Example With Asymptotic Bias}
In this section, we provide a data-generating process in which the regression random forest estimator has an asymptotic bias.

Let $x_0:=1/2$, $p:=1/1000$, and $M:=100$. Suppose that
$X\sim\Uniform[0,1]$ and $Y=V-p$, where
\begin{equation}\label{eq:dgp}
 V\mid X=x\ \sim\
 \begin{cases}
 \operatorname{Bernoulli}(p),&x<x_0,\\
 M\operatorname{Bernoulli}(p/M),&x\geq x_0.
 \end{cases}
\end{equation}
Let $f(x):=E[Y\mid X=x]=0$ for all $x\in[0,1]$. Then,
\begin{align*}
 E[|Y|\mid X=x]
 &=\begin{cases}2p(1-p),&x<x_0,\\2p(1-p/M),&x\geq x_0,\end{cases}\\
 E[Y^2\mid X=x]
 &=\begin{cases}p(1-p),&x<x_0,\\p(M-p),&x\geq x_0.\end{cases}
\end{align*}
Thus, in this data-generating process, the regression function is continuous, the density of $X$ is bounded below in a neighborhood of $x_0$, the conditional noise is nondegenerate, and the outcomes are uniformly
bounded. Therefore, all assumptions of Theorem~\ref{thm: main 2} are satisfied.

\begin{lemma}\label{lem:bias}
Let $\widehat f^{\mathrm{RF}}_{n,B}(x_0)$ be the regression random forest estimator defined in \eqref{eq: random forest estimator} using the parent-size rule with $s=3$ and choosing the leftmost minimizing split whenever there is a tie. Then, for the data-generating process defined above,
\[
 \limsup_{n\to\infty}\ \sup_{B\geq1}
 \left\{E[\widehat f^{\mathrm{RF}}_{n,B}(x_0)]-f(x_0)\right\}
 \leq-c_*<0,
\]
where, for $K:=1000$ and $\rho:=(e-1)^{-1}$,
\begin{equation}\label{eq:constant}
  c_*:=\frac{p^2}{4}
  \left\{\rho^3(1-p)^{K+1}(1-p/M)^K
              -\frac1M-p\left(1+\frac1M\right)\right\}\approx 1.51687\times10^{-8}.
 \end{equation}
\end{lemma}

\begin{proof}[Proof of Lemma \ref{lem:bias}]
We first introduce some notation. Let $\{(X_i^*,Y_i^*)\}_{i=1}^n$ be a bootstrap sample and, for all $i=1,\dots,n$, let $N_i$ be the number of times observation $(X_i,Y_i)$ appears in this bootstrap sample, so that $(N_1,\dots,N_n)$ has the multinomial distribution with $n$ trials and cell probabilities $1/n$ and is independent of $\{(X_i,Y_i)\}_{i=1}^n$. Also, for all $i=1,\dots,n$, let $V_i:=Y_i+p$, so that by \eqref{eq:dgp}, $V_i\in\{0,1\}$ if $X_i<x_0$ and $V_i\in\{0,M\}$ if $X_i\geq x_0$. Further, denote
$$
\mathcal J_n:=\{i\in\{1,\dots,n\}\colon N_i\geq1\},\quad m_n:=|\mathcal J_n|,\quad\text{and}\quad q_n:=\sum_{i=1}^n\mathbf 1\{N_i=1\},
$$
and let $m_{n,L}$ and $m_{n,R}$ be the numbers of indices $i\in\mathcal J_n$ with $X_i<x_0$ and $X_i>x_0$, respectively. Arrange the indices $i\in\mathcal J_n$ with $X_i<x_0$ in increasing order of $|X_i-x_0|$ and denote them by $\ell_1,\dots,\ell_{m_{n,L}}$, and arrange the indices $i\in\mathcal J_n$ with $X_i>x_0$ in the same way and denote them by $r_1,\dots,r_{m_{n,R}}$. Thus, in increasing order of the covariates, the observations appearing in the bootstrap sample near $x_0$ are ordered as $\dots,\ell_3,\ell_2,\ell_1,r_1,r_2,r_3,\dots$. Finally, let
$$
\mathcal D_n:=\{m_{n,L}\geq K+3,\ m_{n,R}\geq K\}.
$$
Since the event that some of the $X_i$ coincide, that some of the $|X_i-x_0|$ coincide, or that some $X_i$ is equal to $x_0$ has probability zero, we restrict attention throughout the proof to the event that none of these happen. All expectations and probabilities below are taken with respect to both the original sample and the bootstrap sample.

In addition, we use the following representation of the splitting rule. Consider a node with $\nu$ observations, counted with bootstrap multiplicity, and arrange its observations in increasing order of their covariates. For $j=1,\dots,\nu$, let $S_j$ be the sum of the first $j$ responses, and let $S:=S_\nu$ and $\mu:=S/\nu$. Each candidate split point of the node corresponds to a value $j\in\{1,\dots,\nu-1\}$ such that the $j$-th and the $(j+1)$-th observations have different covariates, and we call such $j$ admissible. For an admissible $j$, the criterion in \eqref{eq: def of splitting point} is equal to the sum of the squared responses in the node minus
\begin{equation}\label{eq:gain}
Q(j):=\frac{S_j^2}{j}+\frac{(S-S_j)^2}{\nu-j}=\frac{S^2}{\nu}+G(j),\quad\text{where}\quad G(j):=\frac{(S_j-j\mu)^2}{j(1-j/\nu)},
\end{equation}
so that minimizing the criterion is equivalent to maximizing $Q(j)$ or $G(j)$ over admissible $j$, and the leftmost tie-breaking rule chooses the smallest maximizer. Note that if the responses in the node are not all equal, then $G(j)>0$ for some admissible $j$. Indeed, otherwise $S_j=j\mu$ for all admissible $j$, and since observations with the same covariate are copies of the same original observation, taking differences would imply that all responses in the node are equal to $\mu$.

Finally, let $\widehat g_n$ be the regression tree estimate at $x_0$ constructed from the bootstrap sample with the responses $Y_i^*$ replaced by $Y_i^*+p$. Adding the same constant to all responses changes neither the candidate split points nor the minimizers in \eqref{eq: def of splitting point}, so that the two trees have the same terminal nodes and $\widehat f^{\mathrm{RT}}(x_0;\{(X_i^*,Y_i^*)\}_{i=1}^n)=\widehat g_n-p$. Since the trees underlying $\widehat f^{\mathrm{RF}}_{n,B}(x_0)$ are identically distributed and $f(x_0)=0$, it follows that for all $B\geq1$,
\begin{equation}\label{eq:one-tree}
E[\widehat f^{\mathrm{RF}}_{n,B}(x_0)]-f(x_0)=E[\widehat f^{\mathrm{RT}}(x_0;\{(X_i^*,Y_i^*)\}_{i=1}^n)]=E[\widehat g_n]-p=:\beta_n.
\end{equation}

We now proceed in seven steps. In the first step, we derive auxiliary results for the bootstrap counts. In the second step, we express $\beta_n$, up to an asymptotically negligible term, through four indicators of two-observation terminal nodes. In the third and fourth steps, we derive two properties of the splitting rule. In the fifth step, we bound the expectations of the indicators that contribute positively to $\beta_n$. In the sixth step, we bound from below the expectation of an indicator that contributes negatively to $\beta_n$. In the seventh step, we complete the proof.

{\bf Step 1.} Here, we show that
\begin{equation}\label{eq:occupancy}
\frac{m_n}{n}\to_P1-e^{-1},\qquad\frac{q_n}{n}\to_Pe^{-1},\qquad P(\mathcal D_n)\to1,\qquad\text{and}\qquad\frac{(q_n)_3}{(m_n)_3}\to_P\rho^3,
\end{equation}
where $(u)_3:=u(u-1)(u-2)$ and the ratio is set equal to zero if $m_n<3$. To do so, observe that for $n\geq3$, the multinomial distribution of $(N_1,\dots,N_n)$ gives
\begin{align*}
&P(N_1=0)=(1-1/n)^n, && P(N_1=N_2=0)=(1-2/n)^n,\\
&P(N_1=1)=(1-1/n)^{n-1}, && P(N_1=N_2=1)=(1-1/n)(1-2/n)^{n-2}.
\end{align*}
For $a\in\{0,1\}$ and $i=1,\dots,n$, let $U_{i,a}:=\mathbf 1\{N_i=a\}$. By exchangeability of $(N_1,\dots,N_n)$,
\begin{align*}
&E\left[\frac1n\sum_{i=1}^nU_{i,a}\right]=P(N_1=a)\to e^{-1}\quad\text{and}\\
&\Var\left(\frac1n\sum_{i=1}^nU_{i,a}\right)=\frac{\Var(U_{1,a})}{n}+\frac{n-1}{n}\operatorname{Cov}(U_{1,a},U_{2,a})\to0,
\end{align*}
where the convergence of the covariance to zero follows from the four probabilities displayed above. Since $m_n=n-\sum_{i=1}^nU_{i,0}$ and $q_n=\sum_{i=1}^nU_{i,1}$, Chebyshev's inequality yields the first two claims in \eqref{eq:occupancy}.

Next, conditional on $(N_1,\dots,N_n)$, the covariates $X_i$ with $i\in\mathcal J_n$ are i.i.d.\ uniform on $[0,1]$, so that $m_{n,L}$ has the binomial distribution with $m_n$ trials and success probability $1/2$. Hence, denoting $\kappa_n:=m_{n,L}/m_n$, which is well defined since $m_n\geq1$,
\begin{align*}
E[|\kappa_n-1/2|]&\overset{(i)}{\leq}E\big[\min\{1/2,(E[(\kappa_n-1/2)^2\mid N_1,\dots,N_n])^{1/2}\}\big]\\
&\overset{(ii)}{=}E\big[\min\{1/2,(4m_n)^{-1/2}\}\big]\overset{(iii)}{\to}0,
\end{align*}
where (i) follows from $|\kappa_n-1/2|\leq1/2$ and Jensen's inequality, (ii) from the variance of the binomial distribution, and (iii) from $m_n\to_P\infty$ and the bounded convergence theorem. Therefore,
\begin{equation}\label{eq:side-probability}
E[|\kappa_n-1/2|]\to0\quad\text{and}\quad\frac{m_{n,L}}{n},\ \frac{m_{n,R}}{n}\to_P\frac{1-e^{-1}}2,
\end{equation}
which implies $P(\mathcal D_n)\to1$ since $K$ is fixed. Finally, since $q_n\leq m_n$,
$$
\frac{(q_n)_3}{(m_n)_3}=\frac{q_n}{m_n}\cdot\frac{q_n-1}{m_n-1}\cdot\frac{q_n-2}{m_n-2}\to_P\left(\frac{e^{-1}}{1-e^{-1}}\right)^3=\rho^3
$$
by the first two claims in \eqref{eq:occupancy}. This completes Step 1.

{\bf Step 2.} Here, we show that
\begin{equation}\label{eq:half}
\beta_n-\frac14\Big(E[I_L^+]-E[I_L^-]+ME[I_R^+]-ME[I_R^-]\Big)\to0,
\end{equation}
where the indicators $I_L^+$, $I_L^-$, $I_R^+$, and $I_R^-$ are defined as follows. On $\mathcal D_n$, each of them is equal to one if and only if the listed pair of observations forms a terminal node containing two observations, i.e., each with bootstrap multiplicity one, and the responses of these observations in increasing order of their covariates are as listed:
\[
\begin{array}{c|c|c}
\text{indicator}&\text{pair in increasing order of covariates}&\text{responses}\\ \hline
I_L^+&(\ell_2,\ell_1)&(1,0)\\
I_L^-&(\ell_2,\ell_1)&(0,1)\\
I_R^+&(r_1,r_2)&(0,M)\\
I_R^-&(r_1,r_2)&(M,0)
\end{array}
\]
On $\mathcal D_n^c$, all four indicators are equal to zero.

To prove \eqref{eq:half}, let $i^\dagger$ be the index $i\in\mathcal J_n$ such that $X_i$ is closest to $x_0$, so that $i^\dagger\in\{\ell_1,r_1\}$ and $\widehat g_n$ is the average of the $V_i$, counted with bootstrap multiplicity, over the terminal node containing observation $i^\dagger$. Since $i^\dagger$ depends only on $\{(X_i,N_i)\}_{i=1}^n$ and $E[V_i\mid X_1,\dots,X_n,N_1,\dots,N_n]=p$ for all $i=1,\dots,n$ by \eqref{eq:dgp}, we have $E[V_{i^\dagger}]=p$, and so $\beta_n=E[\widehat g_n-V_{i^\dagger}]$ by \eqref{eq:one-tree}. Also, on $\mathcal D_n$, let $T_L$ and $T_R$ be the averages of the $V_i$, counted with bootstrap multiplicity, over the terminal nodes containing observations $\ell_1$ and $r_1$, respectively, and let
$$
\Delta_L:=T_L-V_{\ell_1}\quad\text{and}\quad\Delta_R:=T_R-V_{r_1};
$$
on $\mathcal D_n^c$, let $\Delta_L=\Delta_R:=0$. Since all $V_i$ lie in $[0,M]$, $|\Delta_L|\leq M$, $|\Delta_R|\leq M$, and $|\widehat g_n-V_{i^\dagger}|\leq M$. Moreover, on $\mathcal D_n$, $\widehat g_n-V_{i^\dagger}=\Delta_L$ if $i^\dagger=\ell_1$ and $\widehat g_n-V_{i^\dagger}=\Delta_R$ if $i^\dagger=r_1$.

Now, let $\mathcal G_n$ be the $\sigma$-field generated by $m_{n,L}$, $m_{n,R}$, and the sequences $\{(N_{\ell_j},V_{\ell_j})\}_{j=1}^{m_{n,L}}$ and $\{(N_{r_j},V_{r_j})\}_{j=1}^{m_{n,R}}$. Conditional on $(N_1,\dots,N_n)$, the pairs $(X_i,V_i)$ with $i\in\mathcal J_n$ are i.i.d., and by \eqref{eq:dgp}, conditional on $X_i<x_0$ (respectively $X_i>x_0$), $X_i$ is uniform on $[0,x_0)$ (respectively $(x_0,1]$) and independent of $V_i$. Hence, conditional on $\mathcal G_n$, the distances $|X_{\ell_1}-x_0|<\dots<|X_{\ell_{m_{n,L}}}-x_0|$ and $|X_{r_1}-x_0|<\dots<|X_{r_{m_{n,R}}}-x_0|$ are distributed as the order statistics of $m_{n,L}$ and $m_{n,R}$ i.i.d.\ uniform random variables on $[0,1/2]$, respectively, independently of each other. In addition, the terminal nodes of the tree, as sets of observations, depend only on the order of the covariates, the bootstrap multiplicities, and the responses, since the leftmost tie-breaking rule refers only to the order of the candidate split points. Hence, $\Delta_L$, $\Delta_R$, and $\mathcal D_n$ are $\mathcal G_n$-measurable, and on $\mathcal D_n$,
$$
P(i^\dagger=\ell_1\mid\mathcal G_n)=\int_0^{1/2}2m_{n,L}(1-2t)^{m_{n,L}-1}(1-2t)^{m_{n,R}}\,dt=\frac{m_{n,L}}{m_n}=\kappa_n.
$$
Therefore, by the law of iterated expectations,
\begin{align*}
\left|\beta_n-E\left[\frac{\Delta_L+\Delta_R}2\right]\right|
&\overset{(i)}{\leq}\big|\beta_n-E[\kappa_n\Delta_L+(1-\kappa_n)\Delta_R]\big|+\big|E[(\kappa_n-1/2)(\Delta_L-\Delta_R)]\big|\\
&\overset{(ii)}{\leq}MP(\mathcal D_n^c)+2ME[|\kappa_n-1/2|]\overset{(iii)}{\to}0,
\end{align*}
where (i) follows from the triangle inequality, (ii) from the bounds on $|\Delta_L|$, $|\Delta_R|$, and $|\widehat g_n-V_{i^\dagger}|$ derived above, and (iii) from Step 1.

It remains to show that, pointwise,
\begin{equation}\label{eq:four}
\frac{\Delta_L+\Delta_R}{2}=\frac14I_L^+-\frac14I_L^-+\frac M4I_R^+-\frac M4I_R^-.
\end{equation}
To do so, suppose that $\mathcal D_n$ holds; otherwise both sides are zero. Under the parent-size rule with $s=3$, a terminal node containing at least two distinct covariates contains at most two observations, and so it consists of exactly two original observations, each with bootstrap multiplicity one. A terminal node containing copies of a single original observation predicts the response of this observation. Also, every node consists of all observations in the bootstrap sample whose covariates lie in some interval. Hence, $\Delta_L\neq0$ only if $\ell_1$ forms a terminal node with $\ell_2$ or with $r_1$, and $\Delta_R\neq0$ only if $r_1$ forms a terminal node with $\ell_1$ or with $r_2$. If $\ell_1$ and $r_1$ form a terminal node, then $T_L=T_R=(V_{\ell_1}+V_{r_1})/2$ and $\Delta_L+\Delta_R=0$. If $\ell_2$ and $\ell_1$ form a terminal node, then $\Delta_L=(V_{\ell_2}-V_{\ell_1})/2$, which is equal to $1/2$ if $I_L^+=1$, to $-1/2$ if $I_L^-=1$, and to zero otherwise. Similarly, if $r_1$ and $r_2$ form a terminal node, then $\Delta_R=(V_{r_2}-V_{r_1})/2$, which is equal to $M/2$ if $I_R^+=1$, to $-M/2$ if $I_R^-=1$, and to zero otherwise. Combining these observations yields \eqref{eq:four}, which together with the bound above yields \eqref{eq:half}. This completes Step 2.

{\bf Step 3.} Here, we show the following property of the splitting rule. Call a set $R$ of observations in the bootstrap sample a zero run if all of them have response zero and their covariates are consecutive among the covariates in the bootstrap sample. We show that if a node contains all observations of a zero run $R$ and an observation with a positive response, then no minimizing split of this node separates two observations of $R$. As a consequence, we show that every zero run $R$ has the following two properties:
\begin{enumerate}[label=(P\arabic*), leftmargin=4em]
\item every node containing an observation with a positive response and an observation of $R$ contains all observations of $R$;\label{it: zero run nodes}
\item if $R$ contains at least two observations, then no terminal node contains both an observation with a positive response and an observation of $R$.\label{it: zero run terminal}
\end{enumerate}
To prove the first claim, consider such a node with the notation introduced before \eqref{eq:gain}, and let $j_s$ and $j_e:=j_s+|R|$ be the numbers of observations of the node preceding the first observation of $R$ and up to the last observation of $R$, respectively. A split separating two observations of $R$ corresponds to an admissible $j$ with $j_s<j<j_e$. For all such $j$, $S_j=S_{j_s}$, and so $Q(j)=S_{j_s}^2/j+(S-S_{j_s})^2/(\nu-j)$. Since $S>0$, this function of $j\in(0,\nu)$ is strictly convex. If $j_s\geq1$ and $j_e\leq\nu-1$, then $j_s$ and $j_e$ are admissible, and strict convexity gives $Q(j)<\max\{Q(j_s),Q(j_e)\}$. If $j_s=0$, then $S_{j_s}=0$, $Q(j)=S^2/(\nu-j)$ is strictly increasing in $j$, and $j_e\leq\nu-1$ is admissible since the node contains an observation with a positive response outside of $R$, so that $Q(j)<Q(j_e)$. The case $j_e=\nu$ is analogous. In all cases, $j$ does not maximize $Q$, which proves the first claim.

To prove \ref{it: zero run nodes} and \ref{it: zero run terminal}, consider a node containing an observation with a positive response and an observation of $R$, and suppose that it does not contain all observations of $R$. Among the nodes on the path from the initial node to this node, let $\mathcal I'$ be the last one containing all observations of $R$. Then $\mathcal I'$ also contains the observation with the positive response, and its split separates two observations of $R$, which contradicts the first claim. This proves \ref{it: zero run nodes}. In turn, a node containing an observation with a positive response and all observations of $R$, where $|R|\geq2$, contains at least three observations and at least two distinct covariates, so that it has a candidate split point under the parent-size rule with $s=3$ and is not terminal. This proves \ref{it: zero run terminal} and completes Step 3.

{\bf Step 4.} Here, we show the following second property of the splitting rule. Suppose that five consecutive distinct covariates in the bootstrap sample belong to observations with responses
\begin{equation}\label{eq:unequal-pattern}
(0,a,0,b,0),\qquad a>0,\quad b\geq2a,
\end{equation}
in increasing order of the covariates, and that the observation with the middle zero has bootstrap multiplicity one, while the other four multiplicities may be arbitrary. We show that the observation with the middle zero and the observation with response $b$ belong to different terminal nodes.

To do so, we refer to the observations with responses $a$, middle zero, and $b$ as the central triple, and to the observations with the first and the last zero as the outside zeros. Every node containing the central triple contains at least three observations and at least two distinct covariates and is thus not terminal. Hence, there exists a node $\mathcal I'$ containing the central triple whose split separates two of its observations. The two candidate splits of $\mathcal I'$ that do so are $a\mid(0,b)$, which separates $a$ from the middle zero, and $(a,0)\mid b$, which separates the middle zero from $b$. It suffices to show that $a\mid(0,b)$ does not minimize the criterion in \eqref{eq: def of splitting point}. Note that if the left (right) outside zero does not belong to $\mathcal I'$, then $a$ ($b$) is at the left (right) edge of $\mathcal I'$.

Consider any split of $\mathcal I'$ into a left child and a right child, and let $\alpha$ and $\beta$ be the means of the responses in the left and right child, respectively, and $t:=(\alpha+\beta)/2$. If a set $C$ consisting of the first observations of the right child is moved to the left child, then, with the child means held fixed at $\alpha$ and $\beta$, the criterion changes by
\begin{equation}\label{eq:move}
\sum_{i\in C}\big\{(V_i-\alpha)^2-(V_i-\beta)^2\big\}=2|C|(\beta-\alpha)(\bar V_C-t),
\end{equation}
where $\bar V_C$ is the mean response in $C$ and $|C|$ counts multiplicities. Similarly, moving a set $C$ consisting of the last observations of the left child to the right child changes the criterion by $-2|C|(\beta-\alpha)(\bar V_C-t)$. Since refitting the child means can only decrease the criterion further, any such move that results in a split with two nonempty children and a strictly negative change in \eqref{eq:move} yields a split with a strictly smaller criterion value.

Now, consider the split $a\mid(0,b)$ with child means $\alpha$ and $\beta$. Let $h$ and $k$ be the bootstrap multiplicities of $a$ and $b$, respectively, let $C_R$ consist of the middle zero and the $k$ copies of $b$, and, if the left outside zero belongs to $\mathcal I'$ with multiplicity $u$, let $C_L$ consist of its $u$ copies and the $h$ copies of $a$. Then
$$
\bar V_{C_R}=\frac{kb}{k+1}\geq\frac b2\geq a\quad\text{and}\quad\bar V_{C_L}=\frac{ha}{h+u}<a.
$$
We consider three cases. First, if $\alpha<\beta$, then $t>0$ since the responses are nonnegative, and moving the middle zero to the left child changes the criterion by $-2(\beta-\alpha)t<0$ by \eqref{eq:move}, while the right child remains nonempty. Second, if $\alpha=\beta$, then $G(j)=0$ for the corresponding $j$, whereas $G(j')>0$ for some admissible $j'$ since the responses in $\mathcal I'$ are not all equal, so that $a\mid(0,b)$ does not maximize $G$. Third, suppose that $\alpha>\beta$, so that $t<\alpha$, and consider four subcases.
\begin{enumerate}
\item If both outside zeros belong to $\mathcal I'$ and $\bar V_{C_R}>t$, then moving $C_R$ to the left child changes the criterion by $2|C_R|(\beta-\alpha)(\bar V_{C_R}-t)<0$, and the right child remains nonempty since it contains the right outside zero. If both outside zeros belong to $\mathcal I'$ and $\bar V_{C_R}\leq t$, then $\bar V_{C_L}<a\leq\bar V_{C_R}\leq t$, and moving $C_L$ to the right child changes the criterion by $-2|C_L|(\beta-\alpha)(\bar V_{C_L}-t)<0$. In this case, the left child does not consist of $C_L$ only, since otherwise $\alpha=\bar V_{C_L}<t$, contradicting $t<\alpha$, so that the left child remains nonempty.
\item If only the right outside zero belongs to $\mathcal I'$, then the left child consists of the $h$ copies of $a$, so that $\alpha=a$ and $t<a\leq\bar V_{C_R}$. Moving $C_R$ to the left child then changes the criterion by $2|C_R|(\beta-\alpha)(\bar V_{C_R}-t)<0$, and the right child remains nonempty since it contains the right outside zero.
\item If only the left outside zero belongs to $\mathcal I'$, then the right child is $C_R$, so that $\beta=\bar V_{C_R}$ and $t>\beta=\bar V_{C_R}\geq a>\bar V_{C_L}$. Moving $C_L$ to the right child then changes the criterion by $-2|C_L|(\beta-\alpha)(\bar V_{C_L}-t)<0$. The left child does not consist of $C_L$ only, since otherwise $\alpha=\bar V_{C_L}<a\leq\beta$, contradicting $\alpha>\beta$, so that the left child remains nonempty.
\item If neither outside zero belongs to $\mathcal I'$, then $\mathcal I'$ consists of the central triple. The criterion values of the splits $a\mid(0,b)$ and $(a,0)\mid b$ are
$$
\frac{kb^2}{k+1}\geq\frac{b^2}2\geq2a^2\quad\text{and}\quad\frac{ha^2}{h+1}<a^2,
$$
respectively, so that the former is strictly larger.
\end{enumerate}
In all cases, $a\mid(0,b)$ does not minimize the criterion. Hence, the split of $\mathcal I'$ is $(a,0)\mid b$, which places the middle zero and $b$ in different child nodes and thus in different terminal nodes. This completes Step 4.

{\bf Step 5.} Here, we show that
\begin{equation}\label{eq:positive-bounds}
E[I_L^+]\leq\frac{p^2}{M}\quad\text{and}\quad E[I_R^+]\leq\frac{p^2}{M}\left(p+\frac pM\right).
\end{equation}
To do so, observe that conditional on $X_1,\dots,X_n$ and $N_1,\dots,N_n$, the responses $V_1,\dots,V_n$ are independent with the distributions given in \eqref{eq:dgp}, while the indices $\ell_j$ and $r_j$ and the event $\mathcal D_n$ depend only on $X_1,\dots,X_n$ and $N_1,\dots,N_n$. Suppose first that $I_L^+=1$. Then the observation $\ell_1$ has response zero and shares a terminal node with the observation $\ell_2$, which has a positive response. If $V_{r_1}=0$, then the observations $\ell_1$ and $r_1$ would form a zero run with at least two observations, contradicting \ref{it: zero run terminal}. Hence, $V_{r_1}=M$, and so
$$
E[I_L^+]\leq P\big(\mathcal D_n\cap\{V_{\ell_2}=1,\ V_{\ell_1}=0,\ V_{r_1}=M\}\big)\leq p(1-p)\frac pM\leq\frac{p^2}{M}.
$$
Suppose next that $I_R^+=1$. Then $V_{r_1}=0$, $V_{r_2}=M$, and, by the same argument based on \ref{it: zero run terminal}, $V_{\ell_1}=1$. If, in addition, $V_{\ell_2}=0$ and $V_{r_3}=0$, then the observations $\ell_2,\ell_1,r_1,r_2,r_3$ have responses $(0,1,0,M,0)$, which is the pattern in \eqref{eq:unequal-pattern} with $a=1$ and $b=M\geq2$, and the observation $r_1$ with the middle zero has bootstrap multiplicity one since $I_R^+=1$. By Step 4, $r_1$ and $r_2$ then belong to different terminal nodes, contradicting $I_R^+=1$. Hence,
\begin{align*}
E[I_R^+]&\overset{(i)}{\leq}P\big(\mathcal D_n\cap\{V_{\ell_1}=1,\ V_{r_1}=0,\ V_{r_2}=M\}\cap\{V_{\ell_2}=1\text{ or }V_{r_3}=M\}\big)\\
&\overset{(ii)}{\leq}p\left(1-\frac pM\right)\frac pM\left(p+\frac pM\right)\leq\frac{p^2}{M}\left(p+\frac pM\right),
\end{align*}
where (i) follows from the argument above and (ii) from the conditional independence of the responses and the union bound. This completes Step 5.

{\bf Step 6.} Here, we show that
\begin{equation}\label{eq:negative-bound}
\liminf_{n\to\infty}E[I_L^-]\geq\rho^3p^2(1-p)^{K+1}(1-p/M)^K.
\end{equation}
To do so, let
\begin{equation}\label{eq:witness-event}
\begin{aligned}
\mathcal H_n:=\mathcal D_n\cap\big\{&(V_{\ell_3},V_{\ell_2},V_{\ell_1})=(1,0,1),\ N_{\ell_3}=N_{\ell_2}=N_{\ell_1}=1,\\
&V_{\ell_j}=0\text{ for }j=4,\dots,K+3,\ V_{r_j}=0\text{ for }j=1,\dots,K\big\}.
\end{aligned}
\end{equation}
Suppose that $\mathcal H_n$ holds. Let $\Gamma$ consist of the observations $\ell_3,\ell_2,\ell_1$, which we refer to as the triple, and let $R_L$ and $R_R$ consist of all copies of the observations $\ell_{K+3},\dots,\ell_4$ and $r_1,\dots,r_K$, respectively. Then $R_L$ and $R_R$ are zero runs with at least $K$ observations each, immediately to the left and to the right of $\Gamma$. We first show that no minimizing split of a node containing $\Gamma$ and at least one of $R_L$ and $R_R$ separates two observations of $\Gamma$.

Consider first a node containing $\Gamma$, $R_L$, and $R_R$, and the split after $\ell_3$, with child means $\alpha$ and $\beta$ and $t:=(\alpha+\beta)/2$. If $\alpha<\beta$, then moving $\ell_2$, which has response zero and multiplicity one, to the left child strictly decreases the criterion by \eqref{eq:move}, while the right child remains nonempty. If $\alpha=\beta$, then this split has $G=0$ and does not maximize $G$ since the responses in the node are not all equal. If $\alpha>\beta$, let $C_L$ consist of $R_L$ and $\ell_3$ and $C_R$ of $\ell_2$ and $\ell_1$, so that $\bar V_{C_L}\leq1/(K+1)<1/2=\bar V_{C_R}$. If $t<1/2$, then moving $C_R$ to the left child strictly decreases the criterion by \eqref{eq:move}, and the right child remains nonempty since it contains $R_R$. If $t\geq1/2$, then moving $C_L$ to the right child strictly decreases the criterion, and the left child does not consist of $C_L$ only, since otherwise $\alpha=\bar V_{C_L}<1/2\leq t$, contradicting $t<\alpha$. Hence, the split after $\ell_3$ is not minimizing. Since reversing the order of the covariates maps the split after $\ell_2$ to a split of the same form and leaves the criterion values unchanged, the split after $\ell_2$ is not minimizing either.

Consider next a node containing $\Gamma$ and exactly one of $R_L$ and $R_R$. By reversing the order of the covariates if necessary, we may assume that the node begins with $\Gamma$, followed by a zero run with $g\geq K$ observations, and possibly by further observations. In the notation introduced before \eqref{eq:gain}, $\nu\geq g+3\geq K+3=1003$, $S_1=S_2=1$, and $S_3=2$, and the splits inside $\Gamma$ correspond to $j\in\{1,2\}$. If $\mu\leq1/20$, then
$$
G(1)\leq\frac{1}{1-1/1003}<1.01,\qquad G(2)\leq\frac1{2(1-2/1003)}<1.01,\qquad G(3)\geq\frac{(2-3/20)^2}{3}>1.14,
$$
so that the split after $\Gamma$, which corresponds to the admissible $j=3$, is strictly better than both splits inside $\Gamma$. If $\mu>1/20$, let $k:=g+3\geq1003$. Then $k\leq\nu-1$, since otherwise $\mu=2/k<1/20$, so that $j=k$, which corresponds to the split after the zero run, is admissible. Since $S_k=2$ and $1<20\mu$,
\begin{align*}
G(1),\,G(2)&\overset{(i)}{\leq}\frac{(1+2\mu)^2}{1-2/1003}\overset{(ii)}{\leq}\frac{(22\mu)^2}{1-2/1003}<485\mu^2,\\
G(k)&\overset{(iii)}{\geq}\frac{(k\mu-2)^2}{k}\overset{(iv)}{\geq}k\left(1-\frac{40}k\right)^2\mu^2\overset{(v)}{\geq}1003\left(1-\frac{40}{1003}\right)^2\mu^2>924\mu^2,
\end{align*}
where (i) follows from $|1-\mu|\leq1+2\mu$, $|1-2\mu|\leq1+2\mu$, and $\nu\geq1003$, (ii) from $1<20\mu$, (iii) from $1-k/\nu\leq1$, (iv) from $2/(k\mu)<40/k\leq1$, and (v) from the fact that $u\mapsto u(1-40/u)^2=u-80+1600/u$ is increasing for $u>40$. Again, neither split inside $\Gamma$ is minimizing.

Now, by \ref{it: zero run nodes}, every node containing $\Gamma$ and an observation of $R_L$ ($R_R$) contains all of $R_L$ ($R_R$). Every node containing $\Gamma$ and at least one of $R_L$ and $R_R$ is not terminal, and by the result above, its split does not separate observations of $\Gamma$. Since the node containing $\Gamma$ becomes strictly smaller with every split, and since a node containing $\Gamma$ but no observation of $R_L$ and $R_R$ consists of $\Gamma$ only, $\Gamma$ eventually forms a node. Its two candidate splits, $(1)\mid(0,1)$ and $(1,0)\mid(1)$, both have criterion value $1/2$, and the leftmost tie-breaking rule chooses $(1)\mid(0,1)$. The resulting child node consisting of $\ell_2$ and $\ell_1$ contains two observations and is thus terminal. Hence,
\begin{equation}\label{eq:negative-indicator}
I_L^-\geq\mathbf 1\{\mathcal H_n\}.
\end{equation}

It remains to compute $P(\mathcal H_n)$. Conditional on $(N_1,\dots,N_n)$ and the ordered values of the covariates $X_i$ with $i\in\mathcal J_n$, the assignment of the indices in $\mathcal J_n$ to these ordered values is a uniformly distributed permutation, since the $X_i$ with $i\in\mathcal J_n$ are i.i.d.\ and independent of $(N_1,\dots,N_n)$. Since $\mathcal D_n$ depends only on these ordered values and since $q_n$ of the $m_n$ indices in $\mathcal J_n$ have bootstrap multiplicity one, on $\mathcal D_n$, the conditional probability that $N_{\ell_3}=N_{\ell_2}=N_{\ell_1}=1$ is
$$
\frac{q_n}{m_n}\cdot\frac{q_n-1}{m_n-1}\cdot\frac{q_n-2}{m_n-2}=\frac{(q_n)_3}{(m_n)_3}.
$$
Conditional on these assignments and the covariates, the responses are independent with the distributions in \eqref{eq:dgp}, so that the conditions on the responses in \eqref{eq:witness-event} hold with probability $p^2(1-p)^{K+1}(1-p/M)^K$. Therefore,
\begin{equation}\label{eq:witness-probability}
P(\mathcal H_n)=p^2(1-p)^{K+1}(1-p/M)^KE\left[\mathbf 1\{\mathcal D_n\}\frac{(q_n)_3}{(m_n)_3}\right]\to\rho^3p^2(1-p)^{K+1}(1-p/M)^K
\end{equation}
by Step 1 and the bounded convergence theorem. Combining \eqref{eq:negative-indicator} and \eqref{eq:witness-probability} yields \eqref{eq:negative-bound}. This completes Step 6.

{\bf Step 7.} Here, we complete the proof. We have
\begin{align*}
\limsup_{n\to\infty}\beta_n
&\overset{(i)}{=}\limsup_{n\to\infty}\left\{\frac14E[I_L^+]-\frac14E[I_L^-]+\frac M4E[I_R^+]-\frac M4E[I_R^-]\right\}\\
&\overset{(ii)}{\leq}\frac{p^2}{4M}-\frac{\rho^3p^2}{4}(1-p)^{K+1}(1-p/M)^K+\frac{p^3}{4}\left(1+\frac1M\right)\overset{(iii)}{=}-c_*,
\end{align*}
where (i) follows from \eqref{eq:half}, (ii) from \eqref{eq:positive-bounds}, \eqref{eq:negative-bound}, and $I_R^-\geq0$, and (iii) from \eqref{eq:constant}. To verify that $c_*>0$, observe that $\rho^3>1/8$ since $e<3$, and that by Bernoulli's inequality,
$$
(1-p)^{K+1}=(1-p)\big((1-p)^{500}\big)^2\geq\frac{999}{1000}\left(\frac12\right)^2=\frac{999}{4000}\quad\text{and}\quad(1-p/M)^K\geq1-\frac{Kp}{M}=\frac{99}{100}.
$$
Consequently,
$$
\rho^3(1-p)^{K+1}(1-p/M)^K>\frac18\cdot\frac{999}{4000}\cdot\frac{99}{100}=\frac{98901}{3200000}>0.0309\quad\text{and}\quad\frac1M+p\left(1+\frac1M\right)=0.01101,
$$
so that $c_*>0$ by \eqref{eq:constant}. Since, by \eqref{eq:one-tree}, the bias $E[\widehat f^{\mathrm{RF}}_{n,B}(x_0)]-f(x_0)$ is equal to $\beta_n$ for all $B\geq1$, the asserted bound follows. This completes Step 7 and the proof of the lemma.
\end{proof}

\subsection{Unbiasedness Under Symmetric Error Distribution and Constant Regression Function}

In this section, we show that the regression random forest estimator is unbiased under the assumptions of Theorem~\ref{thm: main 2} together with symmetric error distributions and a constant regression function.

The minimization problem in \eqref{eq: def of splitting point}, which defines a splitting point $\hat{t}$, may have a tie in the sense that the minimizer is not unique. In Section~\ref{sec: regression forests}, we allowed for arbitrary, possibly randomized, rules to pick one of the minimizers; see Remark~\ref{rem: tie-breaking}. In this section, we will assume that the minimizer is chosen according to a {\em reflection-invariant tie-breaking rule}. A tie-breaking rule is called reflection-invariant if, for any constant $c\in\mathbb R$, the chosen split is unchanged when $Y_1,\ldots,Y_n$ are replaced by $2c-Y_1,\ldots,2c-Y_n$. The leftmost (i.e., choosing the smallest minimizer) and rightmost (i.e., choosing the largest minimizer) minimizing-split rules have this property, for instance.

\begin{lemma}
  \label{lem: unbiasedness}
  Suppose the conditions of Theorem~\ref{thm: main 2} hold. In addition, suppose $f(x)=c$ for all $x\in\mathcal X$ and that the distribution of $\varepsilon | X=x$ is symmetric about $0$ for all $x\in\mathcal X$. Finally, let $\widehat f^{\mathrm{RF}}_{n,B}(x_0)$ be the regression random forest estimator defined in \eqref{eq: random forest estimator} using either PSR or CSR, and reflection-invariant tie-breaking.
  Then, for every $n,B,s\geq 1$,
  \begin{equation}\label{eq:exact}
   E\left[\left.\widehat f^{\mathrm{RF}}_{n,B}(x_0)\;\right|\;X_1,\ldots,X_n\right]=c
   \quad\text{almost surely}.
  \end{equation}
\end{lemma}

\begin{proof}[Proof of Lemma~\ref{lem: unbiasedness}]
We first introduce some notation. Let $\{(X_i^*,Y_i^*)\}_{i=1}^n$ be a bootstrap sample, let $N_i$ be the number of times observation $(X_i,Y_i)$ appears in it for $i=1,\dots,n$, and let $U$ denote the randomization used for tie-breaking, if any, which is independent of $\{(X_i,Y_i)\}_{i=1}^n$ and $(N_1,\dots,N_n)$. For fixed $\{(X_i,N_i)\}_{i=1}^n$ and $U$, and for any $y=(y_1,\dots,y_n)\in\mathbb R^n$, let $T(y)$ denote the regression tree estimate at $x_0$ constructed from the bootstrap sample with the responses $Y_i$ replaced by $y_i$, $i=1,\dots,n$. Also, let $\mathbf 1_n:=(1,\dots,1)\in\mathbb R^n$, $\mathbf Y:=(Y_1,\dots,Y_n)$, $\varepsilon_i:=Y_i-c$ for $i=1,\dots,n$, and $\boldsymbol\varepsilon:=(\varepsilon_1,\dots,\varepsilon_n)$.

We proceed in three steps. In the first step, we show that the tree estimate is equivariant with respect to reflections of the responses. In the second step, we show that the conditional mean of the tree estimate is $c$. In the third step, we complete the proof.

{\bf Step 1.} Here, we show that for all $y\in\mathbb R^n$,
\begin{equation}\label{eq:equivariance}
T(2c\mathbf 1_n-y)=2c-T(y).
\end{equation}
To do so, consider any node. Its candidate split points, under either the parent-size or the child-size rule, depend only on the covariates and the bootstrap multiplicities. For each candidate split point, replacing the responses $y_i$ by $2c-y_i$ replaces the child means $\bar y^l$ and $\bar y^r$ by $2c-\bar y^l$ and $2c-\bar y^r$, and so it leaves every squared deviation, and hence the criterion in \eqref{eq: def of splitting point}, unchanged. Thus, the set of minimizers is unchanged, and the reflection-invariant tie-breaking rule selects the same split point. By induction over the successive splits, the terminal nodes are unchanged. Since the terminal node associated with $x_0$ depends only on the covariates, it is also unchanged, and its average response is reflected about $c$. This yields \eqref{eq:equivariance} and completes Step 1.

{\bf Step 2.} Here, we show that
\begin{equation}\label{eq: unbiased tree}
E\big[T(\mathbf Y)\mid X_1,\dots,X_n,N_1,\dots,N_n,U\big]=c\quad\text{almost surely}.
\end{equation}
To do so, observe that conditional on $X_1,\dots,X_n$, the errors $\varepsilon_1,\dots,\varepsilon_n$ are independent, and the conditional distribution of each $\varepsilon_i$ given $X_i$ is symmetric about zero by assumption. Hence, $\boldsymbol\varepsilon$ and $-\boldsymbol\varepsilon$ have the same conditional distribution given $X_1,\dots,X_n$. Since $(N_1,\dots,N_n)$ and $U$ are independent of $\{(X_i,Y_i)\}_{i=1}^n$, the same holds conditional on $X_1,\dots,X_n$, $N_1,\dots,N_n$, and $U$. Since $\mathbf Y=c\mathbf 1_n+\boldsymbol\varepsilon$ and $2c\mathbf 1_n-\mathbf Y=c\mathbf 1_n-\boldsymbol\varepsilon$, Step 1 implies that $T(\mathbf Y)-c$ and $-(T(\mathbf Y)-c)$ have the same conditional distribution given $X_1,\dots,X_n$, $N_1,\dots,N_n$, and $U$. Moreover, $|T(\mathbf Y)|\leq\max_{1\leq i\leq n}|Y_i|\leq\sum_{i=1}^n|Y_i|$, and $E[\sum_{i=1}^n|Y_i|\mid X_1,\dots,X_n]\leq nC_Y$ by Jensen's inequality and \ref{as: moment bound 2}, so that the conditional expectation in \eqref{eq: unbiased tree} exists. A random variable whose distribution is symmetric about zero and whose expectation exists has expectation zero, which yields \eqref{eq: unbiased tree} and completes Step 2.

{\bf Step 3.} Here, we complete the proof. Each tree underlying $\widehat f^{\mathrm{RF}}_{n,B}(x_0)$ has the form $T(\mathbf Y)$ for its own bootstrap sample and tie-breaking randomization. Hence, by the law of iterated expectations and \eqref{eq: unbiased tree}, the conditional expectation given $X_1,\dots,X_n$ of each tree estimate is equal to $c$, and so is that of their average $\widehat f^{\mathrm{RF}}_{n,B}(x_0)$ for any finite $B$. If $B=\infty$, then $\widehat f^{\mathrm{RF}}_{n,B}(x_0)$ is the conditional expectation of a tree estimate given $\{(X_i,Y_i)\}_{i=1}^n$, and \eqref{eq:exact} again follows from the law of iterated expectations. This completes Step 3 and the proof of the lemma.
\end{proof}

\section{Additional Simulation Results}
\label{sec: appendix implementations}

In this section, we study the finite sample behavior of our three deep random forest estimators as sample size and the node-size parameter vary. When available, we also compare them to popular implementations in R.

We first describe the estimators we consider. For each sample size $n$, all estimators are computed on the same 1,000 simulated samples. However, each implementation draws its own bootstrap samples, which can lead to minimal differences even in scenarios in which two estimators are supposed to be identical. Every forest consists of $B=1{,}000$ trees and is evaluated at $x_0=0.5$.

\paragraph{Own implementation.} Our implementation follows the definitions in the main text and
Appendix~\ref{sec: appendix child-size}, under the parent-size rule
and the child-size rule.

\paragraph{\texttt{randomForest}.} In regression forests,
\texttt{randomForest} splits a node only if it holds more than
\texttt{nodesize} observations (bootstrap copies counted), i.e.\ it implements
the parent-size rule with $s=\texttt{nodesize}+1$, and, given the same
bootstrap samples and tie-breaking rules, coincides with our implementation. In classification
forests, \texttt{randomForest} estimates class probabilities by the share of
trees voting for the class, and its \texttt{nodesize} counts every original
observation in a node only once, whatever its bootstrap multiplicity; with
\texttt{nodesize}$\,=1$ ($s=2$) it coincides with our estimator.
\texttt{randomForest} has no child-size rule; we set
\texttt{nodesize}$\,=s-1$.

\paragraph{\texttt{ranger}.} Like \texttt{randomForest}, \texttt{ranger}
splits a node only if it holds more than \texttt{min.node.size} observations
(its manual calls \texttt{min.node.size} the minimal node size to split at),
and \texttt{min.bucket} is the minimal number of observations in each child;
both count bootstrap copies. We set \texttt{min.node.size}$\,=s-1$ for the
parent-size rule, and \texttt{min.node.size=1} and \texttt{min.bucket}$\,=s$ for the child-size rule. \texttt{ranger} regression forests then coincide
with our own implementation under both rules. For
classification, \texttt{ranger} has two modes. Probability forests
(\texttt{probability=TRUE}) average terminal-node class proportions, like the
estimator in the main text; under the parent-size rule they coincide with our own
implementation up to the resolution of exact ties in the Gini criterion. Under the child-size rule, they differ: their terminal nodes
respect the minimum of $s$ observations, but we could not identify which
splits they treat as admissible. We report \texttt{ranger} as implemented. In the default mode
(\texttt{probability=FALSE}), each tree votes for the majority class of its
terminal node, and we report the share of trees voting for class 1; under the
parent-size rule with $s=2$ the trees are fully grown with pure terminal nodes, so the vote shares coincide with our own implementation.

\paragraph{Causal forests.} We are not aware of an R package implementing the
deep causal forest estimator\footnote{Note that the package \texttt{grf} implements a causal forest estimator, but it is not the deep causal forest estimator defined in the main text. It differs in various ways, for instance because it uses sample splitting and a different approach to growing the trees.}, so Table~\ref{tab: appendix causal} reports our
implementation only.

\paragraph{Software versions.} The simulations were run using R 4.4.3, \texttt{randomForest} 4.7-1.2 and \texttt{ranger} 0.18.0.

\input{appendix_regression.tex}
\input{appendix_classification.tex}
\input{appendix_causal.tex}

\clearpage
\bibliographystyle{econ-econometrica}
\bibliography{ref}

\end{document}

%% file: appendix_regression.tex
\begin{sidewaystable}
\centering
\footnotesize
\caption{Deep regression random forest: bias, standard deviation and RMSE}
\label{tab: appendix regression}
\begin{tabular}{@{}lrrrrrrrrrr@{}}
\toprule
 & & \multicolumn{3}{c}{$s=2$} & \multicolumn{3}{c}{$s=5$} & \multicolumn{3}{c}{$s=10$} \\
\cmidrule(l){3-5}\cmidrule(l){6-8}\cmidrule(l){9-11}
Implementation & $n$ & Bias & SD & RMSE & Bias & SD & RMSE & Bias & SD & RMSE \\
\midrule
\multicolumn{11}{@{}l}{\textit{Parent-size rule}} \\[2pt]
Own implementation & 100 & $-$0.024 & 0.406 & 0.406 & $-$0.020 & 0.362 & 0.363 & $-$0.015 & 0.303 & 0.304 \\
 & 1,000 & 0.021 & 0.407 & 0.407 & 0.016 & 0.367 & 0.368 & 0.009 & 0.309 & 0.309 \\
 & 10,000 & 0.014 & 0.413 & 0.413 & 0.009 & 0.372 & 0.372 & 0.007 & 0.310 & 0.310 \\[3pt]
\texttt{randomForest} & 100 & $-$0.024 & 0.406 & 0.407 & $-$0.020 & 0.362 & 0.362 & $-$0.014 & 0.303 & 0.303 \\
\quad \texttt{nodesize}$\,=s-1$ & 1,000 & 0.022 & 0.408 & 0.408 & 0.016 & 0.368 & 0.368 & 0.010 & 0.310 & 0.310 \\
 & 10,000 & 0.013 & 0.414 & 0.414 & 0.010 & 0.372 & 0.372 & 0.007 & 0.310 & 0.310 \\[3pt]
\texttt{ranger} & 100 & $-$0.024 & 0.405 & 0.406 & $-$0.019 & 0.362 & 0.362 & $-$0.014 & 0.303 & 0.303 \\
\quad \texttt{min.node.size}$\,=s-1$ & 1,000 & 0.021 & 0.408 & 0.408 & 0.016 & 0.369 & 0.369 & 0.010 & 0.310 & 0.310 \\
 & 10,000 & 0.013 & 0.413 & 0.413 & 0.009 & 0.371 & 0.370 & 0.007 & 0.310 & 0.310 \\
\midrule
\multicolumn{11}{@{}l}{\textit{Child-size rule}} \\[2pt]
Own implementation & 100 & $-$0.018 & 0.338 & 0.338 & $-$0.006 & 0.258 & 0.257 & $-$0.001 & 0.201 & 0.201 \\
 & 1,000 & 0.012 & 0.340 & 0.340 & 0.005 & 0.258 & 0.257 & $-$0.002 & 0.200 & 0.200 \\
 & 10,000 & 0.008 & 0.344 & 0.344 & 0.004 & 0.258 & 0.258 & 0.004 & 0.197 & 0.197 \\[3pt]
\texttt{ranger} & 100 & $-$0.017 & 0.337 & 0.337 & $-$0.005 & 0.257 & 0.257 & $-$0.001 & 0.200 & 0.200 \\
\quad \texttt{min.bucket}$\,=s$ & 1,000 & 0.013 & 0.341 & 0.341 & 0.005 & 0.258 & 0.258 & $-$0.003 & 0.201 & 0.201 \\
 & 10,000 & 0.008 & 0.343 & 0.343 & 0.005 & 0.258 & 0.257 & 0.004 & 0.197 & 0.197 \\
\bottomrule
\end{tabular}
\par\smallskip\begin{minipage}{\linewidth}\scriptsize\textit{Notes:} Bias, standard deviation (SD) and root mean squared error (RMSE) of the forest estimator at $x_0=0.5$ over 1,000 Monte Carlo replications, each with $B=1{,}000$ trees. Data: $Y\sim N(0,0.6^2)$ and $X\sim \Uniform[0,1]$ independent, so $f(x_0)=0$. All implementations are applied to the same simulated samples. ``Own implementation'' is the estimator defined in the paper. Section~\ref{sec: appendix implementations} describes the implementations and how $s$ is set in each package.\end{minipage}
\end{sidewaystable}

%% file: appendix_classification.tex
\begin{sidewaystable}
\centering
\footnotesize
\caption{Deep classification random forest: bias, standard deviation and RMSE}
\label{tab: appendix classification}
\begin{tabular}{@{}lrrrrrrrrrr@{}}
\toprule
 & & \multicolumn{3}{c}{$s=2$} & \multicolumn{3}{c}{$s=5$} & \multicolumn{3}{c}{$s=10$} \\
\cmidrule(l){3-5}\cmidrule(l){6-8}\cmidrule(l){9-11}
Implementation & $n$ & Bias & SD & RMSE & Bias & SD & RMSE & Bias & SD & RMSE \\
\midrule
\multicolumn{11}{@{}l}{\textit{Parent-size rule}} \\[2pt]
Own implementation & 100 & 0.002 & 0.347 & 0.347 & 0.003 & 0.308 & 0.308 & 0.004 & 0.266 & 0.265 \\
 & 1,000 & $-$0.017 & 0.331 & 0.332 & $-$0.015 & 0.288 & 0.288 & $-$0.012 & 0.246 & 0.246 \\
 & 10,000 & 0.007 & 0.339 & 0.339 & 0.006 & 0.300 & 0.300 & 0.003 & 0.257 & 0.257 \\[3pt]
\texttt{randomForest} & 100 & 0.002 & 0.347 & 0.347 & 0.011 & 0.309 & 0.309 & 0.010 & 0.289 & 0.289 \\
\quad \texttt{nodesize}$\,=s-1$ & 1,000 & $-$0.017 & 0.332 & 0.332 & $-$0.006 & 0.287 & 0.287 & $-$0.006 & 0.268 & 0.268 \\
 & 10,000 & 0.007 & 0.339 & 0.339 & 0.011 & 0.301 & 0.301 & 0.006 & 0.278 & 0.278 \\[3pt]
\texttt{ranger}, probability forest & 100 & 0.002 & 0.347 & 0.347 & 0.003 & 0.308 & 0.308 & 0.004 & 0.265 & 0.265 \\
\quad \texttt{min.node.size}$\,=s-1$ & 1,000 & $-$0.017 & 0.331 & 0.332 & $-$0.015 & 0.288 & 0.288 & $-$0.011 & 0.246 & 0.246 \\
 & 10,000 & 0.007 & 0.339 & 0.339 & 0.005 & 0.300 & 0.300 & 0.003 & 0.257 & 0.257 \\[3pt]
\texttt{ranger}, classification & 100 & 0.002 & 0.347 & 0.347 & 0.004 & 0.317 & 0.317 & 0.005 & 0.296 & 0.296 \\
\quad \texttt{min.node.size}$\,=s-1$ & 1,000 & $-$0.017 & 0.331 & 0.332 & $-$0.015 & 0.296 & 0.297 & $-$0.013 & 0.275 & 0.275 \\
 & 10,000 & 0.007 & 0.339 & 0.339 & 0.006 & 0.308 & 0.308 & 0.003 & 0.287 & 0.287 \\
\midrule
\multicolumn{11}{@{}l}{\textit{Child-size rule}} \\[2pt]
Own implementation & 100 & 0.003 & 0.303 & 0.302 & 0.004 & 0.232 & 0.232 & 0.003 & 0.178 & 0.178 \\
 & 1,000 & $-$0.015 & 0.283 & 0.283 & $-$0.010 & 0.214 & 0.214 & $-$0.006 & 0.168 & 0.168 \\
 & 10,000 & 0.005 & 0.295 & 0.295 & 0.001 & 0.224 & 0.224 & $-$0.001 & 0.172 & 0.172 \\[3pt]
\texttt{ranger}, probability forest & 100 & 0.004 & 0.300 & 0.300 & 0.003 & 0.217 & 0.216 & 0.003 & 0.153 & 0.153 \\
\quad \texttt{min.bucket}$\,=s$ & 1,000 & $-$0.014 & 0.280 & 0.280 & $-$0.008 & 0.199 & 0.200 & $-$0.004 & 0.142 & 0.142 \\
 & 10,000 & 0.005 & 0.292 & 0.292 & 0.000 & 0.209 & 0.209 & $-$0.001 & 0.145 & 0.145 \\[3pt]
\texttt{ranger}, classification & 100 & 0.005 & 0.310 & 0.309 & 0.005 & 0.276 & 0.276 & 0.003 & 0.260 & 0.260 \\
\quad \texttt{min.bucket}$\,=s$ & 1,000 & $-$0.015 & 0.289 & 0.289 & $-$0.010 & 0.254 & 0.254 & $-$0.006 & 0.239 & 0.239 \\
 & 10,000 & 0.006 & 0.301 & 0.301 & 0.001 & 0.265 & 0.265 & $-$0.001 & 0.244 & 0.244 \\
\bottomrule
\end{tabular}
\par\smallskip\begin{minipage}{\linewidth}\scriptsize\textit{Notes:} Bias, standard deviation (SD) and root mean squared error (RMSE) of the forest estimator at $x_0=0.5$ over 1,000 Monte Carlo replications, each with $B=1{,}000$ trees. Data: $Y\sim 1+\mathrm{Ber}(0.5)$ and $X\sim \Uniform[0,1]$ independent, so $f_1(x_0)=0.5$. All implementations are applied to the same simulated samples. ``Own implementation'' is the estimator defined in the paper. Section~\ref{sec: appendix implementations} describes the implementations and how $s$ is set in each package.\end{minipage}
\end{sidewaystable}

%% file: appendix_causal.tex
\begin{sidewaystable}
\centering
\footnotesize
\caption{Deep causal forest: bias, standard deviation and RMSE}
\label{tab: appendix causal}
\begin{tabular}{@{}lrrrrrrrrrr@{}}
\toprule
 & & \multicolumn{3}{c}{$s=2$} & \multicolumn{3}{c}{$s=5$} & \multicolumn{3}{c}{$s=10$} \\
\cmidrule(l){3-5}\cmidrule(l){6-8}\cmidrule(l){9-11}
Implementation & $n$ & Bias & SD & RMSE & Bias & SD & RMSE & Bias & SD & RMSE \\
\midrule
\multicolumn{11}{@{}l}{\textit{Parent-size rule}} \\[2pt]
Own implementation & 100 & 0.015 & 0.525 & 0.525 & 0.015 & 0.524 & 0.524 & 0.013 & 0.508 & 0.508 \\
 & 1,000 & 0.005 & 0.552 & 0.552 & 0.005 & 0.552 & 0.551 & 0.005 & 0.532 & 0.531 \\
 & 10,000 & 0.000 & 0.546 & 0.546 & 0.000 & 0.546 & 0.545 & $-$0.001 & 0.528 & 0.527 \\
\midrule
\multicolumn{11}{@{}l}{\textit{Child-size rule}} \\[2pt]
Own implementation & 100 & 0.015 & 0.525 & 0.525 & 0.009 & 0.478 & 0.478 & 0.004 & 0.391 & 0.391 \\
 & 1,000 & 0.005 & 0.552 & 0.552 & 0.010 & 0.495 & 0.495 & 0.020 & 0.400 & 0.400 \\
 & 10,000 & 0.000 & 0.546 & 0.546 & $-$0.005 & 0.497 & 0.497 & $-$0.011 & 0.408 & 0.408 \\
\bottomrule
\end{tabular}
\par\smallskip\begin{minipage}{\linewidth}\scriptsize\textit{Notes:} Bias, standard deviation (SD) and root mean squared error (RMSE) of the forest estimator at $x_0=0.5$ over 1,000 Monte Carlo replications, each with $B=1{,}000$ trees. Data: $Y\sim N(0,0.6^2)$, $T\sim \mathrm{Ber}(0.5)$ and $X\sim \Uniform[0,1]$ mutually independent, so $\tau(x_0)=0$. All implementations are applied to the same simulated samples. ``Own implementation'' is the estimator defined in the paper. Section~\ref{sec: appendix implementations} describes the implementations and how $s$ is set in each package.\end{minipage}
\end{sidewaystable}